\documentclass[11pt,letterpaper]{article}
\usepackage[T1]{fontenc}
\usepackage{lmodern}
\usepackage{xcolor}
\usepackage{caption}
\usepackage{amsmath,amssymb,amsthm,mathtools}
\usepackage[letterpaper,margin=1in]{geometry}
\usepackage{microtype,booktabs,enumitem}
\usepackage{thm-restate}
\makeatletter
\@ifundefined{newcounteralias}{}{\renewcommand\thmt@autorefsetup{\@xa\def\csname\thmt@envname autorefname\@xa\endcsname
      \@xa{\thmt@thmname}}}
\makeatother

\usepackage{tikz,graphicx}
\usepackage{mdframed}
\usepackage{array,tabularx,multirow,colortbl,needspace}

\usetikzlibrary{arrows.meta,calc}
\usepackage[colorlinks=true,linkcolor=blue,citecolor=blue,urlcolor=blue]{hyperref}
\usepackage[nameinlink,noabbrev]{cleveref}
\hypersetup{pdftitle={Weighted Set Cover with Constant Worst-Case Recourse: From Exponential to Best-Known Update Time},pdfsubject={A base-capped local-repair algorithm}}
\setlist[enumerate]{itemsep=2pt,topsep=3pt,parsep=0pt}
\setlist[itemize]{itemsep=2pt,topsep=3pt,parsep=0pt}

\newtheorem{theorem}{Theorem}[section]
\newtheorem{lemma}[theorem]{Lemma}
 \newtheorem{proposition}[theorem]{Proposition}
 \newtheorem{corollary}[theorem]{Corollary}
 \newtheorem{claim}[theorem]{Claim}

\definecolor{BrickRed}{rgb}{0.8, 0.25, 0.33}
\def\EMPH#1{\emph{\textcolor{BrickRed}{#1}}}
 \theoremstyle{definition}
 
\theoremstyle{remark}
 \newtheorem{remark}[theorem]{Remark}

\title{Weighted Set Cover with Constant Worst-Case Recourse: \\From Exponential to Best-Known Update Time}
\author{Kaustav Paul\thanks{Tel Aviv University,
  \href{mailto:kaustav@tauex.tau.ac.il}{kaustav@tauex.tau.ac.il}.
  Kaustav Paul is funded by the European Union
  (ERC, DynOpt, 101043159).}
  \and
  Shay Solomon\thanks{Tel Aviv University,
  \href{mailto:shayso@tauex.tau.ac.il}{shayso@tauex.tau.ac.il}.
  Shay Solomon is funded by the European Union
  (ERC, DynOpt, 101043159). Views and opinions expressed are however
  those of the author(s) only and do not necessarily reflect those of
  the European Union or the European Research Council. Neither the
  European Union nor the granting authority can be held responsible
  for them. Shay Solomon is also funded by a grant from the
  United States-Israel Binational Science Foundation (BSF), Jerusalem,
  Israel, and the United States National Science Foundation (NSF).}
}
\date{}
\definecolor{IntroFrameInk}{RGB}{66,83,100}
\mdfdefinestyle{introstatement}{linecolor=IntroFrameInk!75!white,
  linewidth=0.65pt,
  backgroundcolor=IntroFrameInk!3!white,
  leftmargin=0pt,rightmargin=0pt,
  innerleftmargin=7pt,innerrightmargin=7pt,
  innertopmargin=5pt,innerbottommargin=5pt,
  skipabove=5pt,skipbelow=5pt,
  nobreak=true
}
\newmdenv[style=introstatement,
  innertopmargin=1pt,
  innerbottommargin=5pt,
  skipabove=5pt,skipbelow=5pt]{introresultframe}

\definecolor{IntroTableBlue}{HTML}{194F90}
\definecolor{IntroTableRed}{HTML}{BA2434}
\newcommand{\IntroTableGood}[1]{\textcolor{IntroTableBlue}{#1}}
\newcommand{\IntroTableBad}[1]{\textcolor{IntroTableRed}{#1}}

\definecolor{IntroFrameInk}{RGB}{66,83,100}

\newmdenv[
  linecolor=IntroFrameInk!75!white,
  linewidth=0.65pt,
  backgroundcolor=IntroFrameInk!3!white,
  leftmargin=0pt,rightmargin=0pt,
  innerleftmargin=6pt,innerrightmargin=6pt,
  innertopmargin=3pt,innerbottommargin=3pt,
  skipabove=4pt,skipbelow=4pt,
  nobreak=true
]{introquestionframe}

\begin{document}
\pagenumbering{roman}
\pagestyle{empty}
\maketitle
\thispagestyle{empty}
\begin{abstract}
In \textbf{\EMPH{fully dynamic weighted}} \emph{set cover}, the goal is to maintain an
approximately {minimum-cost} cover under element insertions and
deletions, while minimizing both update time and
\textbf{\EMPH{recourse}}---the number of sets added to or removed
from the solution per update.
We focus on the \emph{classical greedy $O(\log n)$-approximation
ratio}, which is optimal up to a constant factor in polynomial time, unless $\mathrm{P}=\mathrm{NP}$.
For this approximation ratio, Gupta, Krishnaswamy, Kumar, and Panigrahi~[STOC'17] gave
three algorithms with different tradeoffs:
\textbf{(1)} $O(f\log n)$ \emph{amortized} update time with
$O(\log n)$ \emph{amortized} recourse;
\textbf{(2)} \emph{constant amortized recourse} with polynomial update
time; and
\textbf{(3)}   \textbf{\EMPH{constant worst-case recourse}} with \textbf{\EMPH{exponential}}
update time.
Here $n$ bounds the number of elements and $f$ is the
maximum number of sets containing an element.
Gupta et al.\ explicitly asked whether this approximation and \textbf{\EMPH{constant worst-case  
recourse}} could be achieved in polynomial time.

Solomon, Uzrad, and Zhang~[FOCS'24] matched the fast
$O(f\log n)$ update time bound in the \textbf{\EMPH{worst case}},
but their worst-case recourse can be linear in the number of sets.
Progress toward simultaneous worst-case bounds on
\textbf{\EMPH{both update time and recourse}} was subsequently obtained
for \textbf{\EMPH{unweighted instances}} by 
Bhattacharya, Cen, and Panigrahi~[STOC'26] 
and Solomon and Uzrad~[ICALP'26]. 
Both works 
left the original question of Gupta et al.\ unresolved,
and highlighted the challenge of
efficiently generalizing their results to \textbf{arbitrary weights}
as a key open question.

We resolve this fundamental open question affirmatively by providing
a deterministic algorithm that simultaneously achieves
$O(\log n)$ approximation,
\textbf{\EMPH{$O(1)$ worst-case recourse}}, and
\textbf{\EMPH{$O(f\log n)$ worst-case update time}},
independently of the cost aspect ratio.
Our result combines the strongest update time and recourse guarantees of the three
algorithms of Gupta et al.: the fast update time of the first
and the constant recourse of the latter two, with
\textbf{\EMPH{both guarantees holding in the worst case}}.
In particular, our $O(f\log n)$ worst-case update time matches
the best-known bound for logarithmic approximation,
\textbf{\EMPH{even allowing amortized update time and unrestricted
recourse}}, while guaranteeing
\textbf{\EMPH{constant worst-case recourse}}.
\end{abstract}
\clearpage
\tableofcontents
\clearpage
\pagenumbering{arabic}
\pagestyle{plain}
\begingroup
\setlength{\parskip}{0pt}
\clubpenalty=10000
\widowpenalty=10000

\section{Introduction}
\label{sec:introduction}
\interfootnotelinepenalty=10000

In \emph{fully dynamic weighted set cover}, we are given a universe $U$,
a fixed family $\mathcal F$ of subsets whose union is $U$, and a fixed
positive cost $c_0(S)$ for each $S\in\mathcal F$. At any time, a subset of
$U$ is active. Each update inserts one element into the active set or
deletes one element from it. After every update, the algorithm must
maintain a subfamily of $\mathcal F$ that covers all active elements and
has approximately minimum total cost. Besides the approximation ratio,
we measure the \EMPH{update time} and the \EMPH{recourse}---the number of
sets added to or removed from the maintained cover per update.

Let $n\ge2$ bound the number of active elements, and let $m=|\mathcal F|$.
The \emph{frequency} $f$ is the maximum number of sets containing any one
element. The \emph{cost aspect ratio} is
$C=\max_{S\in\mathcal F}c_0(S)/\min_{S\in\mathcal F}c_0(S)$;
$C=1$ corresponds to the unweighted case after scaling.

In scheduling and network reconfiguration, implementing changes to a
solution may be far more expensive than computing them. Recourse can
therefore be more important than update time. This has
motivated a growing body of work on \EMPH{low recourse algorithms} for fundamental problems, including 
matching~\cite{GKS14,BHR18,ADJ18,BD20,SS21,BCDLST25}, scheduling and load
balancing~\cite{GKS14,BFFFG15,BKPPS17}, network
design~\cite{GGK13,GK14,LOPSZ15,GGK16,MSVW16,LMST26}, clustering~\cite{BCGLP24}, and set
cover~\cite{GKKP17,SU23,BCP26,SU26}.

An \EMPH{amortized guarantee} bounds the average cost over an update
sequence, but allows a single update to require lengthy computation or
many solution changes. In real-time and latency-sensitive applications,
either a long computation or a large burst of reconfiguration may be
unacceptable. We therefore seek \EMPH{worst-case guarantees} on
\EMPH{both update time and recourse}: \emph{every} update should require
little computation and few solution changes (see~\cite{BFH19,SS21} for further motivation).
Recourse also determines the running time when one dynamic algorithm maintains
an auxiliary structure used by another: each change to that structure
becomes an update to the second algorithm; 
as an example, matching algorithms based on dynamic sparsifiers exploit this
connection~\cite{BS15,BS16,SS21,GSSU22,BCDLST25}. A general transformation
from worst-case expected update time to high-probability worst-case
update time was given in~\cite{BFH19}. While the transformation achieves low worst-case update time, 
it gives no general nontrivial recourse guarantee,
\emph{even amortized}. 

The pursuit of worst-case guarantees has often required a substantially
deeper understanding of the underlying problem, yielding 
techniques whose applications extend beyond both the original problem
and its computational model. Dynamic connectivity and minimum spanning
forests under edge updates provide prime examples.
Research on these problems has driven the development of \emph{linear
graph-sketching techniques}~\cite{AGM12,KKM13} and new \emph{expander-pruning
and decomposition techniques}~\cite{NS17,WN17,NSWN17,SW19}.
These techniques have found applications to numerous other problems,
extending beyond dynamic algorithms to \emph{static, streaming,
distributed, and parallel settings}; see,
e.g.,~\cite{KLMMS14,CS19,CGLNPS20,FKN21,Sar21,CMPGS25,MPGS26}.
Other lines of work study worst-case guarantees  for approximate
matching~\cite{BS15,CS18,ACCSW18,Wajc20,SS21,Kiss22,GSSU22,LMSVW22},
all-pairs shortest paths~\cite{Thorup05,ACK17,PGWN20}, densest-subgraph
problems~\cite{SW20,CCHHQRS24,LQ23}, bounded-outdegree
orientations and forest
decomposition~\cite{KKPS14,HTZ14,BB20,CR22,CCHHQRS24}, and $k$-center
clustering~\cite{LHGJR24,FS25}. These are only examples
of the broader literature on dynamic algorithms with worst-case
guarantees.

\paragraph{Set cover.~}
For static weighted set cover, the classical greedy algorithm achieves
approximation $1+\ln n$~\cite{Chvatal79}, whereas a polynomial-time
$(1-\epsilon)\ln n$ approximation is impossible for every fixed
$\epsilon\in(0,1)$ unless $\mathrm{P}=\mathrm{NP}$~\cite{DS14}.
We seek $O(\log n)$-approximation, preserving this optimal asymptotic
approximation while minimizing worst-case recourse and update time.

Gupta, Krishnaswamy, Kumar, and Panigrahi~\cite{GKKP17} (STOC'17), henceforth
GKKP, gave three distinct algorithms with this approximation ratio:
\begin{enumerate}[label=\textbf{(\arabic*)},leftmargin=*,itemsep=2pt,topsep=4pt]
  \item \EMPH{Fast-update algorithm}, with $O(f\log n)$ amortized
  update time and $O(\log n)$ amortized recourse.
  \item \EMPH{Amortized-recourse algorithm}, with $O(1)$ amortized
  recourse and polynomial update time.
  \item \EMPH{Worst-case-recourse algorithm}, with
  \EMPH{$O(1)$ worst-case recourse}, but \EMPH{exponential} update time.
\end{enumerate}
The third algorithm establishes that constant worst-case recourse is
possible. \EMPH{GKKP explicitly asked whether it could be achieved in
polynomial time while retaining $O(\log n)$ approximation}.

Despite extensive work on dynamic set
cover~\cite{BHI15,BCH17,AAGPS19,BHN19,AS21,BHNW21,SU23,SUZ24,BSZ25},
GKKP's question has remained unresolved.
Two recent results obtain simultaneous worst-case guarantees in more
restricted settings. Bhattacharya, Cen, and Panigrahi~\cite{BCP26} achieve
$O(\log n)$ approximation with $O(\log n)$ worst-case recourse and
$O(f\log^3 n)$ worst-case update time for unweighted instances; they leave
the weighted extension open.
For any fixed $\epsilon>0$, Solomon and Uzrad~\cite{SU26} achieve
$(2+\epsilon)\ln n$ approximation with $O(C)$ worst-case recourse and
$O(f\log n+C)$ worst-case update time. Their bounds give constant recourse
and $O(f\log n)$ time when $C$ is constant, including the unweighted case.
They ask whether the dependence on $C$ can be reduced or eliminated.
Neither result answers GKKP's question for arbitrary weights:

\begin{introquestionframe}
\phantomsection\label{q:intro-basic}
\noindent\textbf{Question 1 (GKKP): constant worst-case recourse in polynomial time.}
\par\nobreak\smallskip
\noindent Can fully dynamic weighted set cover admit an $O(\log n)$ approximation
with $O(1)$ worst-case recourse and polynomial update time?
\end{introquestionframe}

A polynomial update bound may still permit processing the entire instance
after each update. For a fast dynamic algorithm, we instead seek update
time polynomial in $f$ and $\log n$.

\begin{introquestionframe}
\phantomsection\label{q:intro-fast}
\noindent\textbf{Question 2: fast updates with constant recourse.}
\par\nobreak\smallskip
\noindent Can an $O(\log n)$-approximate weighted set cover be maintained with
$O(1)$ worst-case recourse and $\operatorname{poly}(f,\log n)$ worst-case
update time, independently of the cost aspect ratio $C$? Furthermore,
can the update time be improved all the way to $O(f\log n)$?
\end{introquestionframe}

\EMPH{Question~2 was open even with amortized bounds on both update time
and recourse}~\cite{GKKP17,SU23,SU26}.
GKKP's fast-update algorithm gives $O(f\log n)$ amortized time but only
$O(\log n)$ amortized recourse. Their amortized-recourse algorithm gives
constant amortized recourse, but its polynomial update time bound does
not guarantee a speedup over recomputing a greedy cover from scratch.
The sharper $O(f\log n)$ target is the best-known update bound for
$O(\log n)$ approximation, even allowing amortization and unrestricted
recourse~\cite{GKKP17,SUZ24}.
\textbf{We answer both questions affirmatively: for arbitrary positive
set costs, we achieve $O(1)$ recourse and $O(f\log n)$ update time
simultaneously, with both guarantees holding in the worst case.}

\vspace{-3pt}
\Needspace{6\baselineskip}
\subsection{Our results}
\label{sec:intro-results}

\paragraph{Constant worst-case recourse in polynomial time.}
We first answer \hyperref[q:intro-basic]{Question~1} affirmatively.
Write $A_t$ for the active set after update $t$ and $n_t=|A_t|$.

\begin{introresultframe}
\begin{theorem}[Constant worst-case recourse in polynomial time]
\label{thm:intro-basic}
\leavevmode\par\nobreak\smallskip
\noindent There is a deterministic algorithm for fully dynamic weighted set cover
that maintains an $O(\log(n_t+1))$-approximate cover with $O(1)$ worst-case
recourse and polynomial worst-case update time. Its approximation and recourse
bounds are independent of the cost aspect ratio $C$.
\end{theorem}
\end{introresultframe}

Our starting point is GKKP's \emph{polynomial-time amortized-recourse
algorithm}. It assigns each active element to a selected set containing
it and organizes these assignments in a hierarchy of integer
\EMPH{levels}. We retain this hierarchy and make two changes: select an
operation of maximum \EMPH{priority}, with priorities determined by the
hierarchy, and replace multi-level jumps by \EMPH{one-level increments
or decrements}. We reconsider priorities after every operation and
execute only a constant number of operations per input update, each
adding or removing at most one set.

While the operation limit immediately bounds recourse, it does not bound the
cost of the maintained cover. A set may remain selected after losing all
its assigned elements as its deletion has been postponed. Its full
cost must still be counted, together with the cost of the new sets to
which those elements were reassigned. Also,  a postponed reassignment may leave many
expensive sets selected even though one cheaper set could cover all
their assigned elements.  GKKP's approximation proof applies
after all repairs have finished. \EMPH{Our main technical contribution is a
new potential-based proof} that accounts for \emph{every retained set},
including those awaiting deletion, and recovers the scale-by-scale cost
bounds needed for $O(\log n)$ approximation.
Section~\ref{sec:intro-ideas} explains the argument.

\vspace{-3pt}
\paragraph{Constant worst-case recourse with fast worst-case update time.}
One operation of the first algorithm may process an entire group of
elements while changing at most one selected set. To obtain fast updates,
we must also bound the number of elements processed. Our second result
answers \hyperref[q:intro-fast]{Question~2}, including its $O(f\log n)$
update-time target.

\begin{introresultframe}
\begin{theorem}[Fast update time and constant recourse, both worst-case]
\label{thm:intro-fast}
\leavevmode\par\nobreak\smallskip
\noindent There is a deterministic algorithm for fully dynamic weighted set cover
that simultaneously maintains an $O(\log n)$-approximate cover with
  $O(1)$ \text{worst-case recourse and}
  $O(f\log n)$ \text{worst-case update time}.
The bounds are independent of the cost aspect ratio $C$.
\end{theorem}
\end{introresultframe}

\begin{remark}
    \textbf{Our analysis even strengthens the approximation ratio for both theorems (theorems \ref{thm:intro-basic} and \ref{thm:intro-fast}) to $O(1+\log\Delta_t)$, where $\Delta_t=\max_{S\in\mathcal F}|S\cap A_t|$ is the largest number of active elements in any input set.}
\end{remark}

\Needspace{4\baselineskip}
The key insight is \EMPH{volume flooring}. In GKKP's amortized-recourse
algorithm, each element has a positive, level-dependent weight called
its \emph{volume}. The recourse analysis uses these volumes to pay for
set changes. Individual volumes can be arbitrarily small, so a bound on
their sum need not bound the number of elements processed. We replace
each volume $v$ by $\max\{v,1/L\}$, where $L=\Theta(\log n)$. A group of
total floored volume $V$ then contains at most $LV$ elements.

This lower bound on each volume lets us charge element movements to the
same budget as set changes: one unit for adding or removing a set, and
$1/L$ for moving one element by one level. We execute movements
individually and stop after a constant total charge. Each update then
makes $O(1)$ set changes and $O(L)$ element movements. A movement affects
at most $f$ incident sets; with the data structures described later, the
total update time is $O(fL)=O(f\log n)$.
Thus flooring gives a \emph{recourse-to-update-time reduction within the
greedy framework}: the accounting used to bound set changes also bounds
element movements, at an $O(\log n)$ overhead. We expect this
\EMPH{flooring technique} to be useful beyond dynamic set cover, in
algorithms whose recourse analyses assign fractional charges to element
changes.

The main technical difficulty is again approximation. Below the floor,
lowering an element's level no longer decreases its volume, so the first
algorithm's potential argument no longer pays for that movement.
Moreover, a new set may already be selected while some elements intended
for it are still assigned elsewhere. Our extended analysis accounts for
both these new sets and the old sets awaiting repair or deletion. It
proves $O(\log n)$ approximation after every input update, even when
individual reassignments remain incomplete.
Section~\ref{sec:intro-ideas} explains the additional arguments.
Theorem~\ref{thm:intro-fast} combines GKKP's fast update-time bound with
constant recourse, with \EMPH{both guarantees now worst-case} and
independent of $C$.

\subsection{Prior work and comparison}
\label{sec:intro-prior}

Our focus is $O(\log n)$ approximation, also called the 
\emph{high-frequency regime}. The \emph{low-frequency
regime} seeks approximation close to $f$ and has also been studied
extensively~\cite{BHI15,BCH17,GKKP17,AAGPS19,BHN19,AS21,BHNW21,SUZ24,BSZ25,BCP26,SU26}.
For arbitrary weights, obtaining $O(f)$ approximation with
\EMPH{constant worst-case recourse} remains open even with exponential
update time. GKKP~\cite{GKKP17} give a randomized polynomial-time algorithm
with $O(f)$ expected approximation against an oblivious adversary
and $O(1)$ amortized recourse.

Table~\ref{tab:intro-comparison} summarizes the state-of-the-art
$O(\log n)$-approximation algorithms; all are deterministic.

\begin{table}[!htbp]
\centering
\begingroup
\small
\setlength{\tabcolsep}{2.5pt}
\renewcommand{\arraystretch}{1.05}
\setlength{\aboverulesep}{1pt}
\setlength{\belowrulesep}{1.5pt}
\renewcommand{\tabularxcolumn}[1]{m{#1}}
\begin{tabularx}{\linewidth}{@{}
  >{\raggedright\arraybackslash}m{0.225\linewidth}
  >{\centering\arraybackslash}m{0.105\linewidth}
  >{\centering\arraybackslash}X
  >{\centering\arraybackslash}X
  >{\centering\arraybackslash}m{0.125\linewidth}
  >{\centering\arraybackslash}m{0.13\linewidth}@{}}
\toprule
\multirow{2}{*}{\textbf{Algorithm}} &
\multirow{2}{*}{\textbf{Costs}} &
\multicolumn{2}{c}{\textbf{Update time}} &
\multicolumn{2}{c}{\textbf{Recourse}}\\
\cmidrule(lr){3-4}\cmidrule(l){5-6}
& & Amortized & \textbf{Worst case} & Amortized & \textbf{Worst case}\\
\midrule
\cite{GKKP17}: fast updates
  & Arbitrary
  & \IntroTableGood{$O(f\log n)$}
  & ---
  & $O(\log n)$
  & \IntroTableBad{$O(m)^{\dagger}$}\\
\midrule[0.25pt]
\cite{GKKP17}: amortized recourse
  & Arbitrary
  & Polynomial
  & Polynomial
  & \IntroTableGood{$O(1)$}
  & \IntroTableBad{$O(m)^{\dagger}$}\\
\midrule[0.25pt]
\cite{GKKP17}: worst-case recourse
  & Arbitrary
  & \IntroTableBad{Exponential}
  & \IntroTableBad{Exponential}
  & \IntroTableGood{$O(1)$}
  & \IntroTableGood{$O(1)$}\\
\midrule
\cite{SU23}
  & Arbitrary
  & \IntroTableGood{$O(f\log n)$}
  & ---
  & $O(\log n)^{\ast}$
  & \IntroTableBad{$O(m)^{\dagger}$}\\
\midrule[0.25pt]
\cite{SUZ24}
  & Arbitrary
  & \IntroTableGood{$O(f\log n)$}
  & \IntroTableGood{$O(f\log n)$}
  & $\text{---}^{\ddagger}$
  & \IntroTableBad{$O(m)^{\dagger}$}\\
\midrule[0.25pt]
\cite{BCP26}
  & \IntroTableBad{Unit only}
  & $O(f\log^3 n)$
  & $O(f\log^3 n)$
  & $O(\log n)$
  & $O(\log n)$\\
\midrule[0.25pt]
\cite{SU26}
  & Arbitrary
  & $O(f\log n+\textcolor{IntroTableRed}{C})$
  & $O(f\log n+\textcolor{IntroTableRed}{C})$
  & \IntroTableBad{$O(C)$}
  & \IntroTableBad{$O(C)$}\\
\midrule[0.7pt]
\textbf{This work: basic}
  & \textbf{Arbitrary}
  & \textbf{Polynomial}
  & \textbf{Polynomial}
  & \IntroTableGood{$\boldsymbol{O(1)}$}
  & \IntroTableGood{$\boldsymbol{O(1)}$}\\
\midrule[0.25pt]
\rowcolor{IntroTableBlue!6!white}
\textbf{This work: fast}
  & \textbf{Arbitrary}
  & \IntroTableGood{$\boldsymbol{O(f\log n)}$}
  & \IntroTableGood{$\boldsymbol{O(f\log n)}$}
  & \IntroTableGood{$\boldsymbol{O(1)}$}
  & \IntroTableGood{$\boldsymbol{O(1)}$}\\
\bottomrule
\end{tabularx}
\endgroup
\captionsetup{font=small,skip=4pt}
\caption{State-of-the-art $O(\log n)$-approximation algorithms. 
\textcolor{IntroTableBlue}{Blue} marks $O(f\log n)$ update time or $O(1)$
recourse; \textcolor{IntroTableRed}{red} marks limitations.
A dash means that no separate nontrivial bound is asserted. $\ast$~More precisely $O(\min\{\log n,\log(C+1)\})$.
$\dagger$~Trivial $O(m)$ recourse bounds.
$\ddagger$~See below for the weighted amortized recourse entry.
The approximations are $(1+\epsilon)\ln n$ in~\cite{SU23,SUZ24}
and $(2+\epsilon)\ln n$ in~\cite{SU26}, where the dependencies on a $\epsilon>0$ in the other columns are suppressed; the other rows provide only $O(\log n)$-approximation.}
\label{tab:intro-comparison}
\end{table}

\vspace{-21pt}
\paragraph{Update time and recourse.}
The update bounds are $O(f\log n/\epsilon^5)$ amortized in~\cite{SU23}
and $O(f\log n/\epsilon^2)$ worst-case in~\cite{SUZ24}, independently
of $C$. The latter algorithm changes the output cover by switching pointers
to solutions computed in the background; a single update can change
$\Omega(m)$ output sets~\cite{BCP26}. For unweighted instances,
\cite[Table~2]{BCP26} reports $O(\log n/\epsilon^2)$ amortized recourse
for~\cite{SUZ24}; we leave its weighted amortized recourse entry
unspecified. Independently of~\cite{BCP26},  $O(C/\epsilon)$ worst-case recourse and
$O(f\log n/\epsilon^2+C/\epsilon)$ worst-case update time was given in 
~\cite{SU26}.
Our result removes the dependence on $C$ from both bounds, with $O(\log n)$ approximation.
\vspace{-14pt}

\paragraph{The approximation constant.}
We prioritize worst-case recourse and update time over the leading
approximation constant. A more involved analysis can reduce the approximation
to about $50\ln n$, but we use the simpler proof here. Obtaining
$(1+\epsilon)\ln n$ approximation with our worst-case recourse and update-time bounds remains
open and appears to require new ideas.

\vspace{-0.4 cm}
\subsection{Organization}
\label{sec:intro-organization}

\vspace{-0.2 cm}
Section~\ref{sec:intro-ideas} gives a detailed technical overview,
explaining the relevant GKKP background, our algorithmic modifications,
and the main ideas behind the two approximation analyses.
Section~\ref{sec:algorithm} recalls GKKP's algorithm, explains the
failure of a naive truncation, and presents our constant-recourse batch
algorithm. Section~\ref{sec:approximation} develops its approximation
analysis, recovering GKKP's aggregate cost bounds through tail potentials.
Section~\ref{sec:fast-algorithm} refines the repairs into individual
movements and introduces volume flooring. Section~\ref{sec:fast-analysis}
proves the approximation ratio for this variant, and
Section~\ref{sec:fast-implementation} gives its data structures and worst-case
update time analysis.
\endgroup

\section{Technical overview}
\label{sec:intro-ideas}
\label{sec:technical-overview}

The GKKP algorithm proves logarithmic approximation \EMPH{after completing its repairs}. Our algorithms return a cover while some repairs may remain: a set can stay selected after all of its assigned elements leave, and a deletion can sharply reduce the optimum. Limiting the number of set changes gives constant worst-case recourse; the challenge is to bound the total cost of retained sets and thus the approximation factor.

We modify GKKP algorithm to preserve logarithmic approximation while making only constantly many set changes per input update (Theorem~\ref{thm:intro-basic}).
A single set change, however, may still require reassigning every active element. Fast updates therefore require us to bound the number of elements moved as well.
We show how to impose this additional bound while preserving both logarithmic approximation and constant worst-case recourse (Theorem~\ref{thm:intro-fast}).

\subsection{GKKP: the density hierarchy and its approximation analysis}
\label{sec:overview-gkkp}

We write $A=A_t$ for the current active set, $n_t=|A|$, and $\operatorname{OPT}$ for its minimum covering cost. An \emph{update boundary} is the state when the algorithm finishes processing an input update and returns its cover. Approximation ratio is proved at these update boundaries.

\vspace{-0.5 cm}
\paragraph{Assignments, volumes, and levels.}
An input set \(S\) may have several retained \emph{copies}. Each copy \(Q\) represents an underlying set \(S_Q\), has cost \(C_Q=c(S_Q)\), and maintains its own group of assigned elements, denoted by \(\operatorname{cov}(Q)\). Every active element is assigned to exactly one retained copy whose underlying set contains it. Thus the assigned groups partition \(A\), even though the underlying input sets may overlap. The output contains \(S\) exactly once whenever at least one copy of \(S\) is retained. Multiple copies may represent one input set, which appears only once in the output; hence $\sum_QC_Q$ upper-bounds the cost of the output cover. Adding or deleting a copy changes at most one output set. Reassignment of elements between copies does not change anything in the output cover.

The constant-amortized-recourse variant of GKKP uses a level-dependent weight, called \emph{volume}~\cite[Section~2.3 and Appendix~B]{GKKP17}.
Fix a cheapest set $S_e$ containing $e$ and define its fixed \emph{base level}
by $b(e)=\lfloor \log_2c(S_e)\rfloor$. At any integer $i$, define
\begin{equation}
  \operatorname{vol}(e,i)=2^{i-b(e)},
  \qquad
  \operatorname{vol}(X,i)=\sum_{e\in X}\operatorname{vol}(e,i), \text{ for any subset $X$ of the universe}.
  \label{eq:overview-volume}
\end{equation}
An element has volume one at its base level. Its volume halves with each downward movement and doubles with each upward movement. As we will see, in GKKP algorithm, an element never lies above its base level at an update boundary, so its volume is at most one. Equivalently, $\operatorname{vol}(e,i)\approx 2^i/c(S_e)$, so elements with different cheapest covering costs have different volumes even at the same level. 

Each copy and all its assigned elements share an integer level.
We write $\ell(e)$ for an element's actual level and
$A(i)=\{e\in A:\ell(e)=i\}$.
The \emph{density} of a nonempty copy $Q$ at level $i$ is defined as
$\rho(Q,i)=C_Q/\operatorname{vol}(\operatorname{cov}(Q),i)$; i.e.
its cost per unit of assigned volume. When placing a copy, GKKP chooses the highest level $i$ at which its density
is at least $2^i$.

For example, consider a cost-one copy assigned sixteen
elements, each with cheapest covering cost one.
At level $-2$, each element has volume $1/4$, giving
a total volume of four and density $1/4=2^{-2}$.
At level $-1$, the total volume doubles to eight,
and the density becomes $1/8<2^{-1}$.
Thus $-2$ is the highest admissible level for this copy. Note that $C_Q2^{-i}$ is the volume required for a copy
of cost $C_Q$ to have density exactly $2^i$.
This relation between cost and volume motivates the normalization used later in our algorithm.

\paragraph{Two invariants, and the repairs they trigger.}
After each update, GKKP restores two conditions, for an absolute constant
$\Gamma$: 
\begin{align}
  \underbrace{2^i\le\rho(Q,i)\le\Gamma2^i}
    _{\text{density-range invariant}}
    &\qquad\text{for every selected copy $Q$ at level $i$},
       \label{eq:overview-density-range}\\[3pt]
  \underbrace{2^i\operatorname{vol}(S\cap A(i),i)\le c(S)}
    _{\text{stability invariant}}
    &\qquad\text{for every input set $S$ and level $i$}.
       \label{eq:overview-stability}
\end{align}
\Needspace{5\baselineskip}
The upper bound in the \emph{density-range invariant},
\eqref{eq:overview-density-range}, bounds the cost of
a selected copy at level $i$ by $\Gamma2^i$ times its
assigned volume. The \emph{stability invariant},
\eqref{eq:overview-stability}, upper bounds the volume of
$S\cap A(i)$ by $c(S)2^{-i}$. The two invariants differ in their scope: the former
concerns only the selected copies at their current levels,
whereas the latter concerns every input set $S\in\mathcal F$
at every level $i$, including sets in an optimum cover.
The elements of $S\cap A(i)$ may currently be assigned to different copies. If stability is violated for $(S,i)$, assigning
all these elements to a fresh copy of $S$ at level $i$ would give that copy density below $2^i$, the minimum density permitted at level $i$.

If a copy at level $i$ loses enough elements that its
density exceeds the upper threshold $\Gamma2^i$, a
\emph{float up} raises the copy and all its remaining
elements to the highest level $j>i$ at which the
density-range invariant~\eqref{eq:overview-density-range}
is satisfied. 

If the stability invariant \eqref{eq:overview-stability} is violated for $(S,i)$, a \emph{stabilization} opens a new copy $Q$ of $S$, transfers $S\cap A(i)$ to it, and places the copy at the highest level $j<i$ at which the density-range invariant~\eqref{eq:overview-density-range}
is satisfied. Copies that lose assigned elements in this stabilization may become empty or require a float up. So these former owners (the copies to which the elements in $S\cap A(i)$ were assigned before) can then require deletion or float ups. On arrival of an element $e$, GKKP creates a fresh copy of its cheapest set $S_e$ at level $b(e)$ and assigns $e$ to it. On departure, it removes $e$ from its assigned copy. After either update, GKKP deletes empty copies and performs float ups and stabilizations until both invariants hold.

GKKP exploits the geometric change in element volumes
across levels to establish $O(1)$ \emph{amortized} recourse:
over $T$ input updates, the total number of sets added or
removed is $O(T)$. This bounds the amortized number of set changes per update but gives no meaningful bound on the worst-case recourse of a single update. Moreover, it does not bound the number of elements moved during a float up or stabilization.

\paragraph{Why the approximation is logarithmic.}
At a fixed level, the two invariants compare our cost with an optimum cover
$\mathcal O$:
\begin{equation}
\begin{aligned}
  \sum_{Q\text{ at level }i}C_Q\le\Gamma2^i\operatorname{vol}(A(i),i)
\le\Gamma\sum_{S\in\mathcal O}
       2^i\operatorname{vol}(S\cap A(i),i)
    \le \Gamma \sum_{S\in\mathcal O} c(S)
   =\Gamma\operatorname{OPT}_t.
\end{aligned}
\label{eq:overview-gkkp-per-level}
\end{equation}
The first inequality uses the upper density bound in
\eqref{eq:overview-density-range} and the fact that the
assigned groups at level $i$ partition $A(i)$.
The second holds because $\mathcal O$ covers every element
of $A(i)$; overlapping optimum sets can only increase the
summed volume. The third uses the stability invariant
\eqref{eq:overview-stability} to each $S\in\mathcal O$.
Hence \eqref{eq:overview-gkkp-per-level} bounds the total cost of the copies at level $i$, by $\Gamma \operatorname{OPT}_t$.

Next, we show that although there may be arbitrarily many
occupied levels, only those levels $i$ satisfying
$\operatorname{OPT}_t/n_t<2^i\le\operatorname{OPT}_t$ need to be considered separately.

Recall that stability implies $\ell(e)\le b(e)$. Indeed, if $\ell(e)>b(e)$, then $ 2^{\ell(e)}\operatorname{vol}(e,\ell(e))
    \ge2^{b(e)+1}>c(S_e)$, which means $e$ alone would cause its cheapest set $S_e$ to violate the stability invariant~\eqref{eq:overview-stability}.
Hence, every active element has volume at most one. Using the upper bound in~\eqref{eq:overview-density-range}
and the fact that the assigned set of all the copies partition $A$, we obtain
\begin{equation}
  \sum_Q C_Q2^{-\ell(Q)}
  \le\Gamma\sum_{e\in A}\operatorname{vol}(e,\ell(e))
  \le\Gamma n_t,
  \label{eq:overview-gkkp-normalized}
\end{equation}
where $\ell(Q)$ is the level of $Q$ and its assigned elements.
For $n_t>0$, every copy $Q$ satisfying
$2^{\ell(Q)}\le\operatorname{OPT}_t/n_t$ has cost
\[
    C_Q
    =2^{\ell(Q)}\bigl(C_Q2^{-\ell(Q)}\bigr)
    \le\frac{\operatorname{OPT}_t}{n_t}
        C_Q2^{-\ell(Q)}.
\]

Summing over all such copies and using
\eqref{eq:overview-gkkp-normalized},
\[
    \sum_{Q:\,2^{\ell(Q)}\le \frac{\operatorname{OPT}_t}{n_t}}C_Q
    \le\frac{\operatorname{OPT}_t}{n_t}\sum_Q C_Q2^{-\ell(Q)}
    \le\frac{\operatorname{OPT}_t}{n_t}\Gamma n_t
    =\Gamma\operatorname{OPT}_t.
\]
Thus all levels with $2^i\le\operatorname{OPT}_t/n_t$
together cost at most $\Gamma\operatorname{OPT}_t$.
Since every copy $Q$ is nonempty, any element $e$
assigned to it gives
$2^{\ell(Q)}\le2^{b(e)}
\le c(S_e)\le\operatorname{OPT}_t$.
Therefore, any remaining occupied level $i$ satisfy
$\operatorname{OPT}_t/n_t<2^i\le\operatorname{OPT}_t$. There are at most $\lceil\log_2 n_t\rceil$ such levels, each costing at most $\Gamma\operatorname{OPT}_t$
by~\eqref{eq:overview-gkkp-per-level}.
Combining the two bounds gives an $O(1+\log n_t)$ approximation.

For our algorithm, we will prove corresponding bounds on the total cost at each level, the sum of normalized copy costs, and the highest occupied level, even when some retained copies have no elements left to justify their costs.

\subsection{Theorem~\ref{thm:intro-basic}: one-level repairs with priorities}
\label{sec:overview-batch-algorithm}
\label{sec:overview-batch}

A natural attempt to obtain constant worst-case recourse
is to spread GKKP's repairs across input updates, allowing
only a constant number of copy additions and deletions
per update and postponing the remaining repairs.
However, returning a cover before both invariants are
restored can break the two steps of GKKP's approximation
proof. An empty copy awaiting deletion has positive cost
but no assigned volume to charge it to. Similarly,
a postponed stabilization may leave an input set in an
optimum cover violating stability, invalidating the
comparison between assigned volume and optimum cost.

One might process the postponed repairs in FIFO order,
but this can lead to a poor approximation ratio.
For example, deleting old cheap empty copies can consume
the entire repair budget while a ``useful'' stabilization may remain postponed. Further arrivals can add more singleton copies before this stabilization executes. The example in Section~\ref{sec:algorithm-naive} shows that such a delay can lead to an $\Omega(n_t)$ approximation ratio.

In our algorithm, we round the cost of each input set $S$ up to the nearest power of two. For example, if $2^i<c(S)\le2^{i+1}$, we redefine its cost as $2^{i+1}$. From this point on, $c(S)$ denotes the rounded cost of
$S$, and base levels are computed using these rounded costs. In particular, $c(S_e)=2^{b(e)}$.

Our algorithm makes two key modifications to this natural deamortization approach. First, we select operations by \emph{maximum priority} rather than FIFO. Second, we replace GKKP's multi-level stabilization and
float-up movements by one-level decrement and increment operations, respectively. We explain these two modifications next.

\vspace{-0.45 cm}
\paragraph{One level at a time.}
A \emph{level decrement} replaces GKKP's stabilization
operation. To distinguish the two types of movement,
we use $r$ for the source level of a decrement and
$h_Q$ for the current level of a copy $Q$.
A level decrement at $(S,r)$ is applicable when
\begin{equation}
  2^r\operatorname{vol}(S\cap A(r),r)\ge c(S).
  \label{eq:overview-decrement}
\end{equation}
This is GKKP's stability violation test
(see~\eqref{eq:overview-stability}), with the additional
possibility of equality. Unlike a stabilization, which
may move elements down several levels, a level decrement
creates a fresh copy of $S$ at level $r-1$ and reassigns
every element of $S\cap A(r)$ to it.

For the upper bound in GKKP's density-range
invariant~\eqref{eq:overview-density-range}, we use
$\Gamma=64$. A nonempty copy $Q$ at level $h_Q$ is
\emph{funded} if it satisfies this upper bound, or equivalently,
\begin{equation}
  C_Q2^{-h_Q}\le64\operatorname{vol}(\operatorname{cov}(Q),h_Q).
  \label{eq:overview-funding}
\end{equation}
If this inequality fails, $Q$ is \emph{deficient} and has
an applicable \emph{level increment}, our counterpart
of GKKP's float-up operation. A level increment raises
$Q$ and all its assigned elements by exactly one level,
from $h_Q$ to $h_Q+1$, without changing their assignments.

Every decrement creates a funded copy, and deleting an empty copy is a separate operation. Each decrement or increment moves its entire batch of elements by one level. After completing this movement, we determine which operations are now applicable and select the next one according to the priority rule described below. Thus, even if a copy $Q$ remains deficient after an increment, a decrement may take precedence over the increment of $Q$
and reassign some of its elements before they are raised to a higher level.

\vspace{-0.45 cm}
\paragraph{Which level supplies the priority?}
The \emph{current level} $h_Q$ is the level of every element assigned to $Q$. The \emph{accounting level} $q_Q\le h_Q$ records the most recent level at which $Q$ was funded, as explained below.
The accounting level $q_Q$ serves two purposes: it determines the priority of $Q$'s repairs and the level at which its cost is counted in the analysis. 

Every copy is funded when it is created, and we initialize
$q_Q=h_Q$. Each level increment raises $h_Q$ by one.
If the increment restores funding, we set $q_Q\leftarrow h_Q$;
otherwise, $q_Q$ remains unchanged.

Recall that a decrement always creates a fresh copy:
it never lowers the level of an existing copy or assigns
additional elements to it. Thus, an existing copy can
only lose elements, and the only operation that can
restore its funding is a level increment. Since
$q_Q=h_Q$ at creation and whenever funding is restored,
every nonempty funded copy satisfies $q_Q=h_Q$. Figure~\ref{fig:accounting-levels} illustrates how successive
increments raise $h_Q$ while $q_Q$ remains fixed, until an
increment restores funding and sets $q_Q=h_Q$.
Empty copies retain both levels until deletion.

A decrement from level $r$ has priority $r$.
An increment or deletion of $Q$ has priority $q_Q$ (before execution). We always select an applicable operation of \emph{maximum priority}, with decrements taking precedence in a tie (and a tie between deletion and increment is broken in FIFO order). Thus an increment that leaves $Q$ deficient raises its elements without raising its repair priority or changing the level where its cost is counted.
For example, if $q_Q=-4$ and $h_Q=-2$, its next increment still has priority $-4$, so if a decrement at $-3$ is applicable, then the decrement will be prioritized over the increment of $Q$ to level $-1$.

When an increment of $Q$ from $h$ to $h+1$ is selected,
no decrement at a level $r\ge h$ can be applicable:
such a decrement would have priority $r\ge h\ge q_Q$
and would take precedence over the increment. In particular,
every input set $S$ satisfies
\[
    2^h\operatorname{vol}(S\cap A(h),h)\le c(S)
\]
immediately before the increment.

Moving the elements of $Q$ to level $h+1$ may make a
decrement applicable there. The priority rule ensures
that any such decrement takes precedence over another
increment of $Q$, allowing some of its elements to be
reassigned before they move further upward.
In contrast, a multi-level jump would bypass these
intermediate checks. By restricting each increment to one level, we obtain an upper bound on the volume of elements moved into the next level, which is crucial for controlling
the increase in volume at higher levels in our approximation analysis.

On arrival of $e$, we create a fresh copy $Q$ of its
cheapest set $S_e$, assign $e$ to it, and set
$q_Q=h_Q=\ell(e)=b(e)-1$. Since $e$ has volume $1/2$
at this level, the new copy has density
$\le 64\cdot2^{b(e)-1}$ and therefore it is funded. On departure, we remove $e$ from its assigned copy but retain the copy, even if it becomes empty, until its deletion is selected.

Allowing equality in~\eqref{eq:overview-decrement} prevents any element from rising above its base level. When $\ell(e)=b(e)$, the element $e$ alone makes a decrement of $S_e$ applicable. This decrement takes
precedence over any increment that would raise $e$ further. Hence $\ell(e)\le b(e)$ holds throughout the
execution, even when some repairs remain unfinished.

For any element assigned to $Q$, we have
$2^{h_Q}\le2^{b(e)}=c(S_e)\le C_Q$. Thus
$2^{q_Q}\le2^{h_Q}\le C_Q$. This bound also holds for empty retained copies, since their levels remain unchanged until deletion.

After each input update, we execute at most $876$
internal operations in maximum-priority order, stopping
earlier if none is applicable. As our analysis shows,
any constant budget of at least $876$ suffices.
Every decrement, increment, and empty-copy deletion
counts as one operation. Since each operation changes
at most one output set and can be executed in polynomial
time, we obtain constant worst-case recourse and
polynomial worst-case update time. The main challenge is to prove that the returned cover
still satisfies the logarithmic approximation ratio even when the operation budget is exhausted and further
repairs remain applicable.

\subsection{Theorem~\ref{thm:intro-basic}: approximation without fast updates}
\label{sec:overview-batch-analysis}

Next we explain why our algorithm preserves logarithmic approximation at every update boundary, even when some operations remain applicable but not executed. We count the full cost of every retained copy, including empty and deficient copies.
Unlike GKKP's analysis, we account for the cost of each copy at its accounting level $q_Q$ rather than its current
level $h_Q$, since $q_Q$ records the most recent level at which the copy was funded.
Our goal is to recover GKKP's three cost bounds:
(1) the total cost of copies at low levels,
(2) the cost of copies at any single level, and
(3) a bound on the highest occupied level.

\vspace{-0.45 cm}
\paragraph{The retained-cost target.}

Fix an integer $i$, which we call a \emph{cutoff}.
The accounting levels $i,i+1,\ldots$ form an \emph{upper tail}.
We define the \emph{normalized retained cost} at cutoff $i$ as
\begin{equation}
  N_i=\sum_{Q:q_Q\ge i}C_Q2^{-q_Q}.
  \label{eq:overview-retained-tail}
\end{equation}

The term $C_Q2^{-q_Q}$ is the volume that a copy of
cost $C_Q$ would need to have density $2^{q_Q}$.
It remains positive even when the copy becomes empty,
and stays unchanged when an increment raises $h_Q$
without changing $q_Q$.

Why do we include all accounting levels at least $i$
in $N_i$, rather than just level $i$?
Recall that GKKP's analysis requires us to bound both
the cost of each level and the combined cost of all
low levels. The definition of $N_i$ helps us obtain
both bounds. First, since $N_i$ includes every copy
at accounting level $i$, we have
\[
    \sum_{Q:q_Q=i}C_Q
    =2^i\sum_{Q:q_Q=i}C_Q2^{-q_Q}
    \le2^iN_i.
\]
Second, by choosing $i$ below every retained accounting
level, we obtain the total normalized cost
$N_i=\sum_Q C_Q2^{-q_Q}$. Bounding this sum allows us to
bound the cost of all low levels together.

\paragraph{A comparison that changes by at most one per update.}

We seek a bound of the form $N_i\le K g_i(A)$, where $g_i(A)$ depends only on the active set $A$ and $K$ is an absolute constant. Suppose this bound holds at an update boundary (i.e. after the algorithm finishes processing the current input
update and before the next input update arrives). The next input update may violate it, either by increasing $N_i$ or by decreasing $g_i(A)$. Since we have only a constant number of operations to restore the bound, we want this violation
to be at most a constant. Therefore we seek a quantity $g_i(A)$ that changes by at most a constant per input update and remains fixed during internal operations.

A natural choice is $2^{-i}\operatorname{OPT}$, the optimum
covering cost scaled by $2^{-i}$ to match the normalization in $N_i$. However, this quantity can change by an arbitrarily large amount after a single input update.
For example, if the active set consists of only one element whose only covering set costs $M$, deleting that element reduces
$2^{-i}\operatorname{OPT}$ from $M2^{-i}$ to zero.
We instead define a covering problem in which any single element can be covered for one unit.

Let $A^{\ge i}=\{e\in A:b(e)\ge i\}$.  Defining the subset
using base levels rather than actual levels ensures that internal operations do not change it.

To cover $A^{\ge i}$, allow each input set $S$ at normalized cost $c(S)2^{-i}$ and an additional \emph{virtual singleton}
$\{e\}$ of cost one for each $e\in A^{\ge i}$.
The minimum cost of such a cover is the
\emph{augmented covering optimum}:
\begin{equation}
  g_i(A)=\min_{\mathcal T\subseteq\mathcal F}
  \left\{\sum_{S\in\mathcal T}c(S)2^{-i}
       +\left|A^{\ge i}\setminus\bigcup_{S\in\mathcal T}S\right|\right\}.
  \label{eq:overview-benchmark}
\end{equation}
The first term pays for the chosen input sets; the second
pays one unit for each element they leave uncovered. 
This covering problem is used only in the analysis: the algorithm
neither computes $g_i$ nor adds virtual singletons to its cover.

Using only virtual singletons gives a cover of cost $|A^{\ge i}|\le n_t$.
Alternatively, an optimum cover of $A$ also
covers $A^{\ge i}$ and has normalized cost
$2^{-i}\operatorname{OPT}$. Also, due to the virtual singletons used in the definition of $g_i$, it is easy to observe that each input update increases or decreases $g_i$ by at most one.

Thus
\begin{equation}
  g_i(A)\le\min\{n_t,\operatorname{OPT}/2^i\},
  \qquad |g_i(A')-g_i(A)|\le1
  \label{eq:overview-benchmark-bounds}
\end{equation}
whenever $A$ and $A'$ differ by one element.
We will use both properties of $g_i(A)$ in our analysis. Its two upper bounds allow us to recover GKKP's three cost bounds from a bound on $N_i$, while the fact that
$g_i(A)$ changes by at most one per input update helps us establish the bound on $N_i$ by induction.

We first show that the following bound, for an absolute constant $K$, is sufficient to recover GKKP's approximation guarantee:
\begin{equation}
    \boxed{N_i\le Kg_i(A)}
    \qquad\text{for every cutoff $i$ at every update boundary}.
    \label{eq:overview-cost-target}
\end{equation}

Indeed, for $A\ne\emptyset$, Equation~\eqref{eq:overview-cost-target}
gives the three bounds used in GKKP's approximation analysis:

\begin{enumerate}
    \item \textbf{Cost at a single accounting level.}
    At accounting level $i$, the total copy cost is at most 
    \[\sum_{Q:q_Q=i}C_Q
    =2^i\sum_{Q:q_Q=i}C_Q2^{-q_Q}
    \le2^iN_i\le 2^iK\frac{\operatorname{OPT}}{2^i}\le K\operatorname{OPT}.
    \]

    \item \textbf{Total cost of low accounting levels.}
    Choosing $i$ below every retained accounting level gives $\sum_Q C_Q2^{-q_Q}=N_i\le Kn_t$ (by \eqref{eq:overview-benchmark-bounds} and \eqref{eq:overview-cost-target}). Consequently, as in GKKP's analysis,
    
    \[
        \sum_{Q:\,2^{q_Q}\le\operatorname{OPT}/n_t}C_Q
        \le\frac{\operatorname{OPT}}{n_t}
            \sum_Q C_Q2^{-q_Q}
        \le K\operatorname{OPT}.
    \]

    \item \textbf{Highest occupied accounting level.}
    For any cutoff $i>\max_{e\in A}b(e)$, the subset
    $A^{\ge i}$ is empty, and hence $g_i(A)=0$.
    Equation~\eqref{eq:overview-cost-target} then forces
    $N_i=0$, ruling out all retained copies, including
    empty ones, at accounting levels above the largest
    active base.
    Thus every retained copy satisfies
    $2^{q_Q}\le\max_{e\in A}c(S_e)\le\operatorname{OPT}$.
\end{enumerate}

The first two bounds allow us to pay
$O(\operatorname{OPT})$ for all low levels together
and $O(\operatorname{OPT})$ for each higher level.
By the third bound, the only remaining accounting
levels to consider satisfy
$\operatorname{OPT}/n_t<2^i\le\operatorname{OPT}$.
There are at most $\lceil\log_2 n_t\rceil$ such levels,
giving an $O(1+\log n_t)$ approximation.
If $A=\emptyset$, then $g_i(A)=0$ for every $i$.
Any retained copy $Q$ would contribute positively to
$N_{q_Q}$, contradicting the target; hence the returned cover is empty. It remains to show how our algorithm establishes
\eqref{eq:overview-cost-target} at every update boundary.

\paragraph{Where the original greedy comparison still works.}

Although we do not restore GKKP's two invariants after every input update, the maximum-priority rule allows us to recover their roles in the approximation analysis at certain states.
Call a state \emph{clean at cutoff $i$} if no operation of priority at least $i$ is applicable, although operations of lower priority may still remain. In such a state,
we can recover the two steps of GKKP's approximation argument.

First, if a state is clean at cutoff $i$, then every retained copy with $q_Q\ge i$ must be nonempty and funded; otherwise, its deletion or increment would be applicable at priority $q_Q\ge i$.

Thus every copy contributing to $N_i$ is nonempty and funded, and hence satisfies $q_Q=h_Q$. Applying the funding inequality~\eqref{eq:overview-funding}
to each such copy gives
\begin{equation}
    C_Q2^{-q_Q}
    =C_Q2^{-h_Q}
    \le64\operatorname{vol}(\operatorname{cov}(Q),h_Q).
    \label{eq:funded}
\end{equation}

To sum these in $N_i$, we introduce the total volume of elements at
actual levels at least $i$. For any set of elements $X$, define
\[
    W_i(X)=
    \sum_{\substack{e\in X\cap A\\\ell(e)\ge i}}
        \operatorname{vol}(e,\ell(e)).
\]
Thus $W_i(X)$ is the total volume of active elements in $X$ whose
actual levels are at least $i$, with each element's volume evaluated
at its own level. In particular, $W_i(A)$ is the total volume of all
active elements whose actual levels are at least $i$.
Our goal is to prove the following:
\begin{equation}
    \boxed{N_i\le64W_i(A)\le128g_i(A).}
    \label{eq:overview-clean-bound}
\end{equation}

The copies counted in $N_i$ have disjoint assigned groups, and all
their assigned elements are at levels at least $i$. Summing
\eqref{eq:funded} over these copies gives
\[
    N_i\le64W_i(A).
\]

Next, we prove $W_i(A)\le 2g_i(A)$, thus proving the second inequality
$64W_i(A)\le128g_i(A)$ of equation~\eqref{eq:overview-clean-bound}.
Since the state is clean at $i$, no decrement is applicable at any
level $r\ge i$. By the decrement condition~\eqref{eq:overview-decrement},
the total volume of the elements of any input set $S$ at level $r$
is therefore at most $c(S)2^{-r}$. Summing these volumes over all
levels at least $i$ gives
\begin{equation}
    W_i(S)
    =\sum_{r\ge i}\operatorname{vol}(S\cap A(r),r)
    \le\sum_{r\ge i}c(S)2^{-r}
    =2c(S)2^{-i}.
    \label{eq:overview-clean-set}
\end{equation}

Now consider an optimum augmented cover of $A^{\ge i}$,
whose total cost is $g_i(A)$. Since $\ell(e)\le b(e)$,
this cover contains every active element at actual
levels at least $i$, and hence covers all the volume
counted in $W_i(A)$. Summing the above volume bounds
over the input sets and virtual singletons in this
cover gives $W_i(A)\le2g_i(A)$, completing the proof
of \eqref{eq:overview-clean-bound}.

Thus, we recover the steps of GKKP's comparison in a state, which is clean at $i$. \EMPH{Maximum-priority selection ensures that the state
is clean at $i$ before any operation of priority below
$i$ is selected.} However, the algorithm may exhaust its work budget while operations of priority at least $i$ remain applicable.

We must therefore establish the desired upper bound on $N_i$ even in states that are not clean at $i$. Next, we introduce a potential function that uppers bounds $N_i$, in those states.

\paragraph{Retained cost plus repair reserves.}
Internal operations may increase $N_i$.
For example, a decrement adds a new copy while retaining
the old copies, thereby increasing their total normalized
cost. Moreover, an increment may raise $h_Q$ without
changing $q_Q$, leaving the normalized cost unchanged.
To control the growth of $N_i$, we introduce a potential
$\Phi_i$ by adding two nonnegative terms to $N_i$:
a \emph{copy reserve} and an \emph{element reserve}.
These reserves are chosen so that every selected operation
of priority at least $i$ decreases $\Phi_i$, even when
$N_i$ increases.
\begin{equation}
\begin{aligned}
    R_i&=\underbrace{
        \sum_{Q:q_Q\ge i}C_Q2^{-h_Q}
    }_{\text{copy reserve}}
    +\underbrace{16W_i(A)}_{\text{element reserve}},
    \qquad
    \Phi_i=N_i+R_i.
\end{aligned}
\label{eq:overview-batch-potential}
\end{equation}

Instead of bounding $N_i$ directly, we aim to prove the
stronger inequality
\[
    \boxed{N_i\le\Phi_i=N_i+R_i\le Kg_i(A)}
\]
for every cutoff $i$ at every update boundary. The advantage of working with $\Phi_i$ is that every selected operation of priority at least $i$ decreases $\Phi_i$ by at least one, even if it increases $N_i$
(Lemma~\ref{lem:apx-progress}).

An arrival increases $\Phi_i$ by at most $12$: the new copy contributes $2$ to $N_i$ and $2$ to the copy
reserve, while the arriving element contributes $16\cdot\frac12=8$ to the element reserve. A departure cannot increase $\Phi_i$. Since $g_i(A)$ changes by at most one per input update,
the inequality $\Phi_i\le Kg_i(A)$ can therefore be
violated by at most $K+12$ immediately after an input
update. We will show that a constant number of repairs suffices to restore the inequality: $\Phi_i\le Kg_i(A)$. Neither $\Phi_i$ nor $g_i(A)$ is maintained by the algorithm; both are used only in the analysis.

Each of the two types of reserves pays for a different
type of operation. Consider a decrement from level $r$
to $r-1$, and let $V$ be the volume of the elements
being moved, measured at level $r$.
If $r>i$, the new copy lies at accounting level $r-1\ge i$,
so both of its copy terms are added to $\Phi_i$.
By~\eqref{eq:overview-decrement}, these terms together
contribute at most $4V$. Meanwhile, halving the volume
of the moved elements decreases the element reserve by
$8V$. Thus $\Phi_i$ decreases even though $N_i$ increases.
If $r=i$, the new copy lies below the cutoff, and the
moved elements no longer contribute to $W_i(A)$.
In both cases, all old copy contributions remain
unchanged.

For an increment of $Q$, raising $h_Q$ by $1$, halves the copy reserve $C_Q2^{-h_Q}$. Since $Q$ is deficient, it violates the funding inequality~\eqref{eq:overview-funding}. This ensures that the decrease in the copy reserve exceeds the increase in the element reserve. Deleting an empty copy simply removes both of its copy terms.

Here the choice of $q_Q$ as the priority of an increment
is important. If $q_Q\ge i$, the copy reserve that pays
for raising the elements is included in $\Phi_i$.
However, an increment with $q_Q<i$ may move elements
to actual levels at least $i$, increasing their
contribution to $\Phi_i$ while the corresponding copy
reserve is not included. We will handle such operations
separately.

We must also check that the potential, including these additional reserves, remains bounded by $O(g_i(A))$ in a state clean at $i$.
In a state clean at $i$, every copy counted in $\Phi_i$ satisfies $q_Q=h_Q$, so its copy
reserve equals its normalized cost. Using the preceding
bounds on normalized cost and assigned volume, we obtain
\[
    \Phi_i=2N_i+16W_i(A)
    \le144W_i(A)
    \le288g_i(A).
\]
Thus, in a state clean at $i$, we have
$\Phi_i=O(g_i(A))$, accounting for both the retained
cost and the reserves.

If the state is not clean at $i$, maximum-priority
selection ensures that the next selected operation
has priority at least $i$ and therefore decreases
$\Phi_i$. If the state is clean at $i$, any operation selected has priority below $i$ and may increase $\Phi_i$. We must therefore show that $\Phi_i=O(g_i(A))$ holds immediately \emph{after} such an operation, even if the resulting state is no longer clean at $i$.

\paragraph{Lower-priority work: a fresh bound rather than accumulated losses.}
The preceding argument guarantees a decrease in $\Phi_i$
only for operations of priority at least $i$.
Consider an increment of a copy $Q$ with
$q_Q<i\le h_Q+1$. Raising its assigned elements may
increase the element reserve counted in $\Phi_i$,
while the corresponding decrease in the copy reserve
is not counted, since $q_Q<i$.

Why will this increase be bounded? Consider
an increment from level $i-1$ to $i$. Before the increment, none of the moved elements contributes to $W_i(A)$, and cleanliness at $i$ gives no bound on the volume at level
$i-1$. However, the priority rule ensures that no decrement at the source level $i-1$ is applicable; otherwise, it would take precedence over the increment.
Hence, by~\eqref{eq:overview-decrement}, every input set $S$ contains at most $c(S)2^{-(i-1)}$ volume at that level.
Since the increment moves elements up by only one level, their volume at most doubles.

Thus, the priority rule bounds the volume at the source level, and the one-level movement rule bounds how much volume the increment can add to $W_i(S)$. Using these two facts, we show that $\Phi_i=O(g_i(A))$ holds after the operation, even if $\Phi_i$ increases.

Maximum-priority selection ensures that the state is clean at $i$ before any operation of priority below $i$ is selected. A decrement or deletion of priority below $i$ leaves all contributions to $\Phi_i$ unchanged. The only operation we need to consider is a level increment.

Consider an increment of a copy $Q$ that moves all its
assigned elements, denoted by $X$, from level $h$ to
$h+1$. Since this increment has been selected, no decrement
at level $h$ can be applicable; otherwise, it would take
precedence. Thus, for every input set $S$,
\[
    \operatorname{vol}(S\cap X,h)
    \le\operatorname{vol}(S\cap A(h),h)
    \le c(S)2^{-h}.
\]

Recall that $W_i(S)$ counts only the volume of elements
of $S$ at levels at least $i$. Therefore, the increment
can affect $W_i(S)$ only if its destination level satisfies
$h+1\ge i$, or equivalently, $h\ge i-1$.
Since moving up by one level doubles the volume,
the total volume of the moved elements belonging to $S$
at their new level is at most
\[
    2\operatorname{vol}(S\cap X,h)
    \le2c(S)2^{-h}
    \le4c(S)2^{-i}.
\]
Before the increment, the state was clean at $i$,
so $W_i(S)\le2c(S)2^{-i}$ by
\eqref{eq:overview-clean-set}. Adding the maximum
possible increase of $4c(S)2^{-i}$ gives
\begin{equation}
    W_i(S)\le6c(S)2^{-i}
    \qquad\text{after the increment}.
    \label{eq:overview-low-volume}
\end{equation}

This explains why we restrict each increment to one level. If an increment moves elements to a level at least $i$, its source level must be at least $i-1$. The priority rule bounds the volume at the source level,
and the one-level restriction ensures that this volume only doubles. Together, they bound the increase in $W_i(S)$ by $4c(S)2^{-i}$, for each input set $S$.

Since the state is clean at $i$ before the increment,
every copy with $q_Q\ge i$ is funded. The selected
increment has priority below $i$ and therefore does not
affect any of these copies. The only copy that may
start contributing to $\Phi_i$ is the one being raised,
if its accounting level advances to at least $i$.
However, its accounting level advances only when funding
is restored. Thus, after the increment, every copy with
$q_Q\ge i$ is funded and satisfies $q_Q=h_Q$.

We can therefore bound the copy contributions by their
assigned volume, just as we did in a clean state.
Every element counted in $W_i(A)$ after the increment
has actual level at least $i$. Since $\ell(e)\le b(e)$,
its base level is also at least $i$, so it is covered
by an optimum augmented cover of $A^{\ge i}$.

By~\eqref{eq:overview-low-volume}, each input set in
this cover now contains at most six times its normalized
cost in volume at levels at least $i$.
A virtual singleton still covers an element of volume
at most one. Summing these bounds over the augmented
cover gives $W_i(A)\le6g_i(A)$. Hence,
\[
    \Phi_i=2N_i+16W_i(A)
    \le144W_i(A)
    \le864g_i(A).
\]
Combining this with the earlier bound for clean states,
we conclude that
\begin{equation}
    \Phi_i\le864g_i(A)
    \quad\text{in a state clean at $i$ and after any selected
    operation of priority below }i.
    \label{eq:overview-low-operation}
\end{equation}

Note that we bound the entire resulting potential even if the increment makes the state no longer clean at $i$. Before the scheduler can select another operation of priority below $i$, all applicable operations
of priority at least $i$ must again have been processed. The same bound therefore applies after each lower-priority operation, without accumulating an error.

Whenever the selected operation has priority at least $i$, the formal proof in
Lemma~\ref{lem:apx-progress} establishes that every such operation decreases $\Phi_i$ by at least one.

\vspace{-0.45 cm}
\paragraph{Repair only the new excess.}

We now combine the two properties established above. During internal operations, $g_i(A)$ remains fixed. An operation of priority below $i$ keeps
$\Phi_i\le864g_i(A)$ (by \eqref{eq:overview-low-operation}), while an operation of priority at least $i$ decreases $\Phi_i$ by at least one. Thus, once the inequality $\Phi_i\le864g_i(A)$ holds, every subsequent internal operation preserves it. Only an input update can violate this inequality.
Whenever it is violated, the state cannot be clean at $i$, so the scheduler selects an operation of priority at least $i$ and decreases $\Phi_i$ by at least one.

We choose $K=864$ and assume inductively that
$\Phi_i\le Kg_i(A)$ holds at the preceding update boundary.

First, we bound how much one input update can violate this inequality. An arrival increases $\Phi_i$ by at most $12$: its new copy is created with $q_Q=h_Q=b(e)-1$,
so its normalized cost and copy reserve are both $2$, while the arriving element contributes $16\cdot\tfrac12=8$. A departure cannot increase $\Phi_i$.
Since one input update changes $g_i$ by at most one, it creates at most $K+12$ excess above the desired bound.
We need to remove only this excess, not the entire potential.

While $\Phi_i>Kg_i(A)$, the state cannot be clean at $i$: a clean state would give $\Phi_i\le864g_i(A)$. Maximum-priority selection therefore chooses an operation
of priority at least $i$, decreasing $\Phi_i$ by at least one. Since $g_i(A)$ stays fixed during internal operations,
the excess above $Kg_i(A)$ decreases by at least one, or becomes zero.

Once $\Phi_i\le Kg_i(A)$ holds, every remaining internal
operation of the current update preserves this inequality.
An operation of priority at least $i$ decreases $\Phi_i$; an operation below $i$ leaves $\Phi_i\le864g_i(A)\le Kg_i(A)$. 
Thus, for $E_i=\max\{\Phi_i-Kg_i(A),0\}$,
\begin{equation}
  E_i^{\mathrm{after}}\le\max\{E_i^{\mathrm{before}}-1,0\}.
  \label{eq:overview-batch-excess}
\end{equation}

Hence $K+12=876$ operations suffice to restore the bound.
If no operation is applicable before the budget is
exhausted, the state is clean at $i$ and the bound
already holds.

There is \emph{one budget for all cutoffs}. Whenever the bound at cutoff $i$ is violated, an operation of priority
at least $i$ must be applicable.

The maximum-priority scheduler therefore selects an operation whose priority is at least as large as every
cutoff at which the bound is violated.
Consequently, the same operation makes progress toward restoring all currently violated bounds, while preserving
those that are already satisfied.
A single constant budget thus establishes
$N_i\le\Phi_i\le Kg_i(A)$ for every $i$ simultaneously
at each update boundary.

As explained at the beginning of this subsection, this inequality recovers GKKP's three cost bounds and gives an $O(1+\log n_t)$ approximation.
A finer analysis over individual sets in an optimum cover sharpens this to $O(1+\log\Delta_t)$, where
$\Delta_t=\max_{S\in\mathcal F}|S\cap A_t|$.
Section~\ref{sec:approximation} gives the full proof.

\subsection{Theorem~\ref{thm:intro-fast}: volume flooring and fast updates}
\label{sec:overview-fast-algorithm}
\label{sec:overview-fast}

Our first algorithm bounds the number of copy additions and deletions per input update. However, a single decrement or increment may still require moving a large number of elements.
For example, consider a unit-cost set $S$ with exactly
$4^d$ elements at level $-d$, each with base zero.
Each element has geometric volume $2^{-d}$, so the
batch has total volume $2^d$ and satisfies the
decrement condition~\eqref{eq:overview-decrement}
at equality.

Executing this decrement creates only one new copy
but moves all $4^d$ elements.
Although the decrease in volume allows us to pay for the creation of the new copy, the number of elements moved is $2^d$ times the total volume of the batch. The difficulty is that individual elements can have arbitrarily small volumes, so bounding the total volume does not sufficiently bound the number of elements moved.

\paragraph{Flooring makes volume control the number of elements.}

To overcome this difficulty, we impose a lower bound
on the volume of every element.
Let $N\ge2$ be a known upper bound on the number of
active elements. Set $L=\lceil\log_2(2N)\rceil$ and
$\eta=1/L$, and replace geometric volume by
\[
    \operatorname{vol}(e,i)
    =\max\{2^{i-b(e)},\eta\}.
\]

We call $\eta$ the \emph{volume floor}.
We use this new definition of volume in both the decrement and funding conditions.
Since every element now has volume at least $1/L$, for any batch $X$ at level $i$, we have
\begin{equation}
    |X|\le L\operatorname{vol}(X,i).
    \label{eq:overview-floor-cardinality}
\end{equation}

Suppose we charge $1/L$ work points for moving one element by one level. Then the charge for moving every element of $X$ once is $|X|/L\le\operatorname{vol}(X,i)$.
Thus the total volume of a batch is now sufficient to account for the work required to move its elements.

Flooring alone, however, does not bound the number of
elements moved during a single input update. To obtain
a worst-case bound on this number, we must be able to
stop a decrement or increment before all its elements
have been moved, and resume it during later updates.
We explain next how to do this.

\paragraph{Moving elements one at a time.}

\emph{Level decrements.}
Recall that a decrement at $(S,r)$ creates a fresh
copy of $S$ at level $r-1$ and transfers all elements
of $S\cap A(r)$ to it.
We now separate the creation of the copy from the
individual element transfers.

An \emph{opening} creates a fresh copy $Q$ of $S$
with $q_Q=h_Q=r-1$, but does not immediately assign
any element to it. Instead, we record the elements
to be transferred in a list $P_Q=S\cap A(r)$,
which we call the \emph{pending list} of $Q$.
The elements in this list remain assigned to their
previous copies until they are transferred to $Q$.

A \emph{decrement continuation} moves one element
from $P_Q$ to $Q$, lowering its actual level from
$r$ to $r-1$. The element is then removed from
its previous copy and from $P_Q$.
Later arrivals do not join the pending list, and
a departing element is removed from the list if
it belongs to it.
As long as $P_Q$ is nonempty, the new copy cannot
be deleted. Since each pending element remains
covered by its previous copy until its transfer,
coverage is preserved throughout the decrement.

\smallskip

\emph{Level increments.}
When an increment is executed one element at a time,
the assigned elements of a copy may temporarily lie
at two consecutive levels. We therefore use $h_Q$
to denote the \emph{destination level} of $Q$ and
maintain two lists of assigned elements:
\begin{itemize}
    \item 
    $U_Q$, containing the elements already at level $h_Q$;
    \item
    $R_Q$, containing the elements still at level $h_Q-1$
    and waiting to move up to $h_Q$.
\end{itemize}

We call a copy \emph{uniform} if both $P_Q$ and $R_Q$
are empty. In this case, all its assigned elements
are at level $h_Q$, and no element is waiting to be
transferred to it.

Only a nonempty, uniform, deficient copy can start
an increment. When the increment starts, we increase
$h_Q$ by one, move its assigned elements from $U_Q$
to $R_Q$, and immediately raise the first element to
the new level, moving it back to $U_Q$.
Each subsequent \emph{increment continuation} raises
one more element from $R_Q$ to $U_Q$.
We do not retest the funding condition until all
remaining waiting elements have been moved.

Once a nonempty copy becomes uniform again, we check
whether it is funded. If it is still deficient, another
increment becomes applicable. If it is funded and
$q_Q<h_Q$, a separate operation, called a \emph{commit},
becomes applicable at priority $q_Q$. When selected,
the commit sets $q_Q\leftarrow h_Q$ without changing
any element's assignment or level.
An empty uniform copy is eligible for deletion.

Thus, unlike in the slower algorithm, the accounting
level $q_Q$ may differ from $h_Q$ even when the copy
is funded, since its commit may still be pending.
Nevertheless, every assigned element satisfies
$q_Q\le\ell(e)\le h_Q$.

Figures~\ref{fig:increment-lists}
and~\ref{fig:decrement-lists} illustrate how these
unfinished increments and decrements are processed.

\smallskip

\emph{Priorities of individual operations.}
As in the slower algorithm, we select an applicable
operation of maximum priority.
An opening and each of its downward transfers have
priority equal to their source level, whereas
starting increments, increment continuations,
commits, and deletions have priority $q_Q$.
Among operations of equal priority, we first give
preference to decrement continuations, then to
openings, and finally to the remaining operations.

This ordering ensures that an element waiting to be
transferred to a new copy cannot be selected for
another decrement or moved upward by its current
copy before its transfer.
Indeed, if the element is pending at level $r$,
its decrement continuation has priority $r$.
Any other opening involving this element also has
priority $r$, while an increment of its current copy
has priority at most $r$.
In both cases, the pending transfer takes precedence.

\paragraph{Bounding the work per input update.}

Having defined the individual operations, we now
assign their work charges. We charge one work point
for each opening, deletion, or commit, and $1/L$
work points for each individual element movement.

After each input update, we execute operations in
maximum-priority order using a constant work budget.
If the next selected operation does not fit within
the remaining budget, we stop and return the current
cover. This allows us to execute only a prefix of
the element movements of a decrement or increment
during an input update.

Since a copy addition or deletion costs one work
point, a constant budget allows only $O(1)$ set changes per input update. Similarly, since moving one element costs $1/L$ work points, the same budget allows only $O(L)=O(\log N)$ element movements.

The main idea is that by imposing a lower bound on element volumes and executing movements individually, we can use the same work budget to bound both the number of copy changes and the number of elements
moved. In the next subsection, we show that a budget of $513$ work points per input update suffices to preserve the logarithmic approximation ratio.

\paragraph{From movements to running time.}
Section~\ref{sec:implementation} shows how to maintain
the lists of elements that may be moved together.
When a decrement begins, the algorithm records its
entire batch by changing a list header in constant
time, without visiting the individual elements.
Each subsequent element movement requires updating
at most $f$ incidences.

However, an element movement can also change which
operations are applicable. To maintain the desired
update time, we must process these changes and find
the next operation of maximum priority efficiently.
For this purpose, we partition the integer priorities
into blocks of consecutive levels. The key observation
is that the priorities affected by an internal operation
can be located using a constant number of neighboring
blocks. Thus, each queue change takes constant time,
without searching through all occupied priorities.
By maintaining a pointer to the largest occupied block,
the scheduler also selects the next operation in
constant time. See section \ref{sec:implementation} for further details.

Hence the scheduler takes constant time per queue
change and per selected operation, with an additional
$O(\log N)$ time per input update. Since we perform
$O(\log N)$ element movements and each requires
$O(f)$ work, the total worst-case update time is
$O(f\log N)$, with $O(1)$ worst-case recourse.
Section~\ref{sec:implementation-unknown-capacity}
removes the need to know $N$ in advance.

\subsection{Theorem~\ref{thm:intro-fast}: approximation with floored volumes}
\label{sec:overview-fast-analysis}

As in our previous algorithm, it suffices to prove $N_i=O(g_i(A))$ for every cutoff $i$ at every update boundary. We follow the same approximation argument, but moving elements individually and flooring their volumes require three changes to the potential function.

\paragraph{Paying for a new copy before moving its elements.}
In our previous algorithm, the decrease in element volumes during a decrement pays for the newly created copy.
However, an opening in the faster algorithm creates a copy without moving any element.

To pay for the new copy, we reduce the contribution of an element as soon as it becomes pending. Specifically, its volume contribution is $\alpha_e\operatorname{vol}(e,\ell(e))$, where
\[
    \alpha_e=
    \begin{cases}
        8, & \text{if $e$ is pending},\\
        16, & \text{otherwise}.
    \end{cases}
\]
For each retained copy $Q$, we include twice its normalized cost, i.e. $2C_Q2^{-q_Q}$, and the previously defined copy reserve $C_Q2^{-h_Q}$.

Consider an opening at $(S,r)$, and let
$V=\operatorname{vol}(S\cap A(r),r)$. Since the decrement condition gives $c(S)2^{-r}\le V$, the new copy contributes $6c(S)2^{-r}\le6V$ to the potential. Meanwhile, making these elements pending reduces their total contribution from $16V$ to $8V$.
Thus, the decrease of $8V$ pays for the new copy and reduces the potential by at least $2V$. The priority rule ensures that none of the selected elements was already pending, so the same decrease cannot be used to pay for two openings.

\paragraph{Paying for unfinished increments.}
The copy reserve $C_Q2^{-h_Q}$ halves when an increment
starts, but remains unchanged during its continuations.
To pay for these subsequent movements, we introduce
a reserve of $16\operatorname{vol}(R_Q,h_Q)$ for the
waiting elements, evaluating their volumes at the
destination level.

Consider an increment continuation that moves an
element whose volume increases from $v$ to $v'$.
Removing the element from $R_Q$ decreases the waiting
reserve by $16v'$, while its own volume contribution
increases by $16(v'-v)$. The combined decrease is
therefore
\[
    16v'-16(v'-v)=16v.
\]
When an increment starts at level $h$, deficiency gives
$C_Q2^{-h}>64V$, where $V$ is the assigned volume.
Halving the copy reserve releases more than $32V$,
which is sufficient to create the waiting reserve,
since the volume at the destination is at most $2V$.

The total contribution of a retained copy $Q$ is now
\[
    Z_Q=2C_Q2^{-q_Q}+C_Q2^{-h_Q}
        +16\operatorname{vol}(R_Q,h_Q),
\]
all counted at its accounting level $q_Q$.

\paragraph{Paying for movements at the volume floor.}
When a decrement continuation moves an element from
level $r$ to $r-1$, its coefficient increases from
$8$ to $16$, since it is no longer pending.
Without flooring, its volume halves, and these
two changes cancel each other.
With flooring, however, the volume may remain unchanged,
and the element's contribution may increase by at most
$8\eta$:
\[
    16\operatorname{vol}(e,r-1)
    -8\operatorname{vol}(e,r)\le8\eta.
\]
We therefore need a reserve that decreases with each
downward movement, regardless of the element's volume.

Section~\ref{sec:fast-algorithm} shows that every active
element satisfies $b(e)-L\le\ell(e)\le b(e)$.
We assign each element an additional contribution of
$12\eta$ at every integer level from $b(e)-L$ through
its actual level $\ell(e)$.

A downward movement removes one such contribution,
outweighing the possible increase of $8\eta$ and
decreasing the potential by at least $4\eta$.
An upward movement adds a contribution of $12\eta$,
but, as shown above, decreases the other contributions
by at least $16\eta$. Thus an upward movement also
decreases the potential by at least $4\eta$.
Since each element has at most $L+1$ such contributions
and $\eta=1/L$, its total additional reserve is $O(1)$.

\paragraph{The new potential function.}
Combining the contributions defined above, we obtain
\[
\begin{aligned}
    \Phi_i={}&
    \sum_{Q:q_Q\ge i} Z_Q
    +\sum_{\substack{e\in A\\\ell(e)\ge i}}
        \alpha_e\operatorname{vol}(e,\ell(e))
    +12\eta\sum_{\substack{e\in A\\\ell(e)\ge i}}
        \bigl(\ell(e)-\max\{i,b(e)-L\}+1\bigr).
\end{aligned}
\]
The first two terms count the copy and volume contributions
at levels at least $i$, while the last term counts the
additional contributions of $12\eta$ at these levels.
Since $Z_Q$ includes twice the normalized cost of $Q$,
we have $2N_i\le\Phi_i$.

As in the slower analysis, the levels at which these
contributions are counted ensure that, for every selected
operation of priority at least $i$, the decreases in the
reserves compensate for any increase in $\Phi_i$.
The formal proof shows that each such operation
decreases $\Phi_i$ by at least its work charge.

\paragraph{Bounding the potential in a clean state.}
As in the analysis of our previous algorithm, in a state clean at $i$,
every copy with $q_Q\ge i$ is funded.
Moreover, it is uniform and satisfies $q_Q=h_Q$, since otherwise a continuation or commit would be applicable at priority at least $i$. Consequently,
\[
    Z_Q=3C_Q2^{-h_Q}
    \le192\operatorname{vol}(\operatorname{cov}(Q),h_Q).
\]
Including the elements' own volume contributions,
the same argument as before bounds these contributions
by $208W_i(A)$, where $W_i(A)$ now uses floored volumes.

It remains to bound the additional reserve entries of size $12\eta$. Although the total reserve of each element is $O(1)$, its volume can be as small as $1/L$. Bounding its entire reserve in terms of its volume could therefore introduce an additional factor of $L$. Instead, $\Phi_i$ counts only those reserve entries placed at levels at least $i$. Thus, an element at actual level $r\ge i$ contributes at most $r-i+1$ such entries to $\Phi_i$.
Using the same volume bound as in the slower analysis,
together with $\operatorname{vol}(e,r)\ge\eta$, the
additional contribution of the elements of an input
set $S$ is at most
\begin{equation}
\begin{aligned}
 &12\eta\sum_{\substack{e\in S\cap A\\\ell(e)\ge i}}
       (\ell(e)-i+1)\\
 &\qquad\le
 12\sum_{r\ge i}(r-i+1)
       \operatorname{vol}(S\cap A(r),r)\\
 &\qquad\le
 12c(S)2^{-i}\sum_{d\ge0}(d+1)2^{-d}\\
 &\qquad=48c(S)2^{-i}.
\end{aligned}
\label{eq:overview-fast-geometric-sum}
\end{equation}
Thus, although the number of contributions increases
linearly with the distance above the cutoff, the volume
bound decreases geometrically. This allows us to bound
their total contribution without losing another
logarithmic factor.

Including all contributions, each input set accounts
for at most $(2\cdot208+48)c(S)2^{-i}=464c(S)2^{-i}$,
and each virtual singleton accounts for at most
$208+12\eta(L+1)\le226$.
The augmented-cover comparison from the slower analysis
therefore gives $\Phi_i\le464g_i(A)$ in a state clean
at $i$.

\paragraph{Bounding the potential after lower-priority operations.}
As before, the state is clean at $i$ immediately before
any operation of priority below $i$ is selected.

An opening, decrement continuation, or deletion of
priority below $i$ leaves $\Phi_i$ unchanged.
A commit may increase $\Phi_i$ by advancing a copy's
accounting level, but the resulting state remains
clean at $i$, so the preceding bound still holds.

An upward movement of priority $q_Q<i$ leaves $q_Q$
unchanged, so the copy's contribution remains outside
$\Phi_i$. Since only one element moves, the potential
can increase by at most $16+12\eta\le22$.

If such an increase occurs, the moved element reaches
a level at least $i$, implying that its base is also
at least $i$. Covering this element in the augmented
covering problem costs at least one, so $g_i(A)\ge1$.
Consequently,
\[
    \Phi_i\le464g_i(A)+22\le486g_i(A).
\]
Thus the potential remains bounded by $O(g_i(A))$
after every selected operation of priority below $i$,
as required by the induction used in the slower
analysis.

\paragraph{Completing the analysis.}
We have recovered both properties of the potential
used in the slower analysis: operations of priority
at least $i$ decrease $\Phi_i$ by at least their work
charges, while selected operations of priority below
$i$ leave $\Phi_i\le486g_i(A)$.

An arrival increases $\Phi_i$ by at most $26$, and a
departure cannot increase it.
Since $g_i(A)$ changes by at most one per input update,
choosing $K=486$ gives an initial violation of at most
$486+26=512$.

The same induction as in the slower analysis now
applies, with each operation's work charge replacing
one in Equation~\eqref{eq:overview-batch-excess}.
A budget of $513$ work points suffices, since less than
one point remains unused when processing stops due to
the budget. Hence, we obtain
\[
    \boxed{2N_i\le\Phi_i\le486g_i(A)}
\]
for every cutoff $i$ simultaneously at every update boundary. The same cost summation as in the slower analysis gives the desired logarithmic approximation.

Section~\ref{sec:fast-analysis} gives the full proof,
Section~\ref{sec:fast-implementation} establishes the
update-time bound, and
Section~\ref{sec:implementation-unknown-capacity}
removes the need to know $N$ in advance.
\footnote{OpenAI's GPT-6 Astra model played a central role
in developing the potential functions $\Phi$ used to analyze
our two algorithms, as detailed in the AI methodology statement.}

\section{The algorithm}
\label{sec:algorithm}

We start from the volume-based constant-amortized-recourse algorithm
of Gupta et al.~\cite{GKKP17}, which we call the \emph{GKKP algorithm}.
We first focus on logarithmic approximation and constant worst-case recourse, and address update time later. Each internal operation reassigns an entire batch of elements, raises a copy together with
all its assigned elements, or deletes an empty copy. To keep recourse constant, we perform only a constant number of these operations after each input update. We may therefore stop while some retained copies are empty or still need repairs. The challenge is to show that the
total cost of all retained copies remains within a logarithmic factor of the optimum.

\subsection{GKKP dynamic greedy algorithm and our modifications}
\label{sec:algorithm-gupta}

\subsubsection{The GKKP algorithm in a nutshell}

In this subsection, $\mathcal F$ is the input set family and $c(S)>0$ is the input cost of $S$. Let $A_t$ be the active elements, $n_t=|A_t|$, and $\mathcal S_t$ the collection of selected set copies. We write $Q$ for a copy and $S_Q$ for its underlying input set to
distinguish different copies of the same set. Each active element is assigned to one copy containing it. Following their notation, write
\[
    \phi_t(e)=Q,
    \qquad
    \operatorname{cov}_t(Q)=\{e\in A_t:\phi_t(e)=Q\}.
\]
The assigned subsets partition $A_t$: each element has one owner, although several selected sets may contain it. The \emph{physical cover} contains an input set $S$ exactly when at least one copy of $S$ is retained. Let $\mu_t(S)=|\{Q\in\mathcal S_t:S_Q=S\}|$ for this number
of copies. Adding or deleting a copy changes the physical cover by at most one set; changing assignments of some elements alone, does not change the physical cover.

For each element $e$, fix a minimum-cost input set $S_e$ containing it.
Define the element's \emph{base level} and its \emph{volume evaluated
at level $i$} by
\[
    b(e)=\lfloor\log_2 c(S_e)\rfloor,\qquad
    \operatorname{vol}(e,i)=2^{i-b(e)},\qquad
    \operatorname{vol}(X,i)=\sum_{e\in X}\operatorname{vol}(e,i).
\]
The base is fixed by the cheapest covering cost. Volume is a
level-dependent weight: it equals one at the base and doubles with
each unit increase in level. The expression $\operatorname{vol}(X,i)$
evaluates every element of $X$ at $i$, regardless of its current level.
The \emph{level-$i$ density} of a nonempty copy is its cost per unit
assigned volume, evaluated at level $i$:
\[
    \rho_t(Q,i)=
    \frac{c(S_Q)}{\operatorname{vol}(\operatorname{cov}_t(Q),i)}.
\]
Each copy has a \emph{density level}, shared by its assigned elements. Let $L_t(i)$ be set of the copies at level $i$ and $A_t(i)$ be the active elements present at time $t$, assigned to some set in level $i$. After each input update, GKKP restores the \emph{density-range} and \emph{stability} conditions, respectively:
\begin{align}
    2^i\le\rho_t(Q,i)\le2^{i+10}
    &\qquad(Q\in L_t(i)),
    \label{eq:algorithm-gupta-range}\\
    \frac{c(S)}{\operatorname{vol}(S\cap A_t(i),i)}\ge2^i
    &\qquad(S\in\mathcal F,\ i\in\mathbb Z).
    \label{eq:algorithm-gupta-stability}
\end{align}
A ratio with zero denominator is interpreted as $+\infty$.

On arrival of $e$, GKKP creates a fresh copy of $S_e$ at level $b(e)$
and assigns $e$ to it. On departure, it removes $e$ from its assigned
copy and immediately deletes that copy if it becomes empty.
A surviving copy whose density exceeds $2^{i+10}$ at its current
level $i$ \emph{floats up}: it and all its assigned elements move to
the highest level $j$ satisfying
$2^j\le\rho_t(Q,j)\le2^{j+10}$.

After either update, the procedure \textsc{Stabilize} repeatedly
chooses a pair $(S,i)$ violating
\eqref{eq:algorithm-gupta-stability}. It adds a new copy of $S$,
reassigns the entire batch $X=S\cap A_t(i)$ to it, and places the
copy at the highest admissible level $i^\star<i$, where
\[
    2^{i^\star}
    \le \frac{c(S)}{\operatorname{vol}(X,i^\star)}
    \le 2^{i^\star+10}.
\]
Reassigning $X$ can empty previous copies or increase the densities
of their surviving assigned elements. GKKP therefore deletes
the empty copies and floats up those violating their upper
density bounds before choosing the next stabilization.
The procedure stops only when no violating pair remains and no float ups are needed. Gupta et al.\ prove that this algorithm terminates, gives an $O(1+\log n_t)$ approximation, and performs $O(1)$ amortized
set changes per update.

\subsubsection{A naive deamortization attempt}
\label{sec:algorithm-naive}

A natural attempt to deamortize the GKKP algorithm is to spread
its repair operations across successive input updates. Retain
GKKP's rules for stabilization batches and float-up destinations,
but allow only constantly many copy additions and deletions after
each update, postponing the remaining repairs.

The procedure below preserves coverage (and hence feasibility)
and bounds the number of set changes per update. The \emph{key
challenge} is to preserve the approximation ratio when we
stop while further stabilizations, float ups, or deletions are
still applicable.

\paragraph{A budget for set changes.}
Fix an integer constant $B\ge2$. After each input update, allow at
most $B$ repair changes, each adding or deleting one copy; this
allowance is the \emph{repair budget}. On arrival of an element $e$, first create GKKP's fresh cheapest-set copy at the arriving element's base; this initial copy is outside that repair budget. On departure, remove
the element from its assigned copy, but do not delete the copy immediately after it becomes empty. Append newly applicable repairs to a FIFO queue. Before executing a queued repair, check its condition in the current state and discard the entry if it is no longer applicable.
A queued stabilization recomputes its batch and destination from the current state, installs a fresh copy, and reassigns the entire batch using GKKP's rule. Any resulting empty-copy deletion or float up is
queued separately. A queued float up moves all surviving assigned elements directly to GKKP's chosen level, without changing copies.
Charge one budget unit per copy addition or deletion and none for float ups. Stop when the budget is exhausted or no applicable repair remains, retaining the deferred repairs for later updates. No bound is imposed on element movements. Note that coverage is always preserved. Recourse is at most $B+1$ on arrival and $B$ on departure; the remaining issue is its approximation ratio.

\paragraph{How this approach can blow up the approximation.}
Performing the repairs using a FIFO queue may delete old, cheap copies while postponing a reassignment
that would make many expensive copies redundant. For example, see the following instance: 

 Let $k$ be a large enough integer with $k-1=2^h$ for an integer $h\ge1$. Insert $k$ elements first one by one, each with a singleton set of cost $2^{-h}=1/(k-1)$, and give their common set $S_0$ cost $1$. Each arrival starts at level $-h$ with volume one. After $k$ arrivals, $S_0$ violates stability for the first time at level $-h$. This stabilization opens a copy of $S_0$ and empties all $k$ singleton copies. The opening uses one repair-budget unit, leaving at most $B-1$ units for deletions. Hence at least $D=k-B+1$ old deletions remain queued when that update ends.

Now insert $T=\lfloor k/(2B)\rfloor>1$ new elements, each with a distinct singleton set of cost $1$, all belonging to another set $S^\star$ of cost $2$. These elements start at level $0$ with volume $1$, so stabilization of $S^\star$ becomes ready after three arrivals. Its stabilization opening is queued behind the old deletions. 

After these $T$ further updates, at least
$D-BT\ge k/2-B+1>0$ old deletions remain ahead of the stabilization for $S^\star$. Hence all $T$ new singleton sets are still selected.Writing $\mathcal C$ for the current physical cover, we have
\[
    \operatorname{cost}(\mathcal C)\ge T,
    \qquad \operatorname{OPT}\le c(S_0)+c(S^\star)=3,
    \qquad
    \frac{\operatorname{cost}(\mathcal C)}{\operatorname{OPT}}
    \ge\frac{T}{3}=\Omega(k/B).
\]
For fixed $B$, the current number of elements is $n_{k+T}=k+T=\Theta(k)$,
so the ratio is $\Omega(n_{k+T})$, not $O(\log n_{k+T})$.
The problem is how repairs are chosen: the budget is spent deleting cheap empty copies, delaying a reassignment that would prevent cost-one singleton sets from accumulating. We therefore need a rule that gives such reassignments priority over those deletions.

\subsubsection{Our deamortization approach: a maximum-priority scheduler}
\label{sec:algorithm-deamortization}

We now describe our algorithm. Write $c_0(S)$ for the original cost, denoted by $c(S)$ in the preceding discussion, and round upward:
\[
    H(S)=\lceil\log_2 c_0(S)\rceil,
    \qquad c(S)=2^{H(S)}.
\]
Since $c_0(S)\le c(S)<2c_0(S)$, rounding loses at most a factor two
in approximation. From now on, costs, cheapest sets, and bases refer
to the rounded instance. Fix a cheapest set $S_e$ deterministically
and put $b(e)=H(S_e)$, so $c(S_e)=2^{b(e)}$.
We retain the geometric volume $\operatorname{vol}(e,i)=2^{i-b(e)}$;
no volume floor is used in this batch algorithm.

We make \EMPH{two major modifications}. First, each stabilization or
float up moves its elements by exactly one level. Second, we replace
FIFO selection by a \emph{maximum-priority} rule, using a separate
accounting level for repairs of existing copies.

\paragraph{Modification 1: one-level movements.}
We replace GKKP's movements across several levels by
single-level operations, as follows.
A \emph{level decrement} is a stabilization that reassigns a batch
to a fresh copy one level below its current level. A \emph{level
increment} is a float up that moves a copy and all its assigned
elements up one level, without changing any assignments.

We write $C_Q=c(S_Q)$. Each retained copy has a \emph{current level}
$h_Q$, shared by all its assigned elements. The \emph{actual level}
of $e$ is therefore $\ell(e)=h_{\phi_t(e)}$.
An empty copy retains its level until it is deleted.

\medskip
\noindent\textbf{Level decrement (stabilization).}
This operation regroups already-covered elements under a fresh copy.
For an input set $S$ and an integer $r$, we allow equality
in GKKP's strict stabilization test. At an element's base,
its cheapest set then offers a decrement that takes precedence
over raising that element. Thus the bound $\ell(e)\le b(e)$
used in GKKP's approximation argument holds throughout our
execution, even when we stop before full stabilization.
The decrement is applicable when
\begin{equation}
    2^r\operatorname{vol}(S\cap A_t(r),r)\ge c(S),
    \label{eq:algorithm-capture}
\end{equation}
where $A_t(r)=\{e\in A_t:\ell(e)=r\}$. We call \eqref{eq:algorithm-capture} the \emph{opening condition}. GKKP algorithm may move a stabilization
batch several levels down. Our decrement moves it
\EMPH{exactly one level down}, from $r$ to $r-1$.
The condition is tested even when a copy of $S$ is already retained.
When $(S,r)$ is selected, let $X=S\cap A_t(r)$. Install a fresh copy
$Q$ of $S$ at $h_Q=r-1$ and assign every element of $X$ to it:
\[
    \phi_t(e)\leftarrow Q
    \qquad(e\in X).
\]
Afterward, $\operatorname{cov}_t(Q)=X$ and all its elements are
at level $r-1$. This placement need not restore GKKP's full
density range: further decrements may be applicable, but each
requires a separate selection.

Previous copies lose their assigned elements in $X$ and keep
their levels. Their deletions or increments are not performed
as part of this decrement. Consequently, a decrement need not
reduce the cover cost immediately: its new set can coexist
with all the previous sets, including those whose copies
have become empty.

In this algorithm, a copy receives its entire assigned set when it is created. It never receives additional elements afterward: arrivals always create fresh copies. Thus any copy's assigned set can only shrink. 

\medskip
\noindent\textbf{Level increment (float up).}
When a copy loses assigned elements, its fixed cost is shared by less
volume, so its density increases. For a nonempty copy $Q$, this
current density is
\[
    \rho_t(Q,h_Q)
    =\frac{C_Q}
           {\operatorname{vol}(\operatorname{cov}_t(Q),h_Q)}.
\]
For our algorithm, replace GKKP's upper density threshold
$2^{h_Q+10}$ by $64\cdot2^{h_Q}$. We call a nonempty copy
$Q$ \emph{deficient} when
\begin{equation}
    \rho_t(Q,h_Q)>64\cdot2^{h_Q},
    \quad\text{equivalently}\quad
    2^{h_Q}\operatorname{vol}(\operatorname{cov}_t(Q),h_Q)
    <\frac{C_Q}{64},
    \label{eq:algorithm-deficiency}
\end{equation}
and \emph{funded} otherwise. We call \eqref{eq:algorithm-deficiency} the \emph{deficiency condition}. A deficient copy has an applicable
\emph{level increment}. When selected, it sets $h_Q\leftarrow h_Q+1$
and moves all assigned elements to that level, without changing
assignments or adding or deleting a copy. The volume doubles and
the density halves, while the upper density threshold doubles.
Thus the ratio of density to threshold drops by a factor of four.
If the copy is still deficient, another increment must be selected
separately. Its accounting level is updated by the rule below.

\medskip
\noindent\textbf{Empty-copy deletion.}
An empty copy has an applicable deletion, not an increment.
Deleting it removes its underlying set from the physical cover
only if no other retained copy represents that set.

\medskip
\noindent\emph{Why return to the scheduler after every level change?}
A long float up chooses a level at which the current copy's density
satisfies its bounds. Some elements could instead be reassigned to
another set before reaching that level. For example, suppose a direct
jump would carry $Q$ from $h$ to $h+10$, but at $h+5$ some assigned
elements make a decrement using $S$ applicable. Under the priority rule described in modification $2$, that decrement precedes another increment of $Q$.
If that decrement is selected, it moves its batch to a fresh copy at $h+4$; only the
elements still assigned to $Q$ can continue upward with it.
A direct jump skips this opportunity and may require later stabilizations to move those elements back down.

This matters because the algorithm may stop before those later
repairs execute. Unit increments allow ownership to change before
further ascent. They do not prevent new violations, but they prevent
$Q$ from continuing upward while a decrement at its current level
remains applicable.

For a decrement of $(S,r)$, let $X=S\cap A_t(r)$ and let $Q$
be its new copy. Moving down one level gives
\[
    2^{r-1}\operatorname{vol}(X,r-1)
    =\tfrac14\,2^r\operatorname{vol}(X,r)\ge C_Q/4.
\]
The new copy is therefore funded: the left-hand side is at least
$C_Q/4$, whereas deficiency requires it to be below $C_Q/64$.
The decrement cannot immediately trigger an increment of this copy;
that becomes possible only after it loses enough assigned volume.
\par\medskip\noindent
\fbox{\parbox{\dimexpr\linewidth-2\fboxsep-2\fboxrule\relax}{
   \textbf{The base-level barrier.}

  \medskip
The non-strict opening condition prevents an element from rising above its base level. Suppose $e$ is currently at level $b(e)$.
Its cheapest set $S_e$ satisfies
\[
       2^{b(e)}
    \operatorname{vol}(S_e\cap A_t(b(e)),b(e))
    \ge 2^{b(e)}\operatorname{vol}(e,b(e))
    =c(S_e),
\]
so the decrement for $(S_e,b(e))$ is applicable, even if
$e$ is the only element of $S_e$ currently at that level.
This is precisely where allowing equality matters.

Under the scheduling rule below, this decrement takes precedence
over any increment that would move $e$ from $b(e)$ to $b(e)+1$,
including in case of a tie. Such an increment therefore cannot
be selected. Arrivals start below their bases, and decrements
only lower levels, so after executing any operation,
\[
    \boxed{\ell(e)\le b(e).}
\]
In particular, every active element has volume at most one.
}}

\paragraph{Modification 2: maximum-priority scheduling.}
\EMPH{A level decrement for $(S,r)$ has priority $r$.}
For an existing copy, introduce an \emph{accounting level} $q_Q\le h_Q$. It records the most recent
level at which the copy was funded, not necessarily its current
level. It determines the priority of that copy's repairs and the level at which its retained cost is charged in the analysis. On creation, set $q_Q=h_Q$: this is $r-1$ for a decrement-created copy and $b(e)-1$ for a copy created on arrival of $e$.
Both new copies are funded. During subsequent increments, $q_Q$ stays fixed until the copy becomes funded at its new current level.

\EMPH{A level increment or empty-copy deletion of $Q$ has priority
$q_Q$, using its value before execution.}
After an increment moves the copy from $h$ to $h+1$, test funding
at $h+1$. If the copy is funded, set $q_Q\leftarrow h+1$;
otherwise leave $q_Q$ unchanged. The test and any promotion of
$q_Q$ are part of the same increment, not a separate operation.

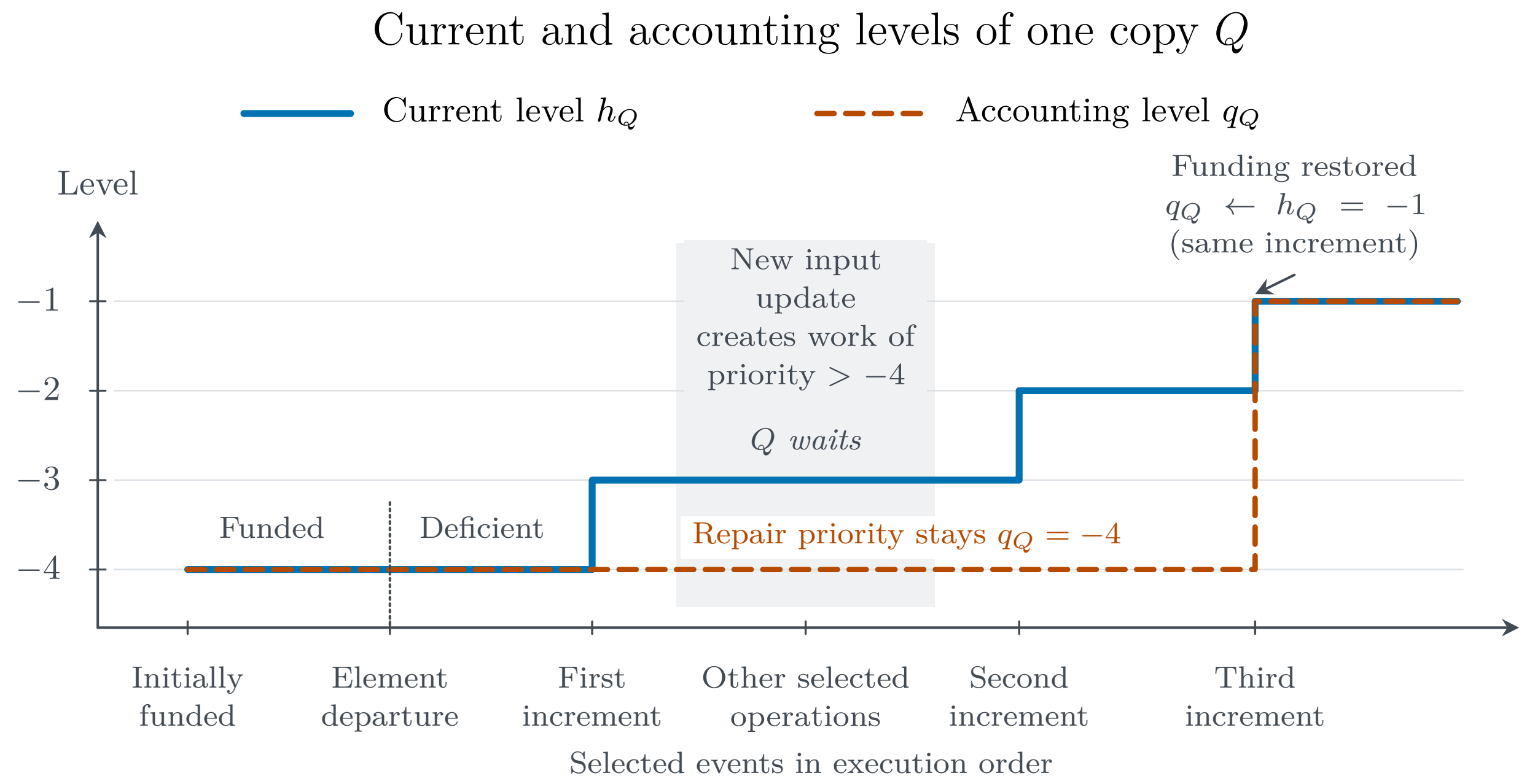
\begin{figure}[h!]
\centering
\begingroup
\definecolor{levelblue}{HTML}{0072B2}
\definecolor{accountorange}{HTML}{B54A00}
\definecolor{pausegray}{HTML}{F0F1F3}
\definecolor{guidegray}{HTML}{DDE1E5}
\definecolor{inkgray}{HTML}{424A53}

\resizebox{\linewidth}{!}{\begin{tikzpicture}[
    x=1.03cm,y=0.82cm,
    font=\fontsize{9}{11}\selectfont,
    line cap=round,line join=round,
    >={Stealth[length=4.5pt,width=4.5pt]},
    event/.style={font=\fontsize{8}{10}\selectfont,align=center,text=inkgray},
    note/.style={font=\fontsize{8}{10}\selectfont,align=center,text=inkgray},
    hline/.style={draw=levelblue,line width=1.8pt},
    qline/.style={draw=accountorange,line width=1.4pt,
                   dash pattern=on 4.5pt off 3pt}
]

\node[font=\fontsize{12}{14}\selectfont] at (6.35,6.0)
    {Current and accounting levels of one copy $Q$};
\draw[hline] (1.3,5.1)--(2.25,5.1);
\node[anchor=west] at (2.4,5.1) {Current level $h_Q$};
\draw[qline] (6.4,5.1)--(7.35,5.1);
\node[anchor=west] at (7.5,5.1) {Accounting level $q_Q$};

\fill[pausegray] (5.15,-0.42) rectangle (7.45,3.65);

\foreach \yy/\ll in {0/-4,1/-3,2/-2,3/-1}{
    \draw[guidegray,line width=0.4pt] (0.15,\yy)--(12.15,\yy);
    \draw[inkgray,line width=0.5pt] (-0.07,\yy)--(0.07,\yy);
    \node[anchor=east,text=inkgray] at (-0.2,\yy) {$\ll$};
}
\draw[->,inkgray,line width=0.65pt] (0,-0.65)--(0,3.9);
\node[anchor=south,text=inkgray] at (0,4.03) {Level};
\draw[->,inkgray,line width=0.65pt] (0,-0.65)--(12.65,-0.65);

\draw[hline]
    (0.8,0)--(4.4,0)--(4.4,1)--(8.2,1)
    --(8.2,2)--(10.3,2)--(10.3,3)--(12.1,3);
\draw[qline] (0.8,0)--(10.3,0)--(10.3,3)--(12.1,3);

\node[note,text width=2.08cm,fill=pausegray,inner sep=2pt]
    at (6.3,2.8)
    {New input update\\creates work of\\priority $>-4$};
\node[note,font=\fontsize{8}{10}\selectfont\itshape] at (6.3,1.43)
    {$Q$ waits};

\draw[inkgray,densely dotted,line width=0.65pt]
    (2.6,-0.62)--(2.6,0.78);
\node[note] at (1.55,0.47) {Funded};
\node[note] at (3.42,0.47) {Deficient};

\node[text=accountorange,font=\fontsize{8}{10}\selectfont,fill=white,
      inner xsep=3pt,inner ysep=1.5pt] at (7.2,0.36)
    {Repair priority stays $q_Q=-4$};

\node[note,text width=3.8cm] (funded) at (10.65,4.05)
    {Funding restored\\$q_Q\leftarrow h_Q=-1$\\(same increment)};
\draw[->,inkgray,line width=0.65pt]
    (funded.south)--(10.3,3.08);

\foreach \xx in {0.8,2.6,4.4,6.3,8.2,10.3}{
    \draw[inkgray,line width=0.55pt] (\xx,-0.58)--(\xx,-0.72);
}
\node[event,anchor=north] at (0.8,-0.92) {Initially\\funded};
\node[event,anchor=north] at (2.6,-0.92) {Element\\departure};
\node[event,anchor=north] at (4.4,-0.92) {First\\increment};
\node[event,anchor=north,text width=2.05cm] at (6.3,-0.92)
    {Other selected\\operations};
\node[event,anchor=north] at (8.2,-0.92) {Second\\increment};
\node[event,anchor=north] at (10.3,-0.92) {Third\\increment};
\node[font=\fontsize{8}{10}\selectfont,text=inkgray] at (6.35,-2.16)
    {Selected events in execution order};

\end{tikzpicture}
}\endgroup
\caption{A schematic execution for one retained copy $Q$.
A departure makes $Q$ deficient without changing either level.
Each selected increment raises $h_Q$ by one, while $q_Q=-4$
and hence the repair priority remain fixed until funding is restored.
After an intervening repair phase ends, a new input update creates
higher-priority work; the shaded interval shows $Q$ waiting while
that work is processed. The third increment restores funding and
sets $q_Q\leftarrow h_Q=-1$ within the same operation, not through
a separate commit. Other operations and update boundaries are omitted.}
\label{fig:accounting-levels}
\end{figure}

Figure~\ref{fig:accounting-levels} illustrates how the current
level can rise while the accounting level, and hence the repair
priority, remains fixed.

At a fixed current level, an existing copy only loses assigned
volume, so a deficient copy cannot become funded again without
an increment. Since copies start funded with $q_Q=h_Q$, and an
increment that restores funding immediately promotes $q_Q$,
\emph{every nonempty funded copy has $q_Q=h_Q$}.

For example, a nonempty copy with $(q_Q,h_Q)=(j,j+2)$ is still
deficient; otherwise its accounting level would already have
advanced. Its increment priority remains $j$, not $j+2$.
An applicable decrement at $j+1$ takes precedence, even though
its source is below the copy's current level. Raising the elements
without restoring funding therefore does not raise the copy's
repair priority.

After each input update and each completed internal operation,
reevaluate applicability in the resulting state.
\EMPH{Execute one applicable operation of maximum integer priority},
subject to the per-update limit specified below.
At equal priority, decrements get precedence over increments and empty-copy
deletions. Among operations still tied, choose the one that became applicable first at its current priority (in FIFO order). If several became applicable at the same time, use a fixed deterministic order.
Stop if no operation is applicable.
\par\medskip
\begin{mdframed}[linewidth=0.4pt,innerleftmargin=8pt,
  innerrightmargin=8pt,innertopmargin=8pt,innerbottommargin=8pt]

\noindent\textbf{Why choose the largest priority?}

Recall the example where FIFO order fails. The old empty
copies of small cost have priority $-h$, while the
stabilization that groups the elements assigned to
cost-one singleton copies has priority $0$.
Choosing the smallest priority first would again delay
this stabilization. Choosing the largest priority gives
preference to this stabilization and to the subsequent
deletions of the cost-one copies that it empties.

More generally, fix an integer level $i$. Whenever the
scheduler selects an operation of priority below $i$,
no operation of priority at least $i$ is applicable.
This gives us two useful properties. 

\begin{itemize}
    \item Every retained copy with $q_Q\ge i$ must be nonempty and funded; otherwise, its deletion or increment would be selected first. Since $q_Q=h_Q$ for funded copies, we have
\[
    C_Q2^{-q_Q}
    \le64\operatorname{vol}(\operatorname{cov}_t(Q),q_Q).
\]

\item No decrement is applicable at any level $r\ge i$. Hence, for every input set $S$ and level $r\ge i$,
\[
    2^r\operatorname{vol}(S\cap A_t(r),r)\le c(S).
\]
\end{itemize}

The first property bounds the normalized cost of retained
copies by their assigned volume. The second allows us to
bound this volume using the costs of sets in an optimum
cover. We combine these two properties in our approximation
analysis.

A decrement or deletion of priority below $i$ leaves all
copies with $q_Q\ge i$ and all elements at levels at least
$i$ unchanged. An increment of priority below $i$ may
increase the volume at these levels. However, the
source-level stability bound, together with the one-level
movement rule, limits this increase. Moreover, if the
increment raises its copy's accounting level to at least
$i$, the copy must be funded at its new level, so its
normalized cost can still be bounded by its assigned volume.

The operation budget, however, may be exhausted before
the scheduler selects any operation of priority below $i$.
To handle this situation, Section~\ref{sec:approximation}
introduces a potential function that includes the normalized
cost of copies with $q_Q\ge i$ and decreases with every
operation of priority at least $i$. Combining this decrease
with the bounds established for lower-priority operations
allows us to prove logarithmic approximation even when
repairs remain unfinished.
\end{mdframed}

\paragraph{Input updates and operation budget.}
Initially, no element is present and no copy is retained.
On arrival of $e$, create a fresh copy $Q$ of $S_e$ with $\phi_t(e)=Q$, $\operatorname{cov}_t(Q)=\{e\}$, and $q_Q=h_Q=b(e)-1$. We start below the base because our opening condition would make $(S_e,b(e))$ applicable immediately if $e$ was inserted at $b(e)$. The new copy is funded, since
$2^{h_Q}\operatorname{vol}(\{e\},h_Q)=C_Q/4$.
On departure, remove $e$ from the active set and its assigned copy,
retaining that copy with unchanged levels even if it becomes empty.

After this external change, execute at most $876$ internal
operations, always following the priority rule and stopping earlier
if none is applicable. Each decrement, increment, or empty-copy
deletion counts as one operation. Unlike the naive attempt, this
limit counts increments even though they do not change the cover.
The initial copy on arrival is outside this limit, so recourse is at most $877$ on arrival and $876$ on departure. The approximation analysis shows that $876$ operations suffice; the exact constant
is not important.

Each selected batch finishes before the next operation or input
update. Only further operations remain deferred. We call the state
in which the algorithm returns its cover an \emph{update boundary}.

\subsection{Level and funding invariants}
\label{sec:apx-structure}

We record the structural properties before using them in the
approximation analysis. A state here means the state after an
input update or a completed internal operation. The assigned sets partition $A_t$, and
every assigned element belongs to its copy's underlying input
set and has that copy's current level.

\begin{samepage}
\begin{lemma}[Level bounds and funding]
\label{lem:apx-levels}
At every state:

\begin{itemize}
    \item \textbf{Copy levels.} Each retained copy $Q$, including an empty copy, satisfies $q_Q\le h_Q\le H(S_Q)$.

       \item \textbf{Element levels.} Every element assigned to $Q$ satisfies $\ell(e)=h_Q\le b(e)$.

    \item \textbf{Accounting levels of funded copies.} Every nonempty funded copy satisfies $q_Q=h_Q$.
\end{itemize}

\end{lemma}
\end{samepage}

\begin{proof}
We induct over input updates and completed internal operations.
All assertions hold vacuously in the initial empty state.
Assume they hold before the next transition.

\paragraph{Copy levels.}
An arrival of $e$ creates a copy of $S_e$ with
$q_Q=h_Q=b(e)-1<H(S_e)=b(e)$. For a stabilization $(S,r)$, its batch $X=S\cap A_t(r)$ is nonempty. Before the stabilization executes, every $e\in X$ satisfies
\[
        r=\ell(e)\le b(e)\le H(S)
\]
by the induction hypothesis. The new copy therefore has
$q_Q=h_Q=r-1\le H(S)$. All existing copies keep their levels.

Consider a selected level increment of $Q$, and write $h=h_Q$
before execution. By induction, $h\le H(S_Q)$. If $h=H(S_Q)$, any assigned element $e$ would satisfy $b(e)\le h$.
Since $Q$ is nonempty, this would give
\[
    2^h\operatorname{vol}(\operatorname{cov}_t(Q),h)
    \ge2^h\operatorname{vol}(e,h)
    \ge2^h=C_Q,
\]
contradicting deficiency. Hence $h< H(S_Q)$.
The new current level is $h+1\le H(S_Q)$. The accounting level
is either unchanged or promoted to $h+1$, so the copy bounds
hold in both cases. Departures change no copy level, and an
empty-copy deletion removes a copy; both preserve the bounds.

\paragraph{Element levels.}
An arrival places $e$ at $b(e)-1$, and a decrement lowers
actual levels, preserving the base bound. Consider a selected
increment from $h$ to $h+1$. Before execution, each assigned
element satisfies $h\le b(e)$. If some element has $h=b(e)$,
its cheapest set makes a decrement applicable at level $h$:
\[
    2^h\operatorname{vol}(S_e\cap A_t(h),h)
       \ge2^{b(e)}\operatorname{vol}(e,b(e))
    =c(S_e).
\]
This decrement has priority $h\ge q_Q$ and wins any tie,
contradicting the selection of the increment. Therefore every
assigned element actually has $h<b(e)$, so its new level
satisfies $h+1\le b(e)$. Departures and empty-copy deletions
do not move surviving elements. This proves the base bound.

\paragraph{Accounting levels of funded copies.}
Every new copy has $q_Q=h_Q$. An arrival creates assigned
volume satisfying
\[
    2^{b(e)-1}\operatorname{vol}(e,b(e)-1)=\frac{C_Q}{4},
\]
and a decrement at $(S,r)$ creates assigned volume satisfying
\[
    2^{r-1}\operatorname{vol}(X,r-1)
    =\frac14\,2^r\operatorname{vol}(X,r)
    \ge\frac{C_Q}{4}.
\]
Both types of new copy are therefore funded. An increment
that restores funding sets $q_Q=h_Q$ before it ends.
Departures and decrements only remove elements from existing
copies at fixed levels, so they cannot turn a deficient copy
into a funded one. An empty-copy deletion removes only its copy.
This proves the funding assertion and completes the induction.
\end{proof}

\subsection{A polynomial-time implementation}
\label{sec:slow-implementation}

We use the assignment and incidence lists of
GKKP~\cite[Appendix~A.4]{GKKP17}, together with
volume counters. These records also form the basis of the faster implementation in section \ref{sec:fast-implementation}. When an element $e$ arrives, its incidence list identifies every
input set containing it. We use this list to determine $S_e$ and
$b(e)$ and to create the entries of $\mathsf{levelSet}(e)$.
Any set with an applicable decrement contains an active element
and has therefore already been revealed.

\paragraph{Data structure to store element and set information.}
For each input set $S$ and level $r$ with
$S\cap A_t(r)\ne\emptyset$, maintain the
\emph{density list} $\mathsf{densityLevel}_S[r]$.
It contains all active elements of $S$ whose actual
level is $r$, regardless of their assigned copies.
Store its total volume $V_S(r)=\operatorname{vol}(S\cap A_t(r),r)$.

For each retained copy $Q$, maintain the
\emph{assignment list} $\operatorname{cov}_t(Q)$,
containing exactly the elements assigned to $Q$.
Each active element $e$ stores a pointer
$\mathsf{coverNode}(e)$ to its node in the assignment
list of $\phi_t(e)$.

An element has a separate node in each density list
to which it belongs. To access these nodes directly,
maintain the \emph{pointer list} $\mathsf{levelSet}(e)$.
It has one entry for each input set $S$ containing
$e$, pointing to $e$'s node in
$\mathsf{densityLevel}_S[\ell(e)]$.
Thus $\mathsf{coverNode}(e)$ locates the assignment
node, while $\mathsf{levelSet}(e)$ locates all
incidence nodes.

All lists are doubly linked. Each assignment or
incidence node also stores a pointer to its current
list header, which records the first and last nodes.
These pointers allow a known node to be removed
without searching its list.

For each copy $Q$, maintain the assigned-volume counter
\[
    M_Q=\sum_{e\in\operatorname{cov}_t(Q)}
              \operatorname{vol}(e,\ell(e)).
\]
After each completed operation, all elements assigned
to $Q$ have actual level $h_Q$, so
$M_Q=\operatorname{vol}(\operatorname{cov}_t(Q),h_Q)$.
The funding test therefore uses this counter
without scanning the assigned elements.
Reference counts $\mu_t(S)$ are updated whenever
a copy is added or deleted, and determine the
physical-cover membership changes.

\paragraph{Data structure for the maximum-priority scheduler.}
For each priority $p$ represented by an applicable
operation, maintain two doubly linked FIFO queues:
one containing decrements of priority $p$, and one
containing increments and deletions of priority $p$.
These queues persist across input updates.
Each queue entry identifies a set--level pair $(S,r)$
or a retained copy $Q$, whose record stores a pointer
to that entry.

To select an operation, scan the queue headers and
find the largest priority $p$ for which at least one
of its two queues is nonempty. Select the head of
the decrement queue at $p$ if that queue is nonempty;
otherwise, select the head of the increment/deletion
queue at $p$. Thus every selected operation comes
from the queues of the highest currently applicable
priority, with decrements taking precedence at that
priority.

After each input update or completed operation, scan
the queued records, nonempty set--level records, and
retained copies. Test decrements using $V_S(r)$,
increments using $M_Q$, and deletions using
assignment-list emptiness. Remove entries that are
no longer applicable. Entries that remain applicable
at the same priority, including the selected entry,
keep their FIFO positions. Append newly applicable
entries to their corresponding queues; entries whose priorities change are removed and appended to their new queues. Copy additions and deletions update reference counts, and deleting a copy also removes its queue entry. Complete the entire operation before updating the queues and selecting again. Continue until the operation budget is exhausted or all queues are empty.

There are at most $|\mathcal F|n_t$ nonempty
set--level records. Potential analysis in the next section (see remark \ref{remark:slow-implimentation}) shows that only $O(n_t)$ copies are retained throughout the processing of an input update, whenever $n_t\neq 0$ (if $n_t=0$, we show that our solution is also empty). 
Thus all searches and batch operations take polynomial time. Since each input update executes at most $876$ internal operations, the worst-case update time is polynomial.

\section{Approximation ratio}
\label{sec:approximation}

We prove a logarithmic approximation at every update boundary, even when further decrements, increments, or empty-copy deletions remain applicable. Individual batch operations always finish. At boundary $t$, put $n_t=|A_t|$ and $\Delta_t=\max_{S\in\mathcal F}|S\cap A_t|$.
Let $\operatorname{OPT}(A)$ and $\operatorname{OPT}_0(A)$ be
the minimum covering costs under the rounded prices $c(S)$
and original prices $c_0(S)$, respectively.

The analysis bounds the total rounded cost of the retained copies
in $\mathcal S_t$. This also bounds the original cost of the
maintained cover, which contains each input set $S$ with
$\mu_t(S)>0$ exactly once. We prove the following theorem.

\begin{theorem}[Approximation at update boundaries]
\label{thm:apx-guarantee}
At every update boundary with $A_t\ne\emptyset$,
\[
    \sum_{S:\,\mu_t(S)>0}c_0(S)
    \le 1728(1+\ln\Delta_t)\operatorname{OPT}_0(A_t).
\]
If $A_t=\emptyset$, no copy remains retained and the maintained
cover is empty.
\end{theorem}

Throughout the analysis, a state is evaluated after an input
update or a completed internal operation, once the affected
readiness conditions have been reevaluated. At a fixed state,
we write $A$ for its active set; all assignments and reference
counts refer to that same state.

\subsection{Proof sketch for \texorpdfstring{$O(1+\log n_t)$}{O(1+log n)} approximation}
\label{sec:apx-sketch}

\subsubsection{A recap of GKKP's approximation analysis}
\label{sec:apx-gkkp}
GKKP separates selected copies into low and high density levels.
For a nonempty active set, write $n_t=|A_t|$ and
$\operatorname{OPT}_t=\operatorname{OPT}(A_t)$, and put
$i_t=\lceil\log_2(\operatorname{OPT}_t/n_t)\rceil$.
Once all repairs finish, the density-range and stability invariants
\eqref{eq:algorithm-gupta-range}--\eqref{eq:algorithm-gupta-stability}
give three bounds~\cite[Lemmas~B.3--B.5]{GKKP17}:
\begin{mdframed}[linewidth=0.4pt,innerleftmargin=8pt,
  innerrightmargin=8pt,innertopmargin=6pt,innerbottommargin=6pt]
\begin{enumerate}
    \item \textbf{Low levels (Lemma~B.3).}
    All copies at levels below $i_t$ together cost
    $O(\operatorname{OPT}_t)$.

    \item \textbf{Cost of one level (Lemma~B.4).}
    At every level $i\ge i_t$, the copies at that level
    together cost $O(\operatorname{OPT}_t)$.

    \item \textbf{Highest occupied level (Lemma~B.5).}
    No selected copy lies above level
    $i_t+\log_2 n_t+1$.
\end{enumerate}
\end{mdframed}
The third bound leaves only $O(1+\log n_t)$ levels at or above $i_t$.
Apply the second bound to those levels and the first bound to all
lower levels together.

\paragraph{Why GKKP's charging argument no longer applies directly.}
Our solution need not satisfy either the density-range invariant
\eqref{eq:algorithm-gupta-range} or the stability invariant
\eqref{eq:algorithm-gupta-stability} at an update boundary.
Their roles in the original argument are different: the upper
bound in~\eqref{eq:algorithm-gupta-range} bounds each selected
copy's cost by its assigned volume, while
\eqref{eq:algorithm-gupta-stability} bounds the volume that
any comparison set can cover at a given level.
We may retain empty or deficient copies and leave decrements
unexecuted, so neither step is available without further argument.

\subsubsection{The main ingredients of our approximation analysis}

Our goal is to recover the three cost bounds from
Section~\ref{sec:apx-gkkp}, using accounting levels $q_Q$
in place of current levels $h_Q$. We count the full cost
of every retained copy, including empty and deficient
copies and multiple copies of the same input set.
Their total cost upper bounds the cost of the maintained
cover.

The main challenge is to establish these cost bounds
at every update boundary, even when the algorithm
exhausts its operation budget and further repairs
remain applicable.

\paragraph{The retained-cost target.}
Recall that $C_Q2^{-q_Q}$ is the volume required for
a copy of cost $C_Q$ to have density $2^{q_Q}$.
We call this quantity its \emph{normalized cost}.
It remains positive even if the copy is empty.

For an integer cutoff $i$, define the normalized
retained cost at accounting levels at least $i$ by
\begin{equation}
    N_i=
    \sum_{\substack{Q\in\mathcal S_t\\q_Q\ge i}}
        C_Q2^{-q_Q}.
    \label{eq:apx-normalized-cost}
\end{equation}
The cutoff determines which copies are included, while
each copy is normalized using its own accounting level.

To bound $N_i$, we introduce a covering optimum whose
value changes by at most one per input update.
The normalized optimum $2^{-i}\operatorname{OPT}(A)$
does not have this property, since deleting a single
element can cause an arbitrarily large decrease in
the optimum.

For the current active set $A=A_t$ and an integer $j$,
let
\[
    A_t^{\ge j}=\{e\in A:b(e)\ge j\}.
\]
Since $\ell(e)\le b(e)$, this subset contains every
active element whose actual level is at least $j$.

Consider the problem of covering $A_t^{\ge j}$ using
the input sets at normalized costs $c(S)2^{-j}$ and a
virtual singleton of cost one for each element of
$A_t^{\ge j}$. Define the \emph{augmented covering
optimum} by
\begin{equation}
    g_j(A)=
    \min_{\mathcal T\subseteq\mathcal F}
    \left\{
        2^{-j}\sum_{S\in\mathcal T}c(S)
        +\left|
          A_t^{\ge j}\setminus
          \bigcup_{S\in\mathcal T}S
         \right|
    \right\}.
    \label{eq:apx-benchmark}
\end{equation}
This covering problem is used only in the analysis;
the algorithm neither computes $g_j(A)$ nor selects
virtual singletons.

\begin{restatable}[Bounds and update sensitivity of $g_j$]
{lemma}{apxBenchmarkProperties}
\label{lem:apx-benchmark}
For every active set $A=A_t$ and every integer $j$,
\[
    0\le g_j(A)\le
    \min\{|A_t^{\ge j}|,\,2^{-j}\operatorname{OPT}(A)\}.
\]
If $A_t^{\ge j}=\emptyset$, then $g_j(A)=0$.
An input update changes $g_j$ by at most one; internal
operations leave it unchanged.
\end{restatable}

The two upper bounds follow by using all virtual
singletons or an optimum cover of $A$ at normalized
costs. When an element enters or leaves $A_t^{\ge j}$,
one virtual singleton suffices to extend a cover of
the smaller subset to a cover of the larger subset.
This bounds the change in $g_j$ by one. Internal
operations do not change $A_t^{\ge j}$, since both
the active set and the base levels remain unchanged.

The upper bounds on $g_i(A)$ allow us to recover GKKP's
three cost bounds, while its change by at most one
per input update allows us to prove these bounds by
induction. Our goal is to establish, for an absolute
constant $K$, the following inequality at every
update boundary:
\begin{equation}
    \boxed{N_i\le K g_i(A_t)
           \qquad(i\in\mathbb Z).}
    \label{eq:apx-cost-target}
\end{equation}

\paragraph{How the target implies logarithmic approximation.}
Assume that~\eqref{eq:apx-cost-target} holds.
Fix a nonempty active set $A_t$, write
$\operatorname{OPT}_t=\operatorname{OPT}(A_t)$,
and put $\tau=\operatorname{OPT}_t/n_t$.
We recover the three bounds from
Section~\ref{sec:apx-gkkp} as follows.

\begin{enumerate}
    \item \textbf{Low accounting levels:
    counterpart of Lemma~B.3.}
    Choosing a cutoff below every retained accounting
    level and using $g_i(A_t)\le n_t$ gives
    \[
        \sum_{Q\in\mathcal S_t}C_Q2^{-q_Q}
        \le Kn_t.
    \]
    For every copy with $2^{q_Q}\le\tau$, we have
    $C_Q\le\tau C_Q2^{-q_Q}$. Hence all such copies
    together cost
    \[
        \sum_{\substack{Q\in\mathcal S_t\\
                        2^{q_Q}\le\tau}}C_Q
        \le\tau\sum_{Q\in\mathcal S_t}C_Q2^{-q_Q}
        \le\tau Kn_t
        =K\operatorname{OPT}_t.
    \]

    \item \textbf{Cost of one accounting level:
    counterpart of Lemma~B.4.}
    Using $g_i(A_t)\le2^{-i}\operatorname{OPT}_t$,
    we obtain
    \[
        \sum_{Q:q_Q=i}C_Q
        \le2^iN_i
        \le2^iKg_i(A_t)
        \le K\operatorname{OPT}_t.
    \]

    \item \textbf{Highest occupied accounting level:
    counterpart of Lemma~B.5.}
    Let $b^*=\max_{e\in A_t}b(e)$.
    Since $A_t^{\ge b^*+1}=\emptyset$, we have
    $g_{b^*+1}(A_t)=0$.
    The target therefore gives $N_{b^*+1}=0$.
    As every retained copy has positive cost,
    no copy has accounting level above $b^*$.
    Furthermore, covering an element with base level
    $b^*$ costs at least $2^{b^*}$. Thus every retained
    copy satisfies
    \[
        2^{q_Q}\le2^{b^*}\le\operatorname{OPT}_t.
    \]
\end{enumerate}

The first bound pays for all low levels together.
The remaining accounting levels satisfy
\[
    \log_2(\operatorname{OPT}_t/n_t)
    <q_Q\le\log_2\operatorname{OPT}_t.
\]
There are at most $O(1+\log n_t)$ such integer levels,
each costing at most $K\operatorname{OPT}_t$ by the
second bound. Hence
\[
    \sum_{Q\in\mathcal S_t}C_Q
    =O(1+\log n_t)\operatorname{OPT}_t.
\]
Rounding increases the approximation ratio by at
most a factor of two.

If $A_t=\emptyset$, then $g_i(A_t)=0$ for every $i$.
The target excludes every retained copy, so the
maintained cover is empty.

It therefore remains to establish
\eqref{eq:apx-cost-target} at every update boundary.

\paragraph{Constructing the potential.}
The normalized cost $N_i$ need not decrease during
repairs. A decrement adds a new copy while retaining
its source copies, and an increment may raise $h_Q$
without changing $q_Q$. Thus, $N_i$ may increase or
remain unchanged even when a repair makes progress.

We add nonnegative reserves to $N_i$ so that their
decrease can compensate for an increase in normalized
cost.

For any set of elements $X$, define
\begin{equation}
    W_i(X)=
    \sum_{\substack{e\in X\cap A\\\ell(e)\ge i}}
        \operatorname{vol}(e,\ell(e)).
    \label{eq:apx-high-volume}
\end{equation}
Thus $W_i(X)$ is the total actual volume of elements
in $X$ at levels at least $i$.

Define the reserve at cutoff $i$ by
\begin{equation}
    R_i=
    \underbrace{
        \sum_{\substack{Q\in\mathcal S_t\\q_Q\ge i}}
            C_Q2^{-h_Q}
    }_{\text{copy reserve}}
    +\underbrace{16W_i(A)}_{\text{element reserve}}.
    \label{eq:apx-reserve}
\end{equation}
For each retained copy $Q$, write
\begin{equation}
    \psi_Q=
    \underbrace{C_Q2^{-q_Q}}_{\text{normalized cost}}
    +\underbrace{C_Q2^{-h_Q}}_{\text{copy reserve}}.
    \label{eq:apx-copy-energy}
\end{equation}
We call $\psi_Q$ the \emph{copy energy} of $Q$.

Both terms of a copy are placed at its accounting
level $q_Q$, while the term
$16\operatorname{vol}(e,\ell(e))$ is placed at the
element's actual level $\ell(e)$.
The potential $\Phi$ is the sum of all contributions,
and $\Phi_i$ is the sum of contributions at levels
at least $i$:
\begin{align}
    \Phi
    &=\sum_{Q\in\mathcal S_t}\psi_Q
      +16\sum_{e\in A}\operatorname{vol}(e,\ell(e)),
      \label{eq:apx-potential}\\
    \Phi_i
    &=N_i+R_i
      =\sum_{\substack{Q\in\mathcal S_t\\q_Q\ge i}}
        \psi_Q+16W_i(A).
      \label{eq:apx-tail}
\end{align}
Since all contributions are nonnegative,
\begin{equation}
    0\le N_i\le\Phi_i.
    \label{eq:apx-cost-domination}
\end{equation}

The two reserves have different roles.
During a decrement, the batch's volume halves.
The decrease in the element reserve pays for both
terms of the new copy and still leaves a decrease
in the potential.
During an increment, the copy reserve $C_Q2^{-h_Q}$
halves, and the deficiency condition ensures that
this decrease exceeds the increase in element reserve.
Deleting an empty copy removes both of its copy terms.

Placing the contributions at the appropriate levels
ensures that, whenever the selected operation has
priority at least $i$, the decreases needed to pay
for its increases are counted in $\Phi_i$.

We now aim to prove the stronger bound
\[
    \boxed{N_i\le\Phi_i=N_i+R_i=O(g_i(A))}
\]
The augmented covering optimum allows us to control the change in the target after one input update, while the potential allows us to prove progress during internal operations, even when the retained cost increases.

More precisely, we prove the following invariant,
which establishes~\eqref{eq:apx-cost-target} with
$K=864$.

\begin{restatable}[Boundary invariant]{proposition}
{apxBoundaryInvariant}
\label{prop:apx-boundary}
At every update boundary $t$ and every integer cutoff $i$,
\[
    0\le\Phi_i\le864g_i(A_t).
\]
\end{restatable}

\paragraph{The two properties of the potential.}
To prove Proposition~\ref{prop:apx-boundary}, we need
two properties. First, we bound the entire potential
after a selected operation of priority below $i$.
Second, we show that each selected operation of
priority at least $i$ decreases the potential.

Recall from Lemma~\ref{lem:apx-levels} that
$\ell(e)\le b(e)$ and $q_Q,h_Q\le H(S_Q)$.
Consequently,
\begin{equation}
    \operatorname{vol}(e,\ell(e))\le1,
    \qquad
    \psi_Q=C_Q(2^{-q_Q}+2^{-h_Q})\ge2.
    \label{eq:apx-copy-lower}
\end{equation}
The second inequality holds even for empty copies.

\paragraph{Property 1: bounding the potential after
lower-priority operations.}

Call a state \emph{clean at $i$} if no operation of
priority at least $i$ is applicable.
By maximum-priority selection, every selected
operation of priority below $i$ starts from a
state clean at $i$.

In a clean state, every retained copy with $q_Q\ge i$
is nonempty and funded; otherwise its deletion or
increment would be applicable at priority at least $i$.
For these copies, $q_Q=h_Q$, so
\[
    C_Q2^{-q_Q}
    \le64\operatorname{vol}(\operatorname{cov}_t(Q),h_Q).
\]
Summing over their disjoint assigned subsets gives
$N_i\le64W_i(A)$.

Furthermore, no decrement is applicable at any actual
level $r\ge i$. Thus, for every input set $S$,
\[
    W_i(S)
    \le\sum_{r\ge i}c(S)2^{-r}
    =2c(S)2^{-i}.
\]
Every virtual singleton contains at most one unit
of actual volume. Since an optimum augmented cover
covers every element counted in $W_i(A)$, summing
these bounds over that cover gives
\begin{equation}
    W_i(A)\le2g_i(A).
    \label{eq:apx-clean-volume}
\end{equation}
Combining the two inequalities, we obtain
\begin{equation}
    N_i\le64W_i(A)\le128g_i(A).
    \label{eq:apx-quiet-normalized-cost}
\end{equation}

Since $q_Q=h_Q$ for every copy counted in $\Phi_i$,
its copy reserve equals its normalized cost.
It follows that
\[
    \Phi_i=2N_i+16W_i(A)
    \le144W_i(A)
    \le288g_i(A).
\]
Thus, in a clean state, the augmented covering optimum
bounds the entire potential.

Now consider a selected operation of priority below
$i$. A decrement or deletion leaves $\Phi_i$ unchanged.
An increment may, however, increase the element volume
counted in $\Phi_i$ while its decreasing copy reserve
lies below the cutoff.

Suppose the increment moves a group $X$ from level
$h$ to $h+1$. Maximum-priority selection ensures
that no decrement is applicable at level $h$.
Consequently, for every input set $S$,
\[
    \operatorname{vol}(S\cap X,h)\le c(S)2^{-h}.
\]
If the movement affects $W_i(S)$, then $h\ge i-1$.
Since volume doubles, the increase in $W_i(S)$ is
at most $2c(S)2^{-h}\le4c(S)2^{-i}$.
Together with the clean-state bound, this gives
\[
    W_i(S)\le6c(S)2^{-i}
\]
after the increment.

Copies already counted in $\Phi_i$ remain funded.
If the increment advances the accounting level of
its copy to at least $i$, that copy is funded as well.
Applying the same comparison with the augmented
covering optimum therefore gives
\[
    \Phi_i\le144W_i(A)\le864g_i(A).
\]
We obtain the following proposition.

\begin{restatable}[Cutoff certificate]{proposition}
{apxCutoffCertificate}
\label{prop:apx-quiet}
For every integer cutoff $i$,
\[
    \Phi_i\le864g_i(A)
\]
whenever the state is clean at $i$, or immediately
after a selected operation of priority $<i$.
In the latter case, the resulting state need not
be clean at $i$.
\end{restatable}

The important point is that the proposition bounds
the entire potential after a lower-priority operation.
Before another such operation can be selected, the
state must again be clean at $i$. Hence repeated
lower-priority operations cannot cause the potential
to grow beyond this bound.

\paragraph{Property 2: progress during higher-priority
operations.}

Whenever $\Phi_i>864g_i(A)$, the cutoff certificate
implies that the state is not clean at $i$.
An operation of priority at least $i$ must therefore
be applicable, and maximum-priority selection
chooses such an operation.
The choice of reserves ensures the following
potential decrease.

\begin{restatable}[Local potential changes]{lemma}
{apxLocalProgress}
\label{lem:apx-progress}
An arrival increases $\Phi$ and every $\Phi_i$ by at most
$12$; a departure cannot increase them.
An internal operation selected at priority $p$ decreases
$\Phi$, and every $\Phi_i$ with $i\le p$, by at least one.
\end{restatable}

The bound of $12$ follows from the arrival rule:
the new copy contributes $2+2$ to the potential,
and the arriving element contributes
$16\cdot\tfrac12=8$.
A departure removes its element contribution without
changing copy costs or levels.
The formal proof in Section~\ref{sec:approximation}
establishes the decrease for each type of internal
operation.

\paragraph{Combining the ingredients.}
We now explain why the operation budget of $876$
suffices to establish Proposition~\ref{prop:apx-boundary}.

For a fixed cutoff $i$, define the amount by which
the potential exceeds its target as
\begin{equation}
    E_i=\max\{\Phi_i-864g_i(A),0\}.
    \label{eq:apx-excess}
\end{equation}
Assume that $E_i=0$ at the preceding update boundary.
By Lemmas~\ref{lem:apx-benchmark}
and~\ref{lem:apx-progress}, one input update increases
$\Phi_i$ by at most $12$ and decreases $864g_i(A)$
by at most $864$. Thus, immediately after the update,
\[
    E_i\le864+12=876.
\]
During the subsequent internal operations, $g_i(A)$
remains fixed.

\begin{itemize}
    \item \textbf{While $E_i>0$.}
    Since $\Phi_i>864g_i(A)$, Proposition~\ref{prop:apx-quiet}
    ensures that an operation of priority at least $i$
    is applicable. Maximum-priority selection chooses
    such an operation, and
    Lemma~\ref{lem:apx-progress} guarantees a decrease
    of at least one in $\Phi_i$.

    \item \textbf{Once $E_i=0$.}
    An operation of priority at least $i$ decreases
    $\Phi_i$, while a selected operation of priority
    below $i$ leaves
    $\Phi_i\le864g_i(A)$.
    Hence the inequality $\Phi_i\le864g_i(A)$
    remains valid.
\end{itemize}

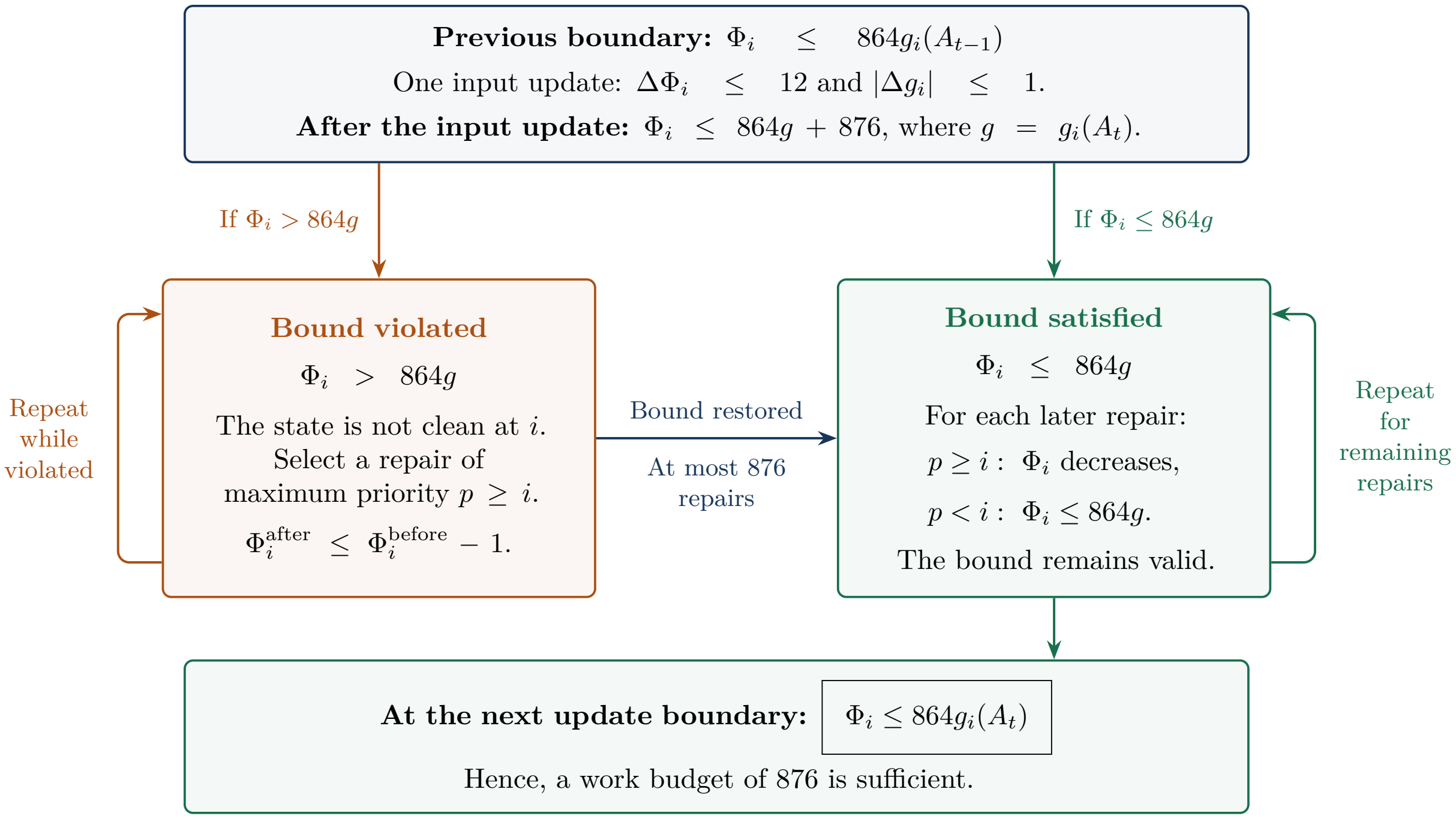
\begin{figure}[h!]
\centering
\begingroup

\definecolor{IndBlue}{RGB}{23,54,90}
\definecolor{IndOrange}{RGB}{171,80,19}
\definecolor{IndGreen}{RGB}{25,112,77}

\resizebox{0.98\linewidth}{!}{\begin{tikzpicture}[
    x=1cm,y=1cm,font=\small,>=Stealth,
    panel/.style={
        draw=IndBlue,fill=IndBlue!4,
        line width=0.8pt,rounded corners=3pt,
        align=center,inner sep=7pt
    },
    repair/.style={
        panel,text width=4.95cm,
        minimum height=4cm,anchor=north
    },
    arr/.style={
        ->,line width=0.85pt,rounded corners=4pt
    }
]

\node[panel,text width=12.9cm,anchor=south] (input)
    at (0,1.45)
    {\textbf{Previous boundary:}
     $\Phi_i\le864g_i(A_{t-1})$\\[4pt]
     One input update: $\Delta\Phi_i\le12$ and
     $|\Delta g_i|\le1$.\\[4pt]
     \textbf{After the input update:}
     $\Phi_i\le864g+876$,
     where $g=g_i(A_t)$.};

\node[repair,draw=IndOrange,fill=IndOrange!5] (bad)
    at (-4.25,0)
    {\textcolor{IndOrange}{\textbf{Bound violated}}\\[5pt]
     $\Phi_i>864g$\\[6pt]
     The state is not clean at $i$.\\
     Select a repair of\\
     maximum priority $p\ge i$.\\[6pt]
     $\displaystyle
         \Phi_i^{\mathrm{after}}
         \le\Phi_i^{\mathrm{before}}-1.$};

\node[repair,draw=IndGreen,fill=IndGreen!5] (good)
    at (4.25,0)
    {\textcolor{IndGreen}{\textbf{Bound satisfied}}\\[5pt]
     $\Phi_i\le864g$\\[6pt]
     For each later repair:\\[5pt]
     $\begin{aligned}
        p\ge i &:~\Phi_i\text{ decreases},\\[3pt]
        p<i &:~\Phi_i\le864g.
     \end{aligned}$\\[6pt]
     The bound remains valid.};

\draw[arr,IndOrange]
    (input.south -| bad.north)--
    node[midway,left=3pt,font=\footnotesize,text=IndOrange]
      {If $\Phi_i>864g$}
    (bad.north);

\draw[arr,IndGreen]
    (input.south -| good.north)--
    node[midway,right=3pt,font=\footnotesize,text=IndGreen]
      {If $\Phi_i\le864g$}
    (good.north);

\draw[arr,IndOrange]
    ($(bad.south west)+(0,0.45)$)
      -- ++(-0.55,0)
      |- ($(bad.north west)+(0,-0.45)$);

    \node[font=\footnotesize,align=center,
      anchor=east,text=IndOrange]
    at ($(bad.west)+(-0.72,0)$)
    {Repeat\\while\\violated};

\draw[arr,IndBlue]
    (bad.east)--
    node[midway,above=3pt,font=\footnotesize,
         align=center,text=IndBlue]
        {Bound restored}
    node[midway,below=3pt,font=\footnotesize,
         align=center,text=IndBlue]
        {At most $876$\\repairs}
    (good.west |- bad.east);

\draw[arr,IndGreen]
    ($(good.south east)+(0,0.45)$)
      -- ++(0.55,0)
      |- ($(good.north east)+(0,-0.45)$);

    \node[font=\footnotesize,align=center,
      anchor=west,text=IndGreen]
    at ($(good.east)+(0.72,0)$)
    {Repeat\\for\\remaining\\repairs};

\node[panel,draw=IndGreen,fill=IndGreen!5,
      text width=12.9cm,
      anchor=north] (end) at (0,-4.80)
    {\textbf{At the next update boundary:}
     $\boxed{\Phi_i\le864g_i(A_t)}$\\[4pt]
     Hence, a work budget of $876$ is sufficient.};

\draw[arr,IndGreen]
    (good.south)--(end.north -| good.south);

\end{tikzpicture}}
\endgroup

\caption{Restoring and preserving the boundary invariant
at a cutoff $i$. Here $g=g_i(A_t)$ stays fixed throughout
the repair phase. If no operation is applicable, the state
is clean at $i$ and the bound already holds.
The same sequence of operations works for all cutoffs. The cases in the figure describe the proof of Proposition \ref{prop:apx-boundary}; the algorithm
does not test the potential inequality.}

\label{fig:boundary-induction}
\end{figure}

Consequently, every selected operation satisfies
\[
    E_i^{\mathrm{after}}
    \le\max\{E_i^{\mathrm{before}}-1,0\}.
\]
Figure~\ref{fig:boundary-induction} illustrates
these two cases and how they establish the desired
bound.

At most $876$ operations suffice to reduce $E_i$
to zero. If no operation is applicable before then,
the state is clean at $i$ and the cutoff certificate
gives the desired bound directly.

Moreover, we do not need a separate budget for each
cutoff. Every cutoff with $E_i>0$ forces the existence
of an applicable operation of priority at least $i$.
Thus the selected maximum priority is at least every
such cutoff, and the same operation decreases all
positive $E_i$ values simultaneously.

The budget of $876$ operations therefore suffices
to establish Proposition~\ref{prop:apx-boundary}
for every cutoff $i$ at every update boundary.
Combining this proposition with
\eqref{eq:apx-cost-domination}, we obtain
\[
    \boxed{N_i\le\Phi_i\le864g_i(A_t)}
    \qquad(i\in\mathbb Z).
\]
This establishes~\eqref{eq:apx-cost-target} with $K=864$
and, by the three cost bounds derived above, gives
the desired $O(1+\log n_t)$ approximation.
The formal proofs of the lemma and proposition
statements appear in the next subsection.

\subsection{Bounding the potential at update boundaries}
\label{sec:apx-tail-bound}

We prove the boundary invariant using two complementary facts:
operations of priority at least $i$ decrease $\Phi_i$, while a
selected operation below $i$ starts from a clean state and leaves
a bounded tail. The structural invariants are already available
from Section~\ref{sec:apx-structure}. We prove the stated properties
of the augmented optimum, the cutoff certificate, and local
progress, then combine them in the boundary induction.

\subsubsection{Properties of the augmented optimum}
\label{sec:apx-augmented-properties}

We prove the bounds and update sensitivity of the augmented optimum
stated in the proof sketch.

\apxBenchmarkProperties*

\begin{proof}
All costs in~\eqref{eq:apx-benchmark} are nonnegative.
The virtual singletons give $g_i(A)\le|A_t^{\geq i}|$.
Alternatively, using an optimum rounded-cost cover of $A$
at normalized set costs gives
$g_i(A)\le2^{-i}\operatorname{OPT}(A)$.
Therefore
\[
    0\le g_i(A)\le
    \min\{|A_t^{\geq i}|,2^{-i}\operatorname{OPT}(A)\}.
\]
If $A_t^{\geq i}=\emptyset$, nonnegativity and this upper
bound give $g_i(A)=0$.

Consider an arrival of $e$, and let $A_{t+1}=A_t\cup\{e\}$.
If $b(e)<i$, the high-base subset is unchanged, so
$g_i(A_{t+1})=g_i(A_t)$. Otherwise, the subset gains only $e$.
Any augmented cover of the new subset covers the old one, whereas
an optimum cover of the old subset can be extended by adding the
singleton of $e$. Therefore
\[
    g_i(A_t)\le g_i(A_{t+1})\le g_i(A_t)+1.
\]

For a departure, let $A_{t+1}=A_t\setminus\{e\}$.
Removing a requirement cannot raise the optimum. If $b(e)\ge i$,
adding the departed element's singleton to an optimal cover of
the new relevant subset covers the old subset for at most one
additional unit. If $b(e)<i$, the relevant subset is unchanged.
Thus
\[
    g_i(A_t)-1\le g_i(A_{t+1})\le g_i(A_t).
\]

Finally, internal operations change neither the active set nor the fixed bases. They therefore leave $A_t^{\geq i}$ and $g_i(A_t)$ unchanged.
\end{proof}

\subsubsection{Clean states and operations below the cutoff}
\label{sec:apx-quiet}

The proof has three steps: bound $\Phi_i$ by assigned volume,
bound the high-level volume contained in each input set, and sum
these bounds over an optimal augmented cover. We check the first
two steps both in a clean state and immediately after a selected
operation below $i$. The latter state need not be clean.

\apxCutoffCertificate*

\begin{proof}
Fix a cutoff $i$ and a state satisfying either condition of the
proposition. Recall that $W_i(X)$ is the volume of elements of $X$
at actual levels at least $i$, each evaluated at its own level.

\begin{claim}
\label{clm:apx-energy-volume}
    $\Phi_i\le144W_i(A)$.
\end{claim}

\begin{proof}[Proof of Claim~\ref{clm:apx-energy-volume}]
We first show that every retained copy $Q$ with $q_Q\ge i$ is nonempty and funded.

In a state clean at $i$, an empty such copy would have an applicable
deletion, and a deficient one would have an applicable increment.
Either operation would have priority $q_Q\ge i$, contradicting
cleanliness at $i$.

Next, consider the state after a selected operation of
priority below $i$. Immediately before execution, the state
was clean at $i$, so every copy with $q_Q\ge i$ was nonempty
and funded. We show that the operation preserves this property.
\begin{itemize}
    \item \textbf{Level decrement.}
    A decrement at $(S,r)$ with $r<i$ transfers only elements
    whose previous owners satisfy $q_Q\le h_Q=r<i$.
    Thus no copy with $q_Q\ge i$ changes. The new copy has
    accounting level $r-1<i$.

    \item \textbf{Empty-copy deletion.}
    The deleted copy has accounting level below $i$.
    All other copies remain unchanged.

    \item \textbf{Level increment.}
    The selected copy has accounting level below $i$
    before execution, so all copies previously satisfying
    $q_Q\ge i$ remain unchanged. The selected copy is
    nonempty, and its accounting level advances only
    when it is funded. Hence, if its new accounting
    level is at least $i$, it is nonempty and funded.
\end{itemize}
In either case, every retained copy with $q_Q\ge i$ is nonempty
and funded. Lemma~\ref{lem:apx-levels} gives $q_Q=h_Q$,
and funding implies
\[
    \psi_Q=2C_Q2^{-h_Q}
    \le128\operatorname{vol}(\operatorname{cov}_t(Q),h_Q).
\]
The assigned sets of these copies are disjoint, and every
assigned element has actual level $h_Q=q_Q\ge i$.
Their total assigned volume is therefore at most $W_i(A)$:
\[
    \sum_{Q:\,q_Q\ge i}
        \operatorname{vol}(\operatorname{cov}_t(Q),h_Q)
    \le W_i(A).
\]
Since $q_Q=h_Q$ for every included copy, its cost and reserve terms
are equal. Thus $\Phi_i=N_i+R_i=2N_i+16W_i(A)$. The summed funding
bound gives $N_i\le64W_i(A)$, and consequently
\[
    \Phi_i\le128W_i(A)+16W_i(A)=144W_i(A).
\]
\end{proof}

\begin{claim}
\label{clm:apx-set-volume}
For every input set $S$, $W_i(S)\le6c(S)2^{-i}$.

\end{claim}

\begin{proof}[Proof of Claim~\ref{clm:apx-set-volume}]
First suppose the state is clean at $i$. No stabilization
at any level $r\ge i$ is ready. By the stabilization
rule,
\[
    \operatorname{vol}(S\cap A_t(r),r)\le c(S)2^{-r}
    \qquad(r\ge i).
\]
Consequently,
\begin{equation}
    W_i(S)
    =\sum_{r=i}^{\infty}
         \operatorname{vol}(S\cap A_t(r),r)
    \le c(S)\sum_{r=i}^{\infty}2^{-r}
    =2c(S)2^{-i}.
    \label{eq:apx-quiet-volume}
\end{equation}

Now suppose the state immediately follows a selected
operation of priority below $i$. Apply
\eqref{eq:apx-quiet-volume} to the preceding clean state.
A stabilization below $i$ moves only elements below $i$,
and an empty-copy deletion moves no element. Both leave
$W_i(S)$ unchanged.

It remains to consider a level increment. Let $h$ and $q$
be the selected copy's current and accounting levels before
execution, and let $X$ be its assigned set at that time.
If $h+1<i$, all moved elements remain below the cutoff,
so $W_i(S)$ is unchanged.

Suppose instead that $h+1\ge i$. Before execution, no
stabilization at level $h$, for any input set, was ready:
its priority would be $h\ge q$, and stabilization would
precede the increment in case of a tie. Hence,
\[
    \operatorname{vol}(S\cap A_t(h),h)\le c(S)2^{-h}.
\]
The increment doubles the volumes of the elements in $X$.
The increase in $W_i(S)$ is at most the entire new volume of
$S\cap X$; this remains an upper bound if some of that volume
was already counted before the move. Since $X\subseteq A_t(h)$,
\begin{align*}
    W_i^{\mathrm{after}}(S)
    &\le W_i^{\mathrm{before}}(S)
         +2\operatorname{vol}(S\cap X,h)\\
    &\le2c(S)2^{-i}+2c(S)2^{-h}\\
    &\le6c(S)2^{-i}.
\end{align*}
The last inequality follows from $h\ge i-1$.
\end{proof}

\begin{claim}
\label{clm:apx-volume-benchmark}
$W_i(A)\le6g_i(A)$.
\end{claim}

\begin{proof}[Proof of Claim~\ref{clm:apx-volume-benchmark}]
Every element contributing to $W_i(A)$ has $\ell(e)\ge i$.
Lemma~\ref{lem:apx-levels} gives $\ell(e)\le b(e)$,
so each such element belongs to $A_t^{\ge i}$ and
has volume at most one.

Let $\mathcal T$ be the input sets in an optimal augmented
cover for $g_i(A)$, and put
\[
    B=A_t^{\ge i}\setminus\bigcup_{S\in\mathcal T}S.
\]
The augmented cover consists of $\mathcal T$ and one singleton
for each element of $B$. Put $U=\bigcup_{S\in\mathcal T}S$.
Every element counted in $W_i(A)$ belongs to $A_t^{\ge i}$,
so it lies in $U$ or in $B$. Thus
\[
    W_i(A)=W_i(A\cap U)+W_i(B).
\]
Each element contributing to $W_i(A\cap U)$ is counted
in at least one term of $\sum_{S\in\mathcal T}W_i(S)$.
Also, each element of $B$ contributes at most $1$ to
$W_i(B)$. Consequently,
\begin{align*}
    W_i(A)
    &=W_i(A\cap U)+W_i(B)\\
       &\le\sum_{S\in\mathcal T}W_i(S)+|B|\\
    &\le6\cdot2^{-i}\sum_{S\in\mathcal T}c(S)+|B|\\
    &\le6\left(
        2^{-i}\sum_{S\in\mathcal T}c(S)+|B|
        \right)\\
    &=6g_i(A),
\end{align*}
where the second inequality uses
Claim~\ref{clm:apx-set-volume}, and the final equality uses the optimality of the chosen augmented cover $\mathcal{T}$.
\end{proof}

Combining Claims~\ref{clm:apx-energy-volume}
and~\ref{clm:apx-volume-benchmark} gives
\[
    \Phi_i\le144W_i(A)\le864g_i(A).
\]

\end{proof}

\subsubsection{Progress of internal operations}
\label{sec:apx-local}

We next show that an operation whose priority is at least the
cutoff decreases the tail by at least one. We also bound the
change caused by an input update.

\apxLocalProgress*

\begin{proof}
Throughout the proof, an operation's priority is its
priority before execution.

\paragraph{Level decrement.}
Consider a selected decrement at $(S,r)$, and let
$X=S\cap A_t(r)$ and $V=\operatorname{vol}(X,r)$.
For any $e\in X$, Lemma~\ref{lem:apx-levels} gives
$r=\ell(e)\le b(e)\le H(S)$. Together with the non-strict
decrement condition, this gives
\[
    V\ge c(S)2^{-r}\ge1.
\]

The new copy adds two terms, each equal to $2c(S)2^{-r}$:
one for normalized cost and one for reserve. The batch's element
reserve falls from $16V$ to $8V$. Every source-copy term is unchanged,
even when its copy becomes empty. Hence the global potential
decreases by
\[
    8V-4c(S)2^{-r}\ge4V\ge4.
\]
For $i\le r-1$, the tail contains all these contributions,
so the same decrease applies to $\Phi_i$.
For $i=r$, the moved elements are counted before the decrement
but not afterward, at level $r-1$. The new copy is also excluded,
and all other terms are unchanged. Thus the decrease is
$16V\ge16$.
Tails with $i>r$ are unchanged.

\paragraph{Level increment.}
For the selected copy $Q$, write $q=q_Q$ and $h=h_Q$
before execution, and put
\[
    F=C_Q2^{-h},
    \qquad
    V=\operatorname{vol}(\operatorname{cov}_t(Q),h).
\]
Deficiency gives $F>64V$.

Increasing $h_Q$ by one decreases the copy reserve $C_Q2^{-h_Q}$
by $F/2$, while doubling the assigned volumes increases the element
reserve by $16V$. The normalized-cost term $C_Q2^{-q_Q}$ cannot
increase numerically, since $q_Q$ never decreases. Thus the decrease
in the global potential is at least
\[
    \frac F2-16V>\frac F4.
\]
To bound this decrease from below, use nonemptiness
and $b(e)\le H(S_Q)$ for every assigned element:
\[
    V\ge2^{h-H(S_Q)}=\frac1F.
\]
Consequently, $F>64V\ge64/F$, so $F>8$.
The potential decrease therefore exceeds two.

For $i\le q$, both copy terms are counted in $\Phi_i$ before and
after the increment, since the accounting level never decreases.
All affected element terms are also counted: their levels change
from $h\ge q\ge i$ to $h+1$. Thus the change in $\Phi_i$ is exactly
the global change just calculated, including any accounting promotion.

\paragraph{Empty-copy deletion.}
Deleting $Q$ removes its copy energy $\psi_Q\ge2$.
No other contribution changes, so $\Phi$ and every
$\Phi_i$ with $i\le q_Q$ decrease by at least two.

\paragraph{Input updates.}
An arrival creates $Q$ at $q_Q=h_Q=b(e)-1$. Its normalized-cost
term and copy reserve are, respectively,
\[
    C_Q2^{-q_Q}=2,\qquad C_Q2^{-h_Q}=2.
\]
The element reserve is
$16\operatorname{vol}(e,b(e)-1)=8$. Thus the global potential
increases by exactly $2+2+8=12$ before any internal operation;
each tail increases by at most $12$.

A departure removes only the departing element's reserve. Copy
costs and levels are unchanged, so every $N_i$ and every copy reserve
are unchanged. Neither $\Phi$ nor any $\Phi_i$ can increase.
\end{proof}

\subsubsection{The boundary invariant}
\label{sec:apx-boundary}

We prove that each input update creates only a constant excess over
the desired bound. While the excess is positive, every selected
operation reduces it. Once it is zero, neither priority case can
make it positive again.

\apxBoundaryInvariant*

\begin{proof}
Fix $i$ and induct over update boundaries. Initially,
$\Phi_i=g_i(\emptyset)=0$. Suppose the invariant holds at boundary
$t-1$. Immediately after the next input update, the induction
hypothesis and Lemmas~\ref{lem:apx-benchmark} and~\ref{lem:apx-progress}
give
\begin{align*}
    \Phi_i
    \le864g_i(A_{t-1})+12\le864g_i(A_t)+876.
\end{align*}
The active set $A_t$ is fixed during the ensuing repair phase.
Hence the excess $E_i$ defined in~\eqref{eq:apx-excess} as $E_i=\max\{\Phi_i-864g_i(A),0\}$ starts as at
most $876$, and its comparison value $864g_i(A_t)$ does not change.

\emph{If $E_i>0$, the next operation decreases it.}
The state is not clean at $i$: otherwise
Proposition~\ref{prop:apx-quiet} would give
$\Phi_i\le864g_i(A_t)$.
An operation of priority at least $i$ is therefore applicable.
The algorithm cannot stop for lack of work, and maximum-priority
selection chooses an operation of priority at least $i$.
By Lemma~\ref{lem:apx-progress}, its net decrease in $\Phi_i$ is at
least one. Since $g_i(A_t)$ is fixed, the excess decreases by at
least one unless it reaches zero.

\emph{If $E_i=0$, the next operation keeps it zero.}
An operation of priority at least $i$ decreases $\Phi_i$.
After a selected operation below $i$, the post-operation part of
Proposition~\ref{prop:apx-quiet} gives
$\Phi_i\le864g_i(A_t)$.
Thus every selected operation satisfies
\[
    E_i^{\mathrm{after}}
    \le\max\{E_i^{\mathrm{before}}-1,0\}.
\]
After at most $876$ operations, $E_i=0$ and remains zero.
If the algorithm stops earlier for lack of an applicable operation,
the state is clean at $i$ and the same bound follows from the
certificate. In either case, the budget of $876$ suffices.

Although we fixed a cutoff $i$ in the proof, the same
sequence of operations works for all cutoffs. Whenever
$E_i>0$, there is an applicable operation of priority
at least $i$. Maximum-priority selection therefore
chooses an operation whose priority is at least every
cutoff with $E_i>0$. By Lemma~\ref{lem:apx-progress},
this operation reduces each such $E_i$ by at least one
or brings it to zero. Since already satisfied bounds
remain valid, a single budget of $876$ operations suffices to establish $\Phi_i\le864g_i(A_t)$ for all
$i$ simultaneously. Finally, $\Phi_i\ge0$ follows directly from its definition.
\end{proof}

Combining this invariant with~\eqref{eq:apx-cost-domination}
proves~\eqref{eq:apx-cost-target}. The three cost bounds in
Section~\ref{sec:apx-sketch} then give the
$O(1+\log n_t)$ approximation for nonempty instances.
Rounding changes the ratio by at most a factor of two. This completes the proof of Theorem \ref{thm:intro-basic}.

\begin{remark}\label{remark:slow-implimentation}
    Proposition~\ref{prop:apx-boundary} and Lemma~\ref{lem:apx-progress} show that $\Phi\le864n_{t}+876$ after the $t$-th input update $t$ and at every completed operation till the next input update. Since each retained copy contributes $\psi_Q\ge2$ to potential $\Phi$, there are at most $432n_{t}+438=O(n_t)$ copies at these states. This shows that between $t$-th and $(t+1)$-th input update, the number of retained copies are bounded by $O(n_t)$, whenever $n_t\neq 0$.
\end{remark}

\subsection{A tighter analysis for \texorpdfstring{$O(1+\log\Delta_t)$}{O(1+log Delta)} approximation}
\label{sec:apx-delta}

To replace $n_t$ by $\Delta_t$, sum over cutoffs separately
for each set in an optimum cover. A set covering $k$ active
elements contributes at most $(1+\ln k)$ times its cost,
regardless of the total number of active elements.
Fix an update boundary with $A=A_t\ne\emptyset$ and
write $\Delta=\Delta_t$.

\begin{lemma}
\label{lem:apx-summed-benchmark}
The augmented optima satisfy
\[
    \sum_{j\in\mathbb Z}2^{j-1}g_j(A)
    \le(1+\ln\Delta)\operatorname{OPT}(A).
\]
\end{lemma}

\begin{proof}
Let $\mathcal O$ be an optimal rounded-cost cover of $A$.
For each $S\in\mathcal O$, cover $S\cap A_t^{\ge j}$ either
by selecting $S$ at cost $c(S)2^{-j}$ or by selecting its
elements' virtual singletons, whichever is cheaper.
Together these choices cover $A_t^{\ge j}$. Repeated sets or
singletons need only be paid for once, so
\[
    g_j(A)
    \le\sum_{S\in\mathcal O}
       \min\bigl\{c(S)2^{-j},\,|S\cap A_t^{\ge j}|\bigr\}.
\]

Consider one set $S\in\mathcal O$, and write
$C=c(S)=2^{H(S)}$ and $k=|S\cap A|$. Since costs are
positive, every set in an optimal cover meets $A$,
so $k\ge1$.
Every element $e\in S$ satisfies $b(e)\le H(S)$.
If $j>H(S)$, no element of $S$ can therefore have
base at least $j$, so $S\cap A_t^{\ge j}=\emptyset$. For the remaining cutoffs, its cardinality is at most $k$.
Let $d=\lfloor\log_2 k\rfloor$. Since $C=2^{H(S)}$, the first integer $j$ for which $k2^{j-1}\ge C/2$ is $j=H(S)-d$. Hence,

\begin{align*}
    &\sum_{j\in\mathbb Z}2^{j-1}
       \min\bigl\{C2^{-j},\,|S\cap A_t^{\ge j}|\bigr\}\\
    &\qquad\le \sum_{j<H(S)-d} k2^{j-1}
             + \sum_{j=H(S)-d}^{H(S)} \frac C2\\
    &\qquad= k2^{H(S)-d-1}+(d+1)\frac C2\\
    &\qquad= \frac C2\left(d+1+\frac{k}{2^d}\right)\\
    &\qquad\le C\left(1+\frac12\log_2 k\right)
       \le C(1+\ln k).
\end{align*}
For the second last inequality, concavity gives $x\le 1+\log_2 x$ for $1\le x\le 2$. Applying this with $x=k/2^d$ gives $k/2^d\le 1+\log_2 k-d$. The last inequality follows from $\frac12\log_2 k=\ln k/\ln 4\le\ln k$.

Summing over $\mathcal O$ and using $k\le\Delta$ gives
\[
    \sum_{j\in\mathbb Z}2^{j-1}g_j(A)
    \le\sum_{S\in\mathcal O}c(S)(1+\ln|S\cap A|)
    \le(1+\ln\Delta)\operatorname{OPT}(A).
\]
\end{proof}

Each copy $Q$ contributes $C_Q2^{-q_Q}$ to every $N_i$
with $i\le q_Q$. Since $\sum_{i\le q_Q}2^{i-1}=2^{q_Q}$
for every integer $q_Q$, multiplying each $N_i$ by
$2^{i-1}$ and summing over all integer levels recovers
the full cost of every copy. Thus,
\begin{align*}
    \sum_{Q\in\mathcal S_t}C_Q
    =\sum_{Q\in\mathcal S_t}
      C_Q2^{-q_Q}\sum_{i\le q_Q}2^{i-1}
    \le\sum_{i\in\mathbb Z}2^{i-1}N_i
    \le864\sum_{i\in\mathbb Z}2^{i-1}g_i(A).
\end{align*}

The last inequality uses
$N_i\le\Phi_i\le864g_i(A)$, established in
\eqref{eq:apx-cost-domination} and
Proposition~\ref{prop:apx-boundary}.

The maintained cover costs at most the retained copies.
Applying Lemma~\ref{lem:apx-summed-benchmark} and the
rounding bound gives
\begin{align*}
    \sum_{S:\,\mu_t(S)>0}c_0(S)
    \le\sum_{Q\in\mathcal S_t}C_Q
    \le864(1+\ln\Delta_t)\operatorname{OPT}(A_t)
    \le1728(1+\ln\Delta_t)\operatorname{OPT}_0(A_t).
\end{align*}

If $A_t=\emptyset$, then $g_i(A_t)=0$ for every $i$.
The boundary invariant forces every $\Phi_i$ to vanish.
A retained copy $Q$ would contribute $\psi_Q>0$ to
$\Phi_{q_Q}$, a contradiction. Thus the maintained cover
is empty, completing the proof of
Theorem~\ref{thm:apx-guarantee}.

\section{Building a faster algorithm}
\label{sec:fast-algorithm}

We now modify our algorithm in section \ref{sec:algorithm} to bound the update time at
each input update. The batch algorithm of Section~\ref{sec:algorithm} limits set changes,
but one operation can still move all active elements. We now limit individual element movements as well.  We retain the copies, assignments, rounded costs, base levels,
and maximum-priority scheduling principle from Section~\ref{sec:algorithm}.
However, the operations are modified to allow a batch to remain unfinished when the cover is returned.

Throughout this section and the next, we assume that a fixed bound $N\ge2$ is known at initialization and satisfies $|A_t|\le N$ at all times, we call $N$, the \emph{capacity}. Section~\ref{sec:implementation-unknown-capacity} removes the need to know this bound in advance. Define:
\[
L=\lceil\log_2(2N)\rceil,\qquad \eta=1/L.
\]

We make two modifications for fast execution: \begin{itemize}
    \item Execute each batch movement one element at a time.
    \item Replace geometric volume by a floored volume.
\end{itemize}

We update the scheduling rules accordingly to allow these movements to remain unfinished at the start of the next input update. Section~\ref{sec:fast-analysis} proves the approximation ratio and section \ref{sec:fast-implementation} proves the $O(f\log N)$ worst-case update time bound for this modified algorithm.

\paragraph{Modification 3: Moving one element at a time.}
We execute both level increments and level decrements through
individual element movements. We retain $\ell(e)$ as an
element's actual level and reinterpret $h_Q$ as a copy's
\emph{destination level}.

\begin{figure}[h!]
\centering
\begingroup
\definecolor{incBlue}{HTML}{0072B2}
\definecolor{incAmber}{HTML}{B45A00}
\definecolor{incPaleBlue}{HTML}{EDF5FA}
\definecolor{incPaleAmber}{HTML}{FFF3E4}
\definecolor{incInk}{HTML}{343C44}
\definecolor{incGuide}{HTML}{D9DEE3}
\resizebox{\linewidth}{!}{\begin{tikzpicture}[
    x=1cm,y=0.9cm,
    font=\fontsize{9}{11}\selectfont,
    line cap=round,line join=round,
    >={Stealth[length=4pt,width=4pt]},
    panel/.style={draw=incGuide,line width=0.7pt,rounded corners=3pt},
    arrived/.style={circle,draw=incBlue,fill=incPaleBlue,
        line width=0.8pt,minimum size=6.8mm,inner sep=0pt},
    waiting/.style={circle,draw=incAmber,fill=incPaleAmber,
        line width=0.8pt,dash pattern=on 2pt off 1.3pt,
        minimum size=6.8mm,inner sep=0pt},
    note/.style={font=\fontsize{8}{10}\selectfont,
        text=incInk,align=center},
    incStep/.style={circle,draw=incInk,fill=white,
        line width=0.55pt,minimum size=4mm,inner sep=0pt,
        font=\fontsize{8}{10}\selectfont}
]

\node[font=\fontsize{12}{14}\selectfont] at (7.5,5.35)
    {Executing one level increment of $Q$};

\node[note,anchor=east] at (-0.4,3.35) {Actual\\level};
\foreach \yy/\ll in {2.4/-3,0.9/-4}{
    \draw[incGuide,line width=0.4pt] (-0.2,\yy)--(15,\yy);
    \node[anchor=east,text=incInk] at (-0.4,\yy) {$\ll$};
}

\draw[panel] (0,0.12) rectangle (4.3,3.55);
\draw[panel] (5.35,0.12) rectangle (9.65,3.55);
\draw[panel] (10.7,0.12) rectangle (15,3.55);

\node[font=\fontsize{9.5}{11.5}\selectfont] at (2.15,4.65)
    {(a) Before the increment};
\node[font=\fontsize{9.5}{11.5}\selectfont] at (7.5,4.65)
    {(b) After the first movement};
\node[font=\fontsize{9.5}{11.5}\selectfont] at (12.85,4.65)
    {(c) After completion};
\node at (2.15,4.03) {$h_Q=-4,\quad q_Q=-4$};
\node at (7.5,4.03) {$h_Q=-3,\quad q_Q=-4$};
\node at (12.85,4.03) {$h_Q=-3,\quad q_Q=-4$};

\draw[draw=incBlue,fill=incPaleBlue,line width=0.6pt,
      rounded corners=3pt] (0.3,0.43) rectangle (4,1.37);
\node[anchor=west,text=incBlue] at (0.43,1.67) {$U_Q$};
\foreach \xx/\ee in {1.05/1,2.15/2,3.25/3}{
    \node[arrived] at (\xx,0.9) {$e_{\ee}$};
}
\node[note,fill=white,inner sep=2pt] at (2.15,2.4)
    {No elements at level $-3$};
\node[note] at (2.15,-0.27)
    {Deficient; $R_Q=\emptyset$};

\draw[draw=incBlue,fill=incPaleBlue,line width=0.6pt,
      rounded corners=3pt] (5.65,1.93) rectangle (9.35,2.87);
\node[anchor=west,text=incBlue] at (5.78,3.17) {$U_Q$};
\node[arrived] at (6.4,2.4) {$e_1$};
\draw[draw=incAmber,fill=incPaleAmber,line width=0.6pt,
      dash pattern=on 2pt off 1.3pt,rounded corners=3pt]
      (5.65,0.43) rectangle (9.35,1.37);
\node[anchor=west,text=incAmber] at (5.78,1.67) {$R_Q$};
\node[waiting] at (7.5,0.9) {$e_2$};
\node[waiting] at (8.6,0.9) {$e_3$};
\node[note] at (7.5,-0.27) {Increment unfinished};

\draw[draw=incBlue,fill=incPaleBlue,line width=0.6pt,
      rounded corners=3pt] (11,1.93) rectangle (14.7,2.87);
\node[anchor=west,text=incBlue] at (11.13,3.17) {$U_Q$};
\foreach \xx/\ee in {11.75/1,12.85/2,13.95/3}{
    \node[arrived] at (\xx,2.4) {$e_{\ee}$};
}
\node[note,fill=white,inner sep=2pt] at (12.85,0.9)
    {$R_Q=\emptyset$};
\node[note] at (12.85,-0.27) {Uniform; check funding};

\draw[->,incInk,line width=0.8pt] (4.43,1.72)--(5.2,1.72);
\node[incStep] at (4.82,2.16) {1};
\draw[->,incInk,line width=0.8pt] (9.78,1.72)--(10.55,1.72);
\node[incStep] at (10.17,2.16) {2};

\node[note,text width=6.75cm] at (3.6,-1.45)
    {\textbf{1. Start: one scheduled operation}\\
     Advance $h_Q$, relabel the old $U_Q$ as $R_Q$,\\
     and move $e_1$ to the new $U_Q$.};
\node[note,text width=6.75cm] at (11.4,-1.45)
    {\textbf{2. Continue: two scheduled operations}\\
     Move $e_2$, then $e_3$,\\
     one element per continuation.};

\node[note,text width=15.6cm] at (7.5,-2.65)
    {
     After completion:  commit (if funded) or another starting increment (if deficient) becomes eligible for scheduling.};
\end{tikzpicture}
}\endgroup
\caption{One level increment executed through individual movements.
Starting the increment advances the destination and moves the first
element in the same operation. Each continuation moves one waiting
element. All three elements survive and remain assigned to $Q$.
The accounting level stays fixed; once the copy is uniform, its
deficiency condition determines whether a commit or another increment
is applicable.}
\label{fig:increment-lists}
\end{figure}
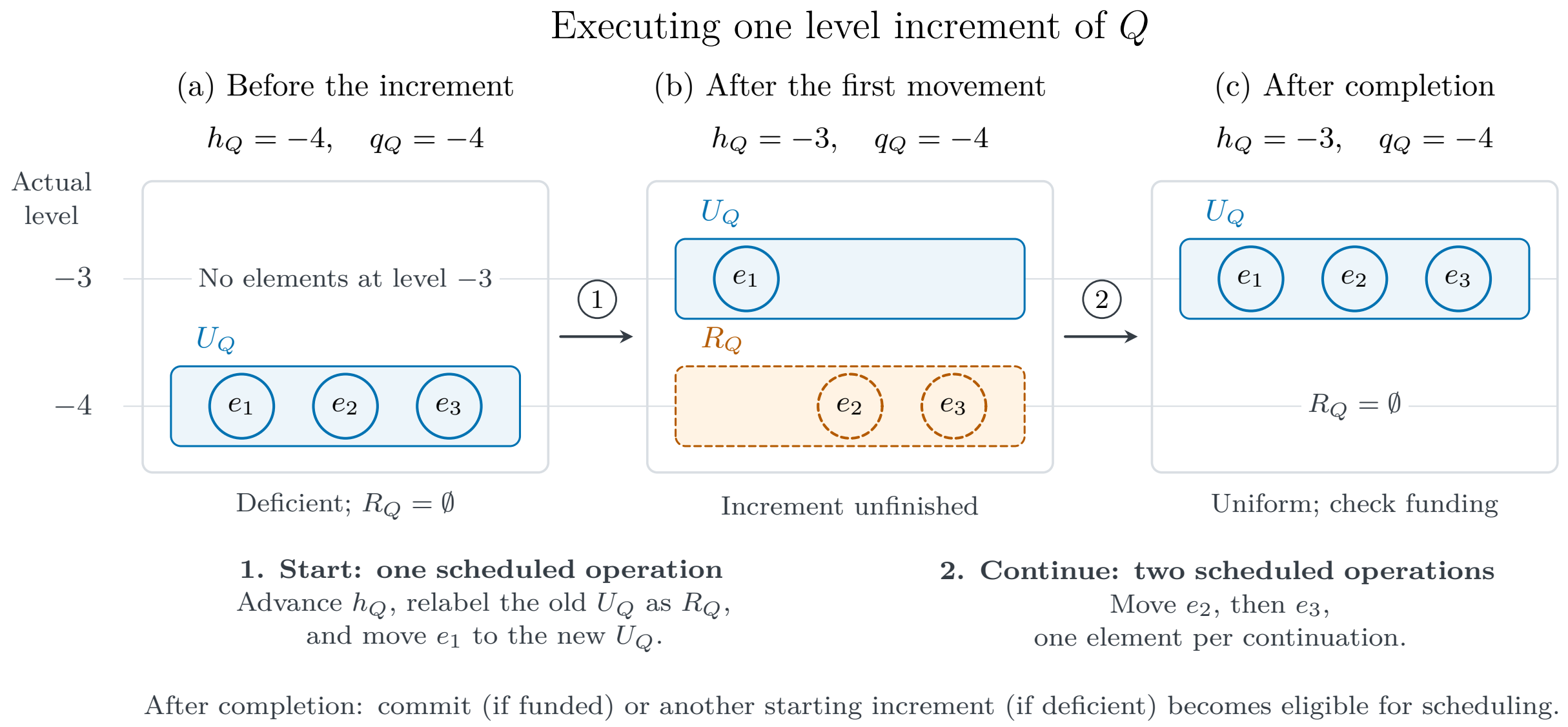

\smallskip
\noindent\textbf{Level increments.}
In Section~\ref{sec:algorithm}, a level increment raises all elements assigned to a copy in a single operation.
We now raise these elements one at a time, using a separate scheduled operation for each element. Thus, while an increment is unfinished, some assigned elements are at the new level and the remaining elements are still one level below it. We therefore treat $h_Q$ as the copy's \emph{destination level} and maintain two assignment lists:
\[
\begin{array}{ll}
    U_Q: & \text{assigned elements at actual level }h_Q,\\
    R_Q: & \text{assigned elements waiting at actual level }h_Q-1.
\end{array}
\]
Thus $\operatorname{cov}_t(Q)=U_Q\mathbin{\dot\cup}R_Q$. $R_Q$ is called the \emph{waiting list}. The operations are defined as follows:

\smallskip
\noindent\emph{Start increment.}
Suppose $Q$ is nonempty, and $P_Q=R_Q=\emptyset$ ($P_Q$ is defined in the Level decrement part). If $Q$ is deficient, increase $h_Q$ by one, relabel the old $U_Q$ list as $R_Q$, and create an empty $U_Q$ list. Immediately remove the head element $e$ from $R_Q$, set $\ell(e)\leftarrow h_Q$, and append it to $U_Q$. \EMPH{Starting the increment and moving its first element together count as one operation, called a ``starting increment''}. The accounting level $q_Q$ remains unchanged.

\smallskip
\noindent\emph{Continue increment.}
\EMPH{If $R_Q\ne\emptyset$, remove its head element $e$, set $\ell(e)\leftarrow h_Q$, and append it to $U_Q$. This is one operation, called ``increment continuation''.} The element remains
assigned to $Q$, and neither $h_Q$ nor $q_Q$ changes.
While $R_Q$ is nonempty, continue moving its surviving elements without retesting deficiency.

\smallskip
\noindent\emph{Commit.}
If $U_Q\neq \emptyset$ and $P_Q=R_Q=\emptyset$; test deficiency of $Q$ at $h_Q$. If it is deficient, another starting increment is applicable.
\EMPH{If it is funded and $q_Q<h_Q$, a ``commit'' is applicable; it sets $q_Q\leftarrow h_Q$ and changes nothing else.} 
If it is funded with $q_Q=h_Q$, neither operation is needed. A commit changes only the accounting level; assignments, actual levels, and the destination remain unchanged. In particular, funding alone no longer implies $q_Q=h_Q$: the copy may still be waiting for its commit. We refer the reader to figure \ref{fig:increment-lists} for clarity.

\smallskip
\noindent\textbf{Level decrements.}
In Section~\ref{sec:algorithm}, a level decrement or stabilization $(S,r)$ adds a new copy $Q$ of $S$ and reassigns its entire batch in one operation.
We now separate the copy addition from the element transfers and execute each transfer as a separate scheduled operation.

\smallskip
\noindent\emph{Opening.}
When the scheduler selects a stabilization for $(S,r)$, add a fresh copy $Q$ of $S$ and set
\[
    q_Q=h_Q=r-1,\qquad
    U_Q=R_Q=\emptyset,\qquad
    P_Q=S\cap A_t(r),
\]
using the state immediately before execution.
The \emph{pending list} $P_Q$ records the elements selected for reassignment to $Q$ whose transfers have not been executed yet. We call a copy $Q$ \emph{uniform} when $P_Q=R_Q=\emptyset$. Such a copy has no pending transfers or unfinished increment, and every element assigned to it
has actual level $h_Q$.
Opening changes no assignment or actual level.
In particular, a pending element $e$ remains at level $r$, assigned to and covered by its previous copy $Q'=\phi_t(e)$. \EMPH{This copy opening is counted as an operation, called ``opening''}.  

\smallskip
\noindent\emph{Continue decrement.}
If $P_Q\ne\emptyset$, a continuation transfers one element $e$ of $P_Q$. Let $Q'=\phi_t(e)$ before execution. Remove $e$ from $P_Q$ and from its assignment list in $Q'$ (i.e. either $U_{Q'}$ or $R_{Q'}$), then set
\[
    \phi_t(e)\leftarrow Q,\qquad
    \ell(e)\leftarrow h_Q=r-1,
\]
and append $e$ to $U_Q$. \EMPH{This transfer of $e$ from $P_Q$ to $U_Q$ is counted as one operation, called ``decrement continuation''}. Only this operation changes $e$'s assignment from $Q'$ to $Q$ and lowers its actual level by one. Neither copy's accounting or destination level changes. The copy remains retained even if it becomes empty.

If a pending element departs through an input update,
remove it from both $P_Q$ and its current assignment;
it is not transferred to $Q$.
When the final pending element transfers or departs,
$P_Q$ becomes empty and the algorithm reevaluates $Q$'s
next operation. No separate operation is needed to
complete the batch.

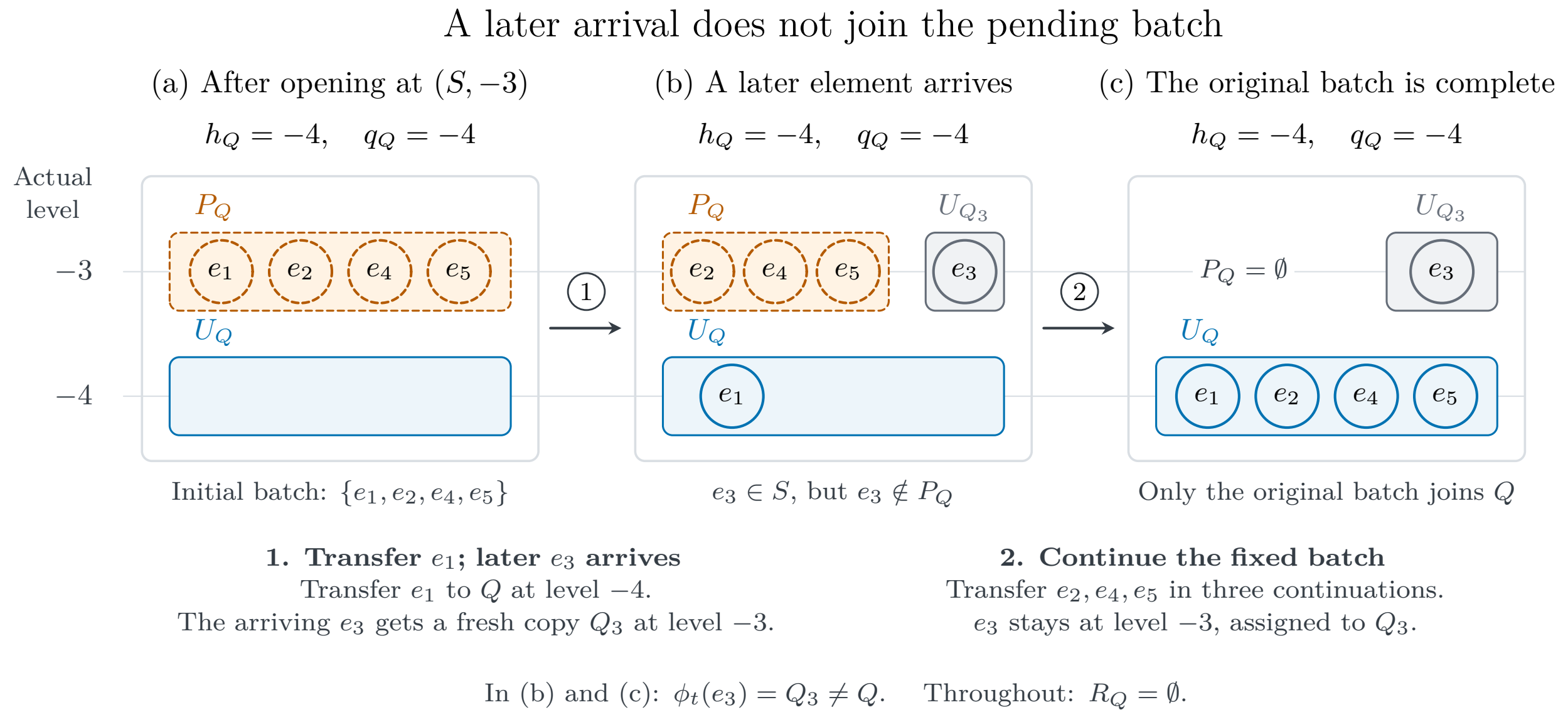
\begin{figure}[h!]
\centering
\begingroup

\definecolor{decBlue}{HTML}{0072B2}
\definecolor{decAmber}{HTML}{B45A00}
\definecolor{decPaleBlue}{HTML}{EDF5FA}
\definecolor{decPaleAmber}{HTML}{FFF3E4}
\definecolor{decInk}{HTML}{343C44}
\definecolor{decGuide}{HTML}{D9DEE3}
\definecolor{decGrey}{HTML}{656D78}
\definecolor{decPaleGrey}{HTML}{F0F2F4}

\resizebox{\linewidth}{!}{\begin{tikzpicture}[
    x=1cm,
    y=0.9cm,
    font=\fontsize{9}{11}\selectfont,
    line cap=round,
    line join=round,
    >={Stealth[length=4pt,width=4pt]},
    panel/.style={
        draw=decGuide,
        line width=0.7pt,
        rounded corners=3pt
    },
    assigned/.style={
        circle,
        draw=decBlue,
        fill=decPaleBlue,
        line width=0.8pt,
        minimum size=6.8mm,
        inner sep=0pt
    },
    pending/.style={
        circle,
        draw=decAmber,
        fill=decPaleAmber,
        line width=0.8pt,
        dash pattern=on 2pt off 1.3pt,
        minimum size=6.8mm,
        inner sep=0pt
    },
    later/.style={
        circle,
        draw=decGrey,
        fill=decPaleGrey,
        line width=0.8pt,
        minimum size=6.8mm,
        inner sep=0pt
    },
    note/.style={
        font=\fontsize{8}{10}\selectfont,
        text=decInk,
        align=center
    },
    decStep/.style={
        circle,
        draw=decInk,
        fill=white,
        line width=0.55pt,
        minimum size=4mm,
        inner sep=0pt,
        font=\fontsize{8}{10}\selectfont
    }
]

\node[font=\fontsize{12}{14}\selectfont]
    at (7.5,5.35)
    {A later arrival does not join the pending batch};

\node[note,anchor=east] at (-0.4,3.35)
    {Actual\\level};

\foreach \yy/\levelvalue in {2.4/-3,0.9/-4}{
    \draw[decGuide,line width=0.4pt]
        (-0.2,\yy)--(15,\yy);
    \node[anchor=east,text=decInk]
        at (-0.4,\yy) {$\levelvalue$};
}

\draw[panel] (0,0.12) rectangle (4.3,3.55);
\draw[panel] (5.35,0.12) rectangle (9.65,3.55);
\draw[panel] (10.7,0.12) rectangle (15,3.55);

\node[font=\fontsize{9.5}{11.5}\selectfont]
    at (2.15,4.65)
    {(a) After opening at $(S,-3)$};

\node[font=\fontsize{9.5}{11.5}\selectfont]
    at (7.5,4.65)
    {(b) A later element arrives};

\node[font=\fontsize{9.5}{11.5}\selectfont]
    at (12.85,4.65)
    {(c) The original batch is complete};

\foreach \xx in {2.15,7.5,12.85}{
    \node at (\xx,4.03)
        {$h_Q=-4,\quad q_Q=-4$};
}

\draw[
    draw=decAmber,
    fill=decPaleAmber,
    line width=0.6pt,
    dash pattern=on 2pt off 1.3pt,
    rounded corners=3pt
] (0.3,1.93) rectangle (4,2.87);

\node[anchor=west,text=decAmber]
    at (0.43,3.17) {$P_Q$};

\foreach \xx/\ee in {0.86/1,1.72/2,2.58/4,3.44/5}{
    \node[pending] at (\xx,2.4) {$e_{\ee}$};
}

\draw[
    draw=decBlue,
    fill=decPaleBlue,
    line width=0.6pt,
    rounded corners=3pt
] (0.3,0.43) rectangle (4,1.37);

\node[anchor=west,text=decBlue]
    at (0.43,1.67) {$U_Q$};

\node[note] at (2.15,0.9) {};

\node[note] at (2.15,-0.27)
    {Initial batch: $\{e_1,e_2,e_4,e_5\}$};

\draw[
    draw=decAmber,
    fill=decPaleAmber,
    line width=0.6pt,
    dash pattern=on 2pt off 1.3pt,
    rounded corners=3pt
] (5.65,1.93) rectangle (8.1,2.87);

\node[anchor=west,text=decAmber]
    at (5.78,3.17) {$P_Q$};

\foreach \xx/\ee in {6.08/2,6.87/4,7.66/5}{
    \node[pending] at (\xx,2.4) {$e_{\ee}$};
}

\draw[
    draw=decGrey,
    fill=decPaleGrey,
    line width=0.6pt,
    rounded corners=3pt
] (8.5,1.93) rectangle (9.35,2.87);

\node[text=decGrey]
    at (8.925,3.17) {$U_{Q_3}$};

\node[later] at (8.925,2.4) {$e_3$};

\draw[
    draw=decBlue,
    fill=decPaleBlue,
    line width=0.6pt,
    rounded corners=3pt
] (5.65,0.43) rectangle (9.35,1.37);

\node[anchor=west,text=decBlue]
    at (5.78,1.67) {$U_Q$};

\node[assigned] at (6.4,0.9) {$e_1$};

\node[note] at (7.5,-0.27)
    {$e_3\in S$, but $e_3\notin P_Q$};

\node[note,fill=white,inner sep=2pt]
    at (11.95,2.4) {$P_Q=\emptyset$};

\draw[
    draw=decGrey,
    fill=decPaleGrey,
    line width=0.6pt,
    rounded corners=3pt
] (13.5,1.93) rectangle (14.7,2.87);

\node[text=decGrey]
    at (14.1,3.17) {$U_{Q_3}$};

\node[later] at (14.1,2.4) {$e_3$};

\draw[
    draw=decBlue,
    fill=decPaleBlue,
    line width=0.6pt,
    rounded corners=3pt
] (11,0.43) rectangle (14.7,1.37);

\node[anchor=west,text=decBlue]
    at (11.13,1.67) {$U_Q$};

\foreach \xx/\ee in {11.56/1,12.42/2,13.28/4,14.14/5}{
    \node[assigned] at (\xx,0.9) {$e_{\ee}$};
}

\node[note] at (12.85,-0.27)
    {Only the original batch joins $Q$};

\draw[->,decInk,line width=0.8pt]
    (4.43,1.72)--(5.2,1.72);
\node[decStep] at (4.82,2.16) {1};

\draw[->,decInk,line width=0.8pt]
    (9.78,1.72)--(10.55,1.72);
\node[decStep] at (10.17,2.16) {2};

\node[note,text width=6.75cm] at (3.6,-1.45) {
    \textbf{1. Transfer $e_1$; later $e_3$ arrives}\\
    Transfer $e_1$ to $Q$ at level $-4$.\\
    The arriving $e_3$ gets a fresh copy $Q_3$ at level $-3$.
};

\node[note,text width=6.75cm] at (11.4,-1.45) {
    \textbf{2. Continue the fixed batch}\\
    Transfer $e_2,e_4,e_5$ in three continuations.\\
    $e_3$ stays at level $-3$, assigned to $Q_3$.
};

\node[note,text width=15.6cm] at (7.5,-2.63) {
    
    \mbox{In (b) and (c): $\phi_t(e_3)=Q_3\ne Q$.}
    \quad
    \mbox{Throughout: $R_Q=\emptyset$.}
};

\end{tikzpicture}}
\endgroup

\caption{The batch of a decrement is fixed when its copy is opened.
Opening $(S,-3)$ sets $P_Q=\{e_1,e_2,e_4,e_5\}$ and $U_Q=\emptyset$.
After $e_1$ transfers, an intervening repair phase ends with the batch unfinished. A later update inserts $e_3\in S$ with base $-2$, placing it at level $-3$ in a fresh cheapest-set copy $Q_3$. It does not join the old pending batch of $Q$. Its surviving original members $e_2,e_4,e_5$ subsequently transfer to $Q$; the illustrated $e_3$ stays with $Q_3$. Other operations are omitted.}
\label{fig:decrement-lists}

\end{figure}

The pending batch $P_Q$ is created and fixed when the new copy $Q$ is created for the level decrement of $(S,r)$. An element that reaches level $r$ afterward, is not added to $P_Q$, even if it belongs to $S$. For example, suppose $P_Q=\{e_1,e_2,e_4,e_5\}$ at opening. After $e_1$ transfers to $Q$, the pending list becomes $P_Q=\{e_2,e_4,e_5\}$. If another element $e_3\in S$ subsequently reaches level $r$, it does not join $P_Q$: $P_Q$ remains $\{e_2,e_4,e_5\}$. We refer the reader to figure \ref{fig:decrement-lists} for clarity.

An element $e$ may belong to $R_Q\cap P_{Q'}$ for distinct copies $Q,Q'$: which means, $e$ is still assigned to $Q$, while awaiting reassignment to $Q'$. The priority rule gives its decrement continuation precedence over an increment by its current copy. Lemma \ref{lem:fast-structure} shows that each active element belongs to at most one pending list.

Note that at most one of $P_Q,R_Q$ is nonempty. We call $Q$ \emph{uniform} when both are empty; all its assigned elements then have actual level $h_Q$.
Every active element remains assigned to exactly one
retained copy. \EMPH{As in Section~\ref{sec:algorithm}, deleting an empty copy is a separate scheduled operation, called ``deletion''}; a transfer that empties its source copy does not delete that copy.

\paragraph{Input arrivals and departures.}
On arrival of $e$, create a fresh copy $Q$ of its cheapest
set $S_e$ with $q_Q=h_Q=\ell(e)=b(e)-1$,
$U_Q=\{e\}$, and $R_Q=P_Q=\emptyset$.
On departure, remove $e$ from its assignment list and
from its pending list, if any. As in the slower
algorithm, empty copies are retained until their
scheduled deletion.

\paragraph{Scheduling and work budget.}
After each input update, execute scheduled
operations with a fresh budget of $513$ points. At each selection, choose an applicable operation of \emph{maximum integer priority}. At equal priority, use the category order for tie breaking:
\[
    \text{decrement continuation}
    \;\succ\;
    \text{decrement opening}
    \;\succ\;
    \text{copy operation},
\]
where copy operations are starting increments, increment continuations, commits, and deletions.
Remaining ties are broken by FIFO order within each
priority and category.

The following table gives each operation's priority and work points. Priorities are evaluated before execution; in particular, a commit uses the old accounting level.
\begin{center}
\begin{tabular}{@{}lcc@{}}
\hline
Operation & Priority & Work points\\
\hline
Opening $(S,r)$
    & $r$ & $1$\\
Decrement continuation into $Q$
    & $h_Q+1$ & $1/L$\\
Starting increment $Q$ 
    & $q_Q$ & $1/L$\\
Increment continuation of $Q$
    & $q_Q$ & $1/L$\\
Commit $Q$
    & old $q_Q$ & $1$\\
Deletion of $Q$
    & $q_Q$ & $1$\\
\hline
\end{tabular}
\end{center}

After each input update or completed operation, recheck the decrement-opening condition for every set-level pair whose total volume changed (we explained why this rechecking is needed after every operation, in section \ref{sec:algorithm-deamortization}). For each new copy, and each retained copy whose lists ($U_Q$, $R_Q$, or $P_Q$), levels, or assigned volume changed, determine its next applicable operation. Finish these checks before the scheduler selects another operation. Thus an unfinished increment or decrement may pause while another operation takes precedence.

We select the maximum-priority operation before comparing its charge with the remaining budget. If it does not fit, stop and return the maintained cover; it is not substituted by another ``cheaper'' operation. Also stop if no operation is applicable.
Unfinished work remains recorded for subsequent input
updates, and unused work points are discarded.

The budget permits at most $513$ openings, commits,
and empty-copy deletions in total, and at most $513L$ individual element movements. Hence each input update performs $O(1)$ copy additions and deletions and $O(L)=O(\log N)$ element movements. Adding the fresh copy for an arriving element occurs before these scheduled operations and contributes at most one additional copy addition.

\medskip
\noindent\fbox{\begin{minipage}{\dimexpr\linewidth-2\fboxsep-2\fboxrule\relax}
\textbf{What is the motivation for Modification 3?}

The operation limit in Section~\ref{sec:algorithm} bounds copy additions and deletions, but not the work performed within an operation. A single level increment or decrement may move all $n_t$ active elements, requiring updates to their levels, assignments, and incident-set records. Thus bounding the number of operations alone in section \ref{sec:algorithm-deamortization} does not give the desired worst-case update time.

We therefore schedule each element movement separately.
The lists $R_Q$ and $P_Q$ record the elements whose
increments and reassignments, respectively, have not been executed yet. These lists allow the algorithm to stop between movements when the budget is exhausted and resume the unfinished work after the next input update. Coverage is preserved throughout, since increments do not change assignments, and an element pending reassignment remains assigned to its previous copy until its transfer executes. Therefore the algorithm always returns a feasible cover at each update boundary. 

The work charges limit each input update to $O(\log N)$ individual element movements and $O(1)$ copy additions and deletions. Each movement requires updating records for at most $f$ incident input sets. The incidence lists described in section \ref{sec:implementation} support these updates in $O(f)$ time per movement, so their total contribution to the update time is $O(f\log N)$.

\end{minipage}}
\medskip

\paragraph{Modification 4: Floored volume.}

We replace GKKP's geometric element volume by the
\emph{floored volume}
\begin{equation}
    \operatorname{vol}(e,i)
    =\max\{2^{i-b(e)},\eta\}.
    \label{eq:fast-volume}
\end{equation}
Thus every element has volume at least $1/L$ at every
level. We keep the same formulas for total volume and density, replacing geometric element volumes by floored volumes.

All subsequent stabilization opening and deficiency tests use this floored volume; their triggering conditions \eqref{eq:algorithm-capture} and \eqref{eq:algorithm-deficiency} remain unchanged. Deficiency is tested only for nonempty uniform copies. 

\medskip
\noindent\fbox{\begin{minipage}{\dimexpr\linewidth-2\fboxsep-2\fboxrule\relax}
\textbf{Motivation for floored volume}

A single element movement (increment or decrement) costs $1/L$ work points. Moving every element of a batch $X$ once therefore costs $|X|/L$ work points, excluding the separate charge for opening its destination copy. The geometric volume (used in GKKP algorithm and our first algorithm) of $X$ can be much smaller than this charge, because an element's geometric volume decreases exponentially below its base.

The floored volume gives the comparison
\[
    \frac{|X|}{L}
    \le \sum_{e\in X}\operatorname{vol}(e,i)
    =\operatorname{vol}(X,i).
\]
Thus the volume of a batch is lower bounded by the work points required to move each of its elements once.
This lower bound is instrumental to compute the update time in Section~\ref{sec:fast-implementation} to account for individual movements.
\end{minipage}}

\subsection{Level bounds and protection of pending elements}
\label{sec:fast-structure}

We first prove the structural properties needed for the approximation analysis. We evaluate each state after an input arrival or departure, or a completed  operation. 

The assigned sets $\operatorname{cov}_t(Q)$ partition $A_t$. Every element assigned to $Q$ has actual level $h_Q$ if it belongs to $U_Q$,
and $h_Q-1$ if it belongs to $R_Q$.

We use the eligibility rules from section \ref{sec:fast-algorithm}: a copy with
$P_Q\ne\emptyset$ has only a \emph{decrement continuation}.
The other copy operations require $P_Q=\emptyset$.
In particular, a \emph{deletion} requires
$U_Q=R_Q=P_Q=\emptyset$.

\begin{lemma}[Level bounds and protection of pending elements]
\label{lem:fast-structure}
At every state, the following properties hold.
\begin{enumerate}
    \item \textbf{Level bounds.}
    Every retained copy $Q$, including an empty copy,
    satisfies
    \[
        H(S_Q)-L\le q_Q\le h_Q\le H(S_Q).
    \]
    Every element $e$ assigned to $Q$ satisfies
    \[
        q_Q\le\ell(e)\le h_Q\le b(e).
    \]
    Consequently, every active element satisfies
    \[
        b(e)-L\le\ell(e)\le b(e).
    \]
    Moreover, $R_Q\ne\emptyset$ implies $q_Q<h_Q$.

    \item \textbf{Pending-list structure.}
    At most one of $P_Q$ and $R_Q$ is nonempty.
    If $P_Q\ne\emptyset$, then
    \[
        q_Q=h_Q,
        \qquad
        \ell(e)=h_Q+1\le b(e)
        \quad(e\in P_Q).
    \]
    The sets $P_Q\cup U_Q$, taken over all copies
    with $P_Q\ne\emptyset$, are pairwise disjoint.

    \item \textbf{Protection of pending elements.}
    An element in $P_Q$ remains in that list and keeps
    its actual level until a \emph{decrement continuation}
    into $Q$ transfers it or an input departure removes it.
\end{enumerate}
Moreover, immediately before any selected internal
operation:
\begin{enumerate}
    \item[(a)] An \emph{opening} selects a batch disjoint
    from $P_Q\cup U_Q$ for every copy $Q$ with
    $P_Q\ne\emptyset$.

    \item[(b)] A copy selected for a
    \emph{starting increment},
    \emph{increment continuation}, \emph{commit}, or
    \emph{deletion} has no assigned element in any
    pending list.
\end{enumerate}
\end{lemma}

\begin{proof}
We induct over input updates and completed internal
operations. Along with the stated properties, we maintain
the defining list relationships
\[
    \operatorname{cov}_t(Q)=U_Q\mathbin{\dot\cup}R_Q,
    \qquad
    \ell(e)=
    \begin{cases}
        h_Q,   & e\in U_Q,\\
        h_Q-1, & e\in R_Q.
    \end{cases}
\]
All properties hold in the initial empty state.
Assume they hold before the next transition.
We first derive~(a) and~(b) from this state, then
verify that the transition preserves the invariants.

Suppose an opening selects a batch containing
$e\in P_Q$. Its source level, and hence its priority,
must be $\ell(e)=h_Q+1$. The decrement continuation into $Q$ has the same priority and takes precedence over the opening.

If the opening instead selects an element of $U_Q$
while $P_Q\ne\emptyset$, its priority is $h_Q$,
strictly below the continuation's priority $h_Q+1$.
Thus neither opening can be selected, proving~(a).

Now suppose a copy $Q$ selected for one of the
operations in~(b) has an assigned element
$e\in P_{Q'}$. The selected operation has priority
$q_Q\le\ell(e)$, whereas the decrement continuation
into $Q'$ has priority $\ell(e)$. That continuation
takes precedence, including in a tie, contradicting
the selection of $Q$. This proves~(b).

\paragraph{Copy levels.}
An arrival creates a copy of $S_e$ with
\[
    q_Q=h_Q=b(e)-1=H(S_e)-1.
\]
These levels lie in the required interval because
$L\ge2$.

Consider an opening for $(S,r)$. Its batch is nonempty,
and every batch element satisfies $r=\ell(e)\le b(e)\le H(S)$.

Thus $r\le H(S)$. To obtain the lower bound, recall
that every active element has volume at most one
and $2^L\ge2N$. If $r\le H(S)-L$, then
\[
    2^r\operatorname{vol}(S\cap A_t(r),r)
    \le2^rN
    \le c(S)N2^{-L}
    \le\frac{c(S)}2,
\]
contradicting the opening condition. Therefore
$H(S)-L<r\le H(S)$.
Since $r$ is an integer, the new copy satisfies
\[
    H(S)-L\le q_Q=h_Q=r-1\le H(S)-1.
\]

A starting increment applies only to a uniform,
nonempty copy. Let $h$ be its destination level
before execution. If $h=H(S_Q)$, every assigned
element satisfies
\[
    h\le b(e)\le H(S_Q)=h.
\]
Such an element has volume one, so
\[
    2^h\operatorname{vol}(U_Q,h)\ge2^h=C_Q,
\]
contradicting deficiency. Hence $h<H(S_Q)$, and
the new destination $h+1$ is at most $H(S_Q)$.
The accounting level is unchanged, so it is strictly
below the new destination.

A commit sets $q_Q\leftarrow h_Q$, preserving the
copy-level bounds. Continuations and input departures
change neither copy level, and deletion removes
the copy. The inequality $q_Q<h_Q$ is established
when an increment starts and persists while $R_Q$
is nonempty, since a commit requires $R_Q=\emptyset$.

\paragraph{Assigned element levels.}
On arrival, the new element satisfies
$q_Q=\ell(e)=h_Q=b(e)-1$.

A decrement continuation moves an element from
level $r$ to a copy with $q_Q=h_Q=r-1$.
Since $r\le b(e)$ before the transfer, afterward
\[
    q_Q=\ell(e)=h_Q=r-1\le b(e).
\]
The remaining elements of its previous copy keep
their assignments and levels.

Consider a starting increment from $h$ to $h+1$.
Before execution, every assigned element is at
level $h\le b(e)$. If some assigned element had
$b(e)=h$, its cheapest set would satisfy
\[
    2^h\operatorname{vol}(S_e\cap A_t(h),h)
    \ge2^h\operatorname{vol}(e,h)
    =c(S_e).
\]
The corresponding opening would have priority
$h\ge q_Q$ and would take precedence over the
starting increment. Therefore every assigned
element has $b(e)\ge h+1$.

The first moved element reaches the new destination
$h+1$ and enters $U_Q$. The remaining elements
enter $R_Q$ and stay at $h$, one level below that
destination. Since $q_Q\le h$ is unchanged, all
assigned-element bounds and list-level relationships
are preserved.

An increment continuation moves an element from
$R_Q$ to $U_Q$ at the destination $h_Q$, which
already satisfies $h_Q\le b(e)$.
A commit raises $q_Q$ only when every assigned
element is at $h_Q$, so it preserves
$q_Q\le\ell(e)$. The other transitions do not change
surviving assignments or actual levels.

Finally, every active element is assigned to a
copy $Q$ whose underlying set contains it.
Thus $b(e)\le H(S_Q)$, and the bounds already
proved give
\[
    b(e)-L
    \le H(S_Q)-L
    \le q_Q
    \le\ell(e)
    \le b(e).
\]

\paragraph{Pending lists.}
An opening creates a fresh copy $Q$ with
$q_Q=h_Q=r-1$, empty $U_Q,R_Q$, and pending
batch $P_Q=S\cap A_t(r)$. Each pending element
therefore has
\[
    \ell(e)=r=h_Q+1\le b(e).
\]
By~(a), the new batch is disjoint from every
existing union $P_{Q'}\cup U_{Q'}$ with
$P_{Q'}\ne\emptyset$.

A decrement continuation into $Q$ moves its selected
element from $P_Q$ to $U_Q$, leaving the union
$P_Q\cup U_Q$ unchanged. Let $Q'$ be the element's
previous owner. This source copy cannot have a
nonempty pending list: if $P_{Q'}\ne\emptyset$,
then $R_{Q'}=\emptyset$, so the element belongs
to both $U_{Q'}$ and $P_Q$, contradicting the
inductive disjointness assertion.
Thus removing the element from its source does
not change any other union under consideration.
If $P_Q$ becomes empty, its union simply leaves
the family required to be pairwise disjoint.

An arrival introduces a newly active element in
a fresh copy with no pending list. A departure
only removes an element from the lists containing it.
Starting increments and increment continuations
operate on copies with empty pending lists and,
by~(b), move only nonpending elements. Commits and
deletions also leave the unions under consideration
unchanged. Hence pairwise disjointness is preserved.

A pending list is created only for a fresh copy
with $R_Q=\emptyset$, and the eligibility rules
prevent an increment from starting while
$P_Q\ne\emptyset$. Thus $P_Q$ and $R_Q$ cannot
both be nonempty. While $P_Q$ remains nonempty,
the only scheduled operation on its copy is a
decrement continuation, which changes neither
$q_Q$ nor $h_Q$. Consequently, $q_Q=h_Q$ persists.

Finally,~(a) prevents a pending element from joining
another opening batch. Disjoint pending lists
prevent another decrement continuation from
selecting it, and~(b) prevents its owner from
moving it upward. It therefore stays in its
pending list at the same actual level until its
designated decrement continuation or an input
departure. This also preserves
$\ell(e)=h_Q+1$ for every element remaining in
$P_Q$, completing the induction.
\end{proof}

A uniform funded copy may still have $q_Q<h_Q$, while
awaiting a \emph{commit}. We will infer $q_Q=h_Q$ only when the scheduling conditions rule out that operation.

\section{Approximation ratio for the faster algorithm}
\label{sec:fast-analysis}

We prove an $O(1+\log\Delta_t)$ approximation ratio for the algorithm in section \ref{sec:fast-algorithm} at every update boundary.

We reuse the approximation argument from section \ref{sec:approximation}. Its final deductions depend only on the normalized retained costs and the augmented covering optima, whose definitions are unchanged. We first make this reduction explicit.
The remaining subsections prove the retained-cost bound for the algorithm of section \ref{sec:fast-algorithm}.

\subsection{Reduction to the retained-cost bound}
\label{sec:fast-reduction}

Recall that the normalized retained-cost tail at cutoff $i$ is
\[
    N_i=\sum_{\substack{Q\in\mathcal S_t\\q_Q\ge i}}
             C_Q2^{-q_Q}.
\]
This sum includes every retained copy at accounting level
at least $i$, including empty copies and copies whose
element movements remain unfinished. As before, counting
all copies upper bounds the cost of the physical cover:
\[
    \sum_{S:\,\mu_t(S)>0}c_0(S)
    \le\sum_{Q\in\mathcal S_t}C_Q.
\]

The augmented covering optimum $g_i(A)$ also retains its
definition from section \ref{sec:approximation}. Thus lemma \ref{lem:apx-benchmark} applies unchanged:
\[
    0\le g_i(A)
    \le\min\bigl\{|A_t^{\ge i}|,\,
                  2^{-i}\operatorname{OPT}(A)\bigr\}.
\]
An input update changes $g_i$ by at most one, and
scheduled operations leave it unchanged.

Section \ref{sec:apx-sketch} derives the three accounting-level cost bounds
from these properties of augmented covering optima and the inequality $N_i\le K g_i(A_t)$. Those deductions apply to the algorithm
of section \ref{sec:fast-algorithm} as well. The augmented optima bound in
lemma \ref{lem:apx-summed-benchmark} gives the corresponding refinement in terms
of $\Delta_t$.

\begin{proposition}[Reduction to retained cost]
\label{prop:fast-reduction}
Suppose that, at an update boundary $t$, an absolute
constant $K$ satisfies \begin{equation}
    N_i\le K g_i(A_t)
    \qquad\text{for every integer }i.
    \label{eq:fast-cost-target}
\end{equation}

If $A_t\ne\emptyset$, then
\[
    \sum_{S:\,\mu_t(S)>0}c_0(S)
    \le2K(1+\ln\Delta_t)\operatorname{OPT}_0(A_t).
\]
If $A_t=\emptyset$, no copy remains retained.
\end{proposition}

\begin{proof}

Recall that we proved in section \ref{sec:approximation}, that  \[\sum_{Q\in\mathcal S_t}C_Q
    =\sum_{i\in\mathbb Z}2^{i-1}
        \sum_{\substack{Q\in\mathcal S_t\\q_Q\ge i}}
             C_Q2^{-q_Q}         
\]
Then after applying \eqref{eq:fast-cost-target} and lemma \ref{lem:apx-summed-benchmark}, we get
\begin{align*}
    \sum_{Q\in\mathcal S_t}C_Q
    &=\sum_{i\in\mathbb Z}2^{i-1}
        \sum_{\substack{Q\in\mathcal S_t\\q_Q\ge i}}
             C_Q2^{-q_Q}\\
    &=\sum_{i\in\mathbb Z}2^{i-1}N_i\\
    &\le K\sum_{i\in\mathbb Z}2^{i-1}g_i(A_t)
        &&\text{by \eqref{eq:fast-cost-target}}\\
    &\le K(1+\ln\Delta_t)\operatorname{OPT}(A_t)
        &&\text{by lemma \ref{lem:apx-summed-benchmark}}.
\end{align*}
The physical cover costs at most the sum of costs of the retained copies, and $\operatorname{OPT}(A_t)\le
2\operatorname{OPT}_0(A_t)$ accounts for rounding. This completes the proof when $A_t\neq \emptyset$.

If $A_t=\emptyset$, then every $g_i(A_t)$ is $0$.
A retained copy $Q$ would contribute the positive term $C_Q2^{-q_Q}$ to $N_{q_Q}$, contradicting
\eqref{eq:fast-cost-target}
\end{proof}

To complete the approximation analysis for the algorithm
of section \ref{sec:fast-algorithm}, we must prove \eqref{eq:fast-cost-target}
at every update boundary for some absolute constant $K$. The properties of $g_i$ and the argument that converts \eqref{eq:fast-cost-target} into an approximation ratio carry over unchanged from section \ref{sec:approximation}.

\subsection{A potential for individual element movements}
\label{sec:fast-potential}

Like our previous algorithm, our goal is to bound $N_i$ by $O(g_i(A))$ at every update boundary. We again use a potential that includes the normalized cost of all
retained copies, together with additional nonnegative terms that allow the potential to decrease even when $N_i$ increases.

Moving elements individually and flooring their volumes introduce three new difficulties. 

\begin{enumerate}
    \item An opening adds a new copy without moving any element.
    \item An increment may remain unfinished, and each subsequent element movement must decrease the potential.
    \item A downward movement may no longer decrease an element's volume because of the volume floor.
\end{enumerate}   

We modify the potential function by addressing each of these difficulties separately.

\paragraph{1. Retained costs and openings.}
For every retained copy $Q$, we include the contribution
$2C_Q2^{-q_Q}$, even if $Q$ has no assigned elements.

In the previous algorithm, a decrement reduces the volume of its entire batch, and this reduction pays for the newly created copy. In the faster algorithm, however, opening a copy does not change the volume of any element: it only makes the selected elements pending. We therefore reduce
an element's contribution to the potential as soon as it becomes pending.

For each active element $e$, define
\[
    \alpha_e=
    \begin{cases}
        8, & \text{if $e$ belongs to a pending list},\\
        16, & \text{otherwise},
    \end{cases}
\]
and assign $e$ \emph{volume energy}
$\alpha_e\operatorname{vol}(e,\ell(e))$.

By Lemma~\ref{lem:fast-structure}, every element in a
selected opening batch is nonpending before the opening.
If the batch has total volume $V$, making its elements
pending reduces their total volume energy from $16V$
to $8V$. As we show in Lemma~\ref{lem:fast-progress},
this decrease is sufficient to pay for the new copy's
contribution while still decreasing the potential.

\paragraph{2. Unfinished increments.}
Raising an element by one level may increase its volume
and hence its volume energy. As in the slower algorithm,
we include the copy reserve $C_Q2^{-h_Q}$, which halves
when the destination level $h_Q$ increases.

However, this reserve decreases only when an increment
starts. It remains unchanged while the remaining
elements move from $R_Q$ to $U_Q$. We therefore add
another reserve for the elements waiting to move up:
\[
    16\operatorname{vol}(R_Q,h_Q).
\]
We call this the \emph{waiting-volume energy}.

To see why we evaluate the waiting elements' volumes
at their destination level $h_Q$, consider an increment
continuation that moves $e\in R_Q$ from $h_Q-1$ to $h_Q$.
Removing $e$ from $R_Q$ decreases the waiting-volume
energy by $16\operatorname{vol}(e,h_Q)$, while its
volume energy increases by
\[
    16\bigl(
        \operatorname{vol}(e,h_Q)
        -\operatorname{vol}(e,h_Q-1)
    \bigr).
\]
The combined decrease is therefore $16\operatorname{vol}(e,h_Q-1)$. Thus the waiting-volume energy pays for the increase
in the element's volume energy and still leaves a
decrease in the potential.

It remains to explain how we pay for creating this
waiting-volume reserve when an increment starts.
Let $h$ be the destination level before the increment,
and let $X$ be the assigned group.
Since $Q$ is deficient,
\[
    C_Q2^{-h}>64\operatorname{vol}(X,h).
\]
Moreover, floored volumes at most double when the
level increases by one. Hence
\[
    16\operatorname{vol}(X,h+1)
    \le32\operatorname{vol}(X,h)
    <\frac12 C_Q2^{-h}.
\]
The right-hand side is precisely the decrease in the
copy reserve when the destination level increases
from $h$ to $h+1$. This decrease is sufficient to
create the waiting-volume reserve and account for
the first element movement.

Combining the three copy contributions, we define
the \emph{copy energy} of $Q$ as
\begin{equation}
    Z_Q
    =2C_Q2^{-q_Q}+C_Q2^{-h_Q}
       +16\operatorname{vol}(R_Q,h_Q).
    \label{eq:fast-copy-potential}
\end{equation}

\paragraph{3. Accounting for the volume floor.}
When a decrement continuation moves an element $e$
from level $r$ to $r-1$, the element is no longer
pending, so its coefficient $\alpha_e$ increases
from $8$ to $16$.

Without flooring, the element's volume halves,
and these two changes cancel each other.
With flooring, however, the volume may remain
unchanged. In particular,
\[
\begin{aligned}
    16\operatorname{vol}(e,r-1)
    =\max\{8\operatorname{vol}(e,r),16\eta\}
    \le8\operatorname{vol}(e,r)+8\eta.
\end{aligned}
\]
Thus a downward movement may increase the element's
volume energy by as much as $8\eta$.

We need an additional reserve that decreases with
each downward movement, even when the element's
volume remains unchanged.

Recall from Lemma~\ref{lem:fast-structure} that every
active element satisfies
\[
    b(e)-L\le\ell(e)\le b(e).
\]
We assign each element a contribution of $12\eta$
at every integer level from $b(e)-L$ through $\ell(e)$.
Since there are at most $L+1$ such levels and
$\eta=1/L$, the total additional contribution of
each element is $O(1)$.

When an element moves down by one level, it loses
one contribution of $12\eta$. This outweighs the
possible increase of $8\eta$ in its volume energy,
giving a net decrease of at least $4\eta$.

When an element moves up by one level, it gains
one contribution of $12\eta$. However, as explained
above, the combined copy and element volume energies
decrease by at least $16\operatorname{vol}(e,r)$,
where $r$ is the element's level before the movement.
Since $\operatorname{vol}(e,r)\ge\eta$, the total
potential still decreases by at least
\[
    16\operatorname{vol}(e,r)-12\eta\ge4\eta.
\]

\paragraph{The potential and its tails.}
We now combine all the contributions defined above.
As in the slower algorithm, the accounting level
$q_Q$ determines where the copy energy $Z_Q$ is
placed, while an element's volume energy is placed
at its actual level $\ell(e)$. Its additional
contributions of $12\eta$ are placed at the
corresponding individual levels.

The total potential is
\begin{equation}
    \Phi
    =\sum_{Q\in\mathcal S_t}Z_Q
      +\sum_{e\in A_t}
        \left(
          \alpha_e\operatorname{vol}(e,\ell(e))
          +12\eta\bigl(\ell(e)-b(e)+L+1\bigr)
        \right).
    \label{eq:fast-total-potential}
\end{equation}

For each integer cutoff $i$, define $\Phi_i$ as the
sum of all contributions placed at levels at least
$i$. Thus a copy contributes $Z_Q$ if $q_Q\ge i$,
and an element contributes its volume energy if
$\ell(e)\ge i$.

For an element with $\ell(e)\ge i$, let
\[
    d_i(e)=\ell(e)-\max\{i,b(e)-L\}+1
\]
denote the number of its additional contributions
at levels at least $i$.

For example, if $b(e)-L=-5$ and $\ell(e)=-2$, the
element has a contribution of $12\eta$ at each
of the four levels $-5,-4,-3,-2$.
For cutoff $i=-3$, only the contributions at levels
$-3$ and $-2$ are included, so $d_{-3}(e)=2$.

Combining these contributions gives
\begin{equation}
    \Phi_i
    =\sum_{\substack{Q\in\mathcal S_t\\q_Q\ge i}}Z_Q
      +\sum_{\substack{e\in A_t\\\ell(e)\ge i}}
        \left(
          \alpha_e\operatorname{vol}(e,\ell(e))
          +12\eta d_i(e)
        \right).
    \label{eq:fast-tail-potential}
\end{equation}

All contributions are nonnegative, and both $\Phi$
and every $\Phi_i$ vanish in the initial empty state.
These quantities are used only in the analysis.
In particular,
\begin{equation}
    2N_i
    =2\sum_{\substack{Q\in\mathcal S_t\\q_Q\ge i}}
          C_Q2^{-q_Q}
    \le\Phi_i.
    \label{eq:fast-cost-domination}
\end{equation}

The remainder of the analysis follows the same
structure as that of the slower algorithm.
We show that each internal operation of priority
at least $i$ decreases $\Phi_i$ by at least its
work charge, and that any selected operation of
priority below $i$ leaves $\Phi_i$ bounded by
$O(g_i(A))$.

Using these two properties together with the
bounded change caused by one input update, we prove
\[
    \Phi_i\le486g_i(A_t)
\]
at every update boundary. By
\eqref{eq:fast-cost-domination}, this establishes
\eqref{eq:fast-cost-target} with $K=243$.

\subsubsection{Local changes in the potential}
\label{sec:fast-progress}

We now bound the changes caused by input updates and internal operations. We show that an input update increases the potential by only a constant amount and each operation decreases the total potential and every tail whose cutoff is at most the operation's priority.

\begin{lemma}[Changes caused by input updates]
\label{lem:fast-input-change}
An arrival increases $\Phi$ and every $\Phi_i$ by at
most $26$. A departure cannot increase $\Phi$ or any
$\Phi_i$.
\end{lemma}

\begin{proof}
An arrival creates a fresh copy with
$q_Q=h_Q=b(e)-1$ and $R_Q=\emptyset$.
Since $C_Q=2^{b(e)}$, its copy energy is
\[
    Z_Q=3C_Q2^{-(b(e)-1)}=6.
\]
The arriving element is nonpending and has volume
$1/2$, so its volume energy is $8$. Its additional entries occupy the $L$ levels from
$b(e)-L$ through $b(e)-1$ and contribute
$12\eta L=12$. No other existing contribution changes. Thus the arrival increases $\Phi$ by $6+8+12=26$, and each tail $\Phi_i$ by at most $26$.

A departure removes the element's volume energy and
all its additional entries. If the element belongs
to its assigned copy's $R$-list, the departure also
removes its waiting-volume contribution.
Copy levels and all other contributions remain
unchanged. Hence neither $\Phi$ nor any tail $\Phi_i$ increases.
\end{proof}

\begin{lemma}[Progress during internal operations]
\label{lem:fast-progress}
Let $p$ be the priority of a selected internal operation,
evaluated before execution. The operation decreases
$\Phi$, and every $\Phi_i$ with $i\le p$, by at least
its work charge.

The charge is $1$ for an \emph{opening}, \emph{commit},
or \emph{deletion}, and $\eta$ for a
\emph{decrement continuation}, \emph{starting increment},
or \emph{increment continuation}.
\end{lemma}

\begin{proof}
The definition of floored volume gives the following inequalities:
\begin{equation}
\begin{aligned}
    \operatorname{vol}(e,j)&\ge\eta,\\
    \operatorname{vol}(e,j+1)
        &\le2\operatorname{vol}(e,j),\\
    \operatorname{vol}(e,j-1)
        &\le\frac{\operatorname{vol}(e,j)+\eta}{2}.
\end{aligned}
\label{eq:fast-volume-inequalities}
\end{equation}

\paragraph{Opening.}
Consider an \emph{opening} of $(S,r)$, and put
\[
    X=S\cap A_t(r),\qquad
    V=\operatorname{vol}(X,r),\qquad
    B=c(S)2^{-r}.
\]
The opening condition gives $V\ge B$.
Every batch member satisfies
$r=\ell(e)\le b(e)\le H(S)$, so $B\ge1$.

By Lemma~\ref{lem:fast-structure}, every element of
$X$ is nonpending before the opening.
Making these elements pending decreases their total
volume energy by $8V$.
The new copy has $q_Q=h_Q=r-1$ and $R_Q=\emptyset$,
so it adds copy energy
\[
    Z_Q=3c(S)2^{-(r-1)}=6B.
\]
All other contributions remain unchanged.
The total potential therefore decreases by
\[
    8V-6B\ge2V\ge2.
\]

For $i\le r-1$, both the decrease at level $r$ and
the new copy energy at level $r-1$ belong to $\Phi_i$,
so the same calculation applies.
For $i=r$, the new copy is excluded from the tail,
while the element energy decreases by $8V$.
Thus every tail with $i\le r$ decreases by at least
the work charge $1$.

\paragraph{Decrement continuation.}
Consider a \emph{decrement continuation} moving $e$
from level $r=h_Q+1$ to $r-1=h_Q$.
The element ceases to be pending, so its volume energy
changes from $8\operatorname{vol}(e,r)$ to
$16\operatorname{vol}(e,r-1)$.
The movement also removes its $12\eta$ entry at level $r$.
Hence its contributions decrease by
\[
    8\operatorname{vol}(e,r)
    -16\operatorname{vol}(e,r-1)+12\eta
    \ge4\eta,
\]
using \eqref{eq:fast-volume-inequalities}.

The destination copy's energy is unchanged.
Removing $e$ from its source copy leaves that copy's
energy unchanged if $e$ belongs to its $U$-list, and
decreases its waiting-volume contribution if $e$
belongs to its $R$-list.
Thus the total potential decreases by at least $4\eta$.

For $i\le r-1$, both the old and new element contributions
are included, so the same lower bound applies.
For $i=r$, the element's entire contribution to the
tail disappears, giving a decrease of
\[
    8\operatorname{vol}(e,r)+12\eta\ge4\eta.
\]
Any decrease in source-copy energy only strengthens
these bounds. Every tail with $i\le r$ therefore
decreases by at least the work charge $\eta$.

\paragraph{Starting increment.}
Consider a \emph{starting increment} of $Q$.
Write $q=q_Q$ and $h=h_Q$, let $X=U_Q$ before
execution, and let $e$ be the first element moved.
Put
\[
    F=C_Q2^{-h},\qquad
    V=\operatorname{vol}(X,h),\qquad
    V'=\operatorname{vol}(X,h+1).
\]
Deficiency gives $F>64V$, while
\eqref{eq:fast-volume-inequalities} gives $V'\le2V$.
Consequently,
\[
    \frac F2>16V'.
\]

Advancing the destination decreases $C_Q2^{-h_Q}$
by $F/2$. After the first movement, the new waiting
list is $X\setminus\{e\}$, so the waiting-volume
contribution increases by $16\bigl(V'-\operatorname{vol}(e,h+1)\bigr)$.

By Lemma~\ref{lem:fast-structure}, $e$ is nonpending.
Its volume energy increases by
$16(\operatorname{vol}(e,h+1)-\operatorname{vol}(e,h))$,
and the movement adds one entry of $12\eta$.
The accounting level remains $q$.
Combining these changes, the decrease in $\Phi$ is
\begin{align*}
    \frac F2-16V'
       +16\operatorname{vol}(e,h)-12\eta
    >16\operatorname{vol}(e,h)-12\eta\ge4\eta.
\end{align*}

The changed copy energy is placed at $q$, and the
changed element contributions lie at $h$ and $h+1$.
Since $q\le h$, every tail with $i\le q$ includes
all these changes. The same decrease therefore holds
for each such tail, exceeding the work charge $\eta$.

\paragraph{Increment continuation.}
Consider an \emph{increment continuation} moving $e$
from $h_Q-1$ to $h_Q$.
The waiting-volume contribution decreases by
$16\operatorname{vol}(e,h_Q)$.
The element is nonpending by
Lemma~\ref{lem:fast-structure}, so its volume energy
increases by $16\bigl(\operatorname{vol}(e,h_Q)
       -\operatorname{vol}(e,h_Q-1)\bigr)$.
The movement also adds one entry of $12\eta$.
The resulting decrease in $\Phi$ is
\[
    16\operatorname{vol}(e,h_Q-1)-12\eta
    \ge4\eta.
\]
Since $R_Q\ne\emptyset$, Lemma~\ref{lem:fast-structure}
gives $q_Q<h_Q$, and hence $q_Q\le h_Q-1$.
Every tail with $i\le q_Q$ therefore includes the
changed copy and element contributions.
Its decrease is also at least $4\eta$, exceeding
the work charge $\eta$.

\paragraph{Commit.}
Consider a \emph{commit}, and write $q=q_Q<h_Q=h$
before execution.
The operation changes only the accounting level,
setting $q_Q\leftarrow h$.
Its decrease in total potential is
\[
    2C_Q(2^{-q}-2^{-h})
    =2C_Q2^{-h}\bigl(2^{h-q}-1\bigr)
    \ge2.
\]
The last inequality follows from $h-q\ge1$ and
$h\le H(S_Q)$.
For every $i\le q$, the copy energy belongs to
$\Phi_i$ both before and after the commit.
The same decrease therefore holds for these tails,
exceeding the work charge $1$.

\paragraph{Deletion.}
A \emph{deletion} applies only when
$U_Q=R_Q=P_Q=\emptyset$.
Since $R_Q$ is empty, the waiting-volume term is $0$. Moreover, $C_Q=2^{H(S_Q)}$ and
$q_Q\le h_Q\le H(S_Q)$ by
Lemma~\ref{lem:fast-structure}, so both
$C_Q2^{-q_Q}$ and $C_Q2^{-h_Q}$ are at least one.
Hence
\[
    Z_Q=2C_Q2^{-q_Q}+C_Q2^{-h_Q}\ge2+1=3.
\]
Deleting $Q$ therefore decreases $\Phi$ and every
tail $\Phi_i$ with $i\le q_Q$ by $Z_Q\ge3$,
exceeding the operation's work charge of $1$.
\end{proof}

\subsubsection{The cutoff certificate}
\label{sec:fast-cutoff}

Lemma~\ref{lem:fast-progress} shows that every executed
operation of priority at least $i$ decreases $\Phi_i$.
Now it remains to control the tail when the scheduler selects an operation of priority below $i$. Such a selection is possible only when no operation of priority at least $i$ exists. 

We first bound $\Phi_i$ in a state clean at $i$. We then bound the tail immediately after a selected operation of priority below $i$, even if that operation makes an operation of priority at least $i$ applicable. Thus the second bound does not require the resulting state to remain clean.

\begin{lemma}[Cutoff certificate]
\label{lem:fast-cutoff}
For every integer cutoff $i$,
\[
    \Phi_i\le486g_i(A)
\]
holds whenever the state is clean at $i$, and immediately
after any selected internal operation of priority below
$i$. In the latter case, the resulting state need not
be clean at $i$.
\end{lemma}

\begin{proof}
Fix an integer cutoff $i$. We prove the two cases
separately.

\begin{claim}
\label{clm:fast-clean}
If the state is clean at $i$, then
$\Phi_i\le464g_i(A)$.
\end{claim}

\begin{proof}[Proof of Claim~\ref{clm:fast-clean}]
First consider a retained copy $Q$ with $q_Q\ge i$.
Its pending list must be empty: otherwise a
\emph{decrement continuation} would be applicable
at priority $h_Q+1\ge i$.
Its waiting list must also be empty: otherwise an
\emph{increment continuation} would be applicable
at priority $q_Q\ge i$.
The copy is nonempty and funded, since an empty copy
would have an applicable \emph{deletion}, and a
deficient copy would have an applicable
\emph{starting increment}, both at priority $q_Q$.
Also, $q_Q=h_Q$, since otherwise a \emph{commit}
would be applicable at priority $q_Q$. Hence $Q$ is nonempty and funded.

Since $Q$ is funded:
\[
    Z_Q=3C_Q2^{-h_Q}
    \le3\cdot 64\operatorname{vol}(U_Q,h_Q)= 192\operatorname{vol}(U_Q,h_Q).
\]
We can therefore bound its copy energy using the
volumes of its assigned elements. These elements
all have actual level $h_Q=q_Q\ge i$, and no element
is assigned to two copies. Summing over the copies
counted in the tail gives
\[
    \sum_{Q:q_Q\ge i}Z_Q
    \le192\sum_{Q:q_Q\ge i}\sum_{e\in U_Q}
                    \operatorname{vol}(e,\ell(e))
    \le192\sum_{\substack{e\in A\\\ell(e)\ge i}}
                    \operatorname{vol}(e,\ell(e)).
\]

Each element above the cutoff also contributes its
own volume energy, at most
$16\operatorname{vol}(e,\ell(e))$, and its additional
entries totaling $12\eta d_i(e)$.
Combining the copy-energy bound with these element
contributions gives
\[
    \Phi_i\le\sum_{e\in A}a_i(e),
\]
where
\[
    a_i(e)=
    \begin{cases}
        (192+16)\operatorname{vol}(e,\ell(e))
             +12\eta d_i(e),
             & \ell(e)\ge i,\\
        0,   & \ell(e)<i.
    \end{cases}
\]
Thus the coefficient $208=192+16$ accounts for both
the copy energy charged to an element and its own
volume energy.

We compare these charges with an optimum augmented cover. Two bounds are needed: one for an individual element and one for an input set.

If $a_i(e)>0$, the level bound
$i\le\ell(e)\le b(e)$ implies
$e\in A_t^{\ge i}$.
Moreover,
$\operatorname{vol}(e,\ell(e))\le1$ and
$d_i(e)\le L+1$. Since $L\ge2$,
\begin{equation}
    a_i(e)
    \le208+12\eta(L+1)
    \le 208+12\cdot\frac{3}{2}\le226.
    \label{eq:fast-singleton-charge}
\end{equation}

Now fix an input set $S$.
For an element at actual level $r\ge i$,
\[
    d_i(e)\le r-i+1,
    \qquad
    \eta\le\operatorname{vol}(e,r).
\]
Cleanliness rules out an \emph{opening} at every
level $r\ge i$, so
\[
    \operatorname{vol}(S\cap A_t(r),r)
    \le c(S)2^{-r}.
\]
Therefore
\begin{align}
    \sum_{e\in S\cap A}a_i(e)
    &\le
      \sum_{r\ge i}
        \bigl(208+12(r-i+1)\bigr)
        \operatorname{vol}(S\cap A_t(r),r)
        \notag\\
    &\le
      c(S)2^{-i}
      \sum_{d\ge0}\bigl(208+12(d+1)\bigr)2^{-d}
        \notag\\
    &=464c(S)2^{-i}.
    \label{eq:fast-set-charge}
\end{align}

Choose an input-set family $\mathcal T$ attaining
$g_i(A)$, and put
\[
    B=A_t^{\ge i}\setminus
         \bigcup_{S\in\mathcal T}S.
\]
Every element with positive charge belongs to
$A_t^{\ge i}$. Such an element either belongs to
a chosen input set or lies in $B$ and is covered by
a virtual singleton. Summing over the chosen sets
may count an element more than once, which only
increases the sum of nonnegative charges. Hence
\begin{align*}
    \Phi_i
    &\le\sum_{e\in A}a_i(e)\\
    &\le
      \sum_{S\in\mathcal T}
          \sum_{e\in S\cap A}a_i(e)
      +\sum_{e\in B}a_i(e)\\
    &\le464\,2^{-i}\sum_{S\in\mathcal T}c(S)
          +226|B|\\
    &\le464g_i(A),
\end{align*}
using \eqref{eq:fast-singleton-charge} and
\eqref{eq:fast-set-charge}.
\end{proof}

\begin{claim}
\label{clm:fast-below-cutoff}
Immediately after a selected internal operation of
priority below $i$, $\Phi_i\le486g_i(A)$.
\end{claim}

\begin{proof}[Proof of Claim~\ref{clm:fast-below-cutoff}]
The preceding state was clean at $i$, so
Claim~\ref{clm:fast-clean} gives
$\Phi_i\le464g_i(A)$ before execution.
The $g_i(A)$ remains unchanged during the operation. We bound the entire tail $\Phi_i$, considering each operation type.

\paragraph{Opening, decrement continuation, or deletion.}
An \emph{opening} at priority $r<i$ changes element
coefficients only at level $r$ and creates a copy
at accounting level $r-1<i$. It leaves $\Phi_i$
unchanged.

A \emph{decrement continuation} at priority $r<i$
moves an element from $r$ to $r-1$, both below the
cutoff. Its destination has accounting level $r-1$,
and its source satisfies
$q_{\phi_t(e)}\le\ell(e)=r<i$ before execution.
Thus any change in copy energy is also below the
cutoff, and $\Phi_i$ is unchanged.

A \emph{deletion} below $i$ removes only copy energy
placed below $i$, so it also leaves $\Phi_i$ unchanged.

\paragraph{Commit.}
A \emph{commit} changes only the selected copy's
accounting level. After execution, the copy is uniform,
nonempty, and funded, with $q_Q=h_Q$, so it has no
applicable operation. All opening conditions and
all other copies' operations remain unchanged.
The resulting state is therefore still clean at $i$,
and Claim~\ref{clm:fast-clean} applies again.

\paragraph{Starting increment or increment continuation.}
Consider either operation selected at priority $q_Q<i$,
and let $e$ be the element moved from $r$ to $r+1$.
The operation leaves $q_Q$ unchanged. All changes in
$Z_Q$, including its waiting-volume contribution,
therefore remain below the cutoff and do not affect
$\Phi_i$. Every other element's contributions remain
unchanged, so only $e$ can change the tail.

If $r+1<i$, all contributions of $e$ remain below the
cutoff, and $\Phi_i$ is unchanged.
Otherwise, the movement adds one contribution of
$12\eta$ at level $r+1$.
The moved element is nonpending, and its new volume
is at most one, so its new volume energy is
\[
    16\operatorname{vol}(e,r+1)\le16.
\]
Any old volume energy included in the tail is removed.
Thus the increase in the tail's volume energy is at
most $16$, whether $e$ enters the tail or was already
included.

Before execution, the state was clean at $i$, so
Claim~\ref{clm:fast-clean} gives
$\Phi_i^{\mathrm{before}}\le464g_i(A)$.
Since $\eta\le1/2$, we obtain
\[
    \Phi_i^{\mathrm{after}}
    \le\Phi_i^{\mathrm{before}}+16+12\eta
    \le464g_i(A)+22.
\]

The moved element's new actual level is at least $i$,
so its base is also at least $i$. Any augmented cover must cover this element by a unit-cost singleton or an incident input set whose normalized cost is at least one.
Hence $g_i(A)\ge1$, and
\[
    \Phi_i^{\mathrm{after}}
    \le464g_i(A)+22
    \le486g_i(A).
\]
\end{proof}

Claims \ref{clm:fast-clean} and \ref{clm:fast-below-cutoff} close the proof of the lemma.
\end{proof}

\subsection{Proving the boundary invariant}
\label{sec:fast-boundary}

We now prove that every update boundary satisfies
$\Phi_i\le486g_i(A_t)$ for every integer $i$.
The cutoff certificate provides the link to the
scheduler: whenever this bound is violated, an
operation of priority at least $i$ must be applicable. Maximum-priority scheduling selects such an operation, and the lemma \ref{lem:fast-progress} guarantees a decrease in $\Phi_i$ of at least its work charge. We compare this decrease with the change caused by one input update to show that the budget of $513$ work points is sufficient.
\begin{proposition}[Boundary invariant]
\label{prop:fast-boundary}
At every update boundary $t$ and every integer cutoff $i$,
\begin{equation}
    0\le\Phi_i\le486g_i(A_t).
    \label{eq:fast-boundary-invariant}
\end{equation}
Consequently,
\[
    N_i\le243g_i(A_t).
\]
\end{proposition}

\begin{proof}
Fix $i$ and induct over update boundaries. Initially,
$\Phi_i=g_i(\emptyset)=0$. Suppose the invariant holds
at boundary $t-1$. Immediately after the next input
update, the induction hypothesis and
Lemmas~\ref{lem:apx-benchmark} and~\ref{lem:fast-input-change}
give
\begin{align*}
    \Phi_i
    &\le486g_i(A_{t-1})+26\\
    &\le486g_i(A_t)+512.
\end{align*}
The active set $A_t$ remains fixed during the subsequent
repair phase. Define, as in~\eqref{eq:apx-excess},
\[
    E_i=\max\{\Phi_i-486g_i(A),0\}.
\]
Thus $E_i$ is initially at most $512$, and its comparison
value $486g_i(A_t)$ does not change during internal
operations.

\emph{If $E_i>0$, every executed operation decreases it.}
The state is not clean at $i$: otherwise,
Lemma~\ref{lem:fast-cutoff} would give
$\Phi_i\le486g_i(A_t)$.
Hence an operation of priority at least $i$ is applicable,
and maximum-priority selection chooses such an operation.
If the selected operation is executed, then by
Lemma~\ref{lem:fast-progress}, it decreases $\Phi_i$
by at least its work charge $a\in\{\eta,1\}$.
Since $g_i(A_t)$ remains fixed, $E_i$ decreases by
at least $a$ unless it reaches zero.

\emph{If $E_i=0$, subsequent operations keep it zero.}
An operation of priority at least $i$ decreases $\Phi_i$.
After a selected operation of priority below $i$,
Lemma~\ref{lem:fast-cutoff} gives
\[
    \Phi_i\le486g_i(A_t).
\]
Thus every executed operation of charge $a$ satisfies
\[
    E_i^{\mathrm{after}}
    \le\max\{E_i^{\mathrm{before}}-a,0\}.
\]

Since $E_i$ is initially at most $512$, operations
with a total charge of at least $512$ suffice to
reduce $E_i$ to zero. If processing stops earlier
because no operation is applicable, the state is
clean at $i$, and the desired bound follows directly
from Lemma~\ref{lem:fast-cutoff}.

Otherwise, processing stops because the next selected
operation does not fit within the remaining budget.
Let $W$ be the total charge of the executed operations
and $a$ the charge of the next selected operation.
Since $a\le1$ and $W+a>513$, we have $W>512$.

Hence $E_i=0$ when the algorithm returns its cover.
In either case, the budget of $513$ work points suffices.

Although we fixed a cutoff $i$ in the proof, the same
sequence of operations works for all cutoffs. Whenever
$E_i>0$, an operation of priority at least $i$ must be
applicable. Maximum-priority selection therefore chooses
an operation whose priority is at least every cutoff
with $E_i>0$. Executing this operation reduces each
such $E_i$ by at least its work charge or brings it to
zero. Since already satisfied bounds remain valid,
a single budget of $513$ work points suffices to establish
$\Phi_i\le486g_i(A_t)$ for every $i$ simultaneously.
Nonnegativity follows directly from the definition of
$\Phi_i$.

Finally, \eqref{eq:fast-cost-domination} gives
\[
    2N_i\le\Phi_i\le486g_i(A_t),
\]
and therefore $N_i\le243g_i(A_t)$.
\end{proof}

\begin{corollary}
\label{cor:fast-approximation}
At every update boundary $t$ with $A_t\ne\emptyset$,
\[
    \sum_{S:\,\mu_t(S)>0}c_0(S)
    \le486(1+\ln\Delta_t)\operatorname{OPT}_0(A_t),
\]
where
$\Delta_t=\max_{S\in\mathcal F}|S\cap A_t|$.
If $A_t=\emptyset$, no copy remains retained,
and the maintained cover is empty.
\end{corollary}

\begin{proof}
Proposition~\ref{prop:fast-boundary} establishes
\eqref{eq:fast-cost-target} with $K=243$.
The reduction in Proposition~\ref{prop:fast-reduction}
and cost rounding therefore give
\begin{align*}
    \sum_{S:\,\mu_t(S)>0}c_0(S)
    &\le243(1+\ln\Delta_t)\operatorname{OPT}(A_t)\\
    &\le486(1+\ln\Delta_t)\operatorname{OPT}_0(A_t).
\end{align*}

If $A_t=\emptyset$, every $g_i(A_t)$ is zero,
so the boundary invariant forces every $\Phi_i$
to be zero.
Thus no retained copy remains, when $A_t=\emptyset$.
\end{proof}

\section{Implementation and worst-case update time}
\label{sec:implementation}
\label{sec:fast-implementation}

We implement the faster algorithm using the assignment lists, density
lists, and incidence pointers of GKKP~\cite[Appendix~A.4 of the full
version]{GKKP17}, as recalled in Section~\ref{sec:slow-implementation}.
Our implementation must also record a batch without scanning its
elements, maintain accurate volume counters while element movements
are unfinished, and efficiently select an applicable operation of
maximum priority. We first describe the stored records and lists,
then explain how the algorithm uses them and prove the update-time bound.

We first consider a supplied upper bound $N\ge 2$ on the number of active
elements. Section \ref{sec:implementation-unknown-capacity} removes the need to know $N$ or the set system
in advance: each arriving element reveals its incident sets through
stable handles, and the algorithm maintains its capacity estimate
online. 

We set $L=\lceil\log_2(2N)\rceil$ and $\eta=1/L$ and keep both
parameters fixed throughout the execution of the instance. We use a
word-RAM with constant-time arithmetic, integer division, comparisons,
bit operations, and table access. A word holds an input address, a
signed cost exponent, or any of the $O(\log N)$-bit integers used
below. The fixed-capacity implementation allocates records from
preallocated pools.

\subsection{Element, copy, and density records}
\label{sec:implementation-records}
\label{sec:fast-implementation-records}

We store an element's current assignment separately from
its memberships in input sets. This allows a movement to
update both its assigned copy and the density information
of every input set containing it.

\paragraph{Nodes and list headers.}
Each element has two kinds of list nodes. Its
\emph{assignment node} records its assignment to a copy.
For every input set $S$ containing $e$, a separate
\emph{incidence node} for $(e,S)$ records its position
in the density lists of $S$. Preprocessing allocates
one assignment node per input element and one incidence
node per input incidence. These nodes remain available
when the element is inactive and are reused on reinsertion.

All lists are doubly linked. Each node stores a reference
to its element and pointers to its previous node, next
node, and current list header. Each header stores pointers
to the first and last nodes, its role as an assignment,
ordinary density, or pending list, and the identifying
information specified below. Removing a known node or
appending a node to a list takes constant time.

\paragraph{Element records and incidence access.}
For each input element $e$, store its fixed base $b(e)$,
its active status, its actual level when active, and
the pointer $\mathsf{coverNode}(e)$ to its assignment node.
Also store the full incidence list $\mathsf{levelSet}(e)$
in a fixed order. Each entry identifies an input set $S$
containing $e$ and points to the reusable incidence node
for $(e,S)$.

There are at most $f$ entries in $\mathsf{levelSet}(e)$.
Traversing this list accesses all incidences of $e$,
including those whose nodes are currently unlinked.
The element record and its incidence list remain stored
while $e$ is inactive.

\paragraph{Copy records and assignment lists.}
Each retained copy $Q$ stores a pointer to its underlying
input set $S_Q$, its accounting level $q_Q$, its destination
level $h_Q$, and pointers to its assignment-list headers.
The two assignment lists are
\[
\begin{array}{ll}
    U_Q: & \text{assigned elements at actual level }h_Q,\\
    R_Q: & \text{assigned elements at actual level }h_Q-1.
\end{array}
\]
Their headers identify $Q$ and whether they represent
$U_Q$ or $R_Q$. Thus $\mathsf{coverNode}(e)$ identifies
both the assignment node and, through its header,
the element's assigned copy. We have $\operatorname{cov}_t(Q)=U_Q\mathbin{\dot\cup}R_Q$.

The copy also stores a pointer to its pending-list header,
when one exists, and the assigned-volume counter
\[
    M_Q=\sum_{e\in\operatorname{cov}_t(Q)}
              \operatorname{vol}(e,\ell(e)).
\]
This counter evaluates every assigned element at its
actual level. Funding is tested only when $Q$ is uniform
and nonempty. In that case, $P_Q=R_Q=\emptyset$ and
all assigned elements belong to $U_Q$ at level $h_Q$, so
$M_Q=\operatorname{vol}(U_Q,h_Q)$. The deficiency test therefore requires no scan of the assigned elements.

\paragraph{Density records.}
For each input set $S$, store its rounded-cost exponent
$H(S)$, its reference count $\mu_t(S)$, and an array
of density records. By Lemma~\ref{lem:fast-structure},
an \emph{opening} for $S$ can be applicable only at
a level in
\[
    I_S=\{H(S)-L+1,\ldots,H(S)\}.
\]
The array has one record for each of these $L$ levels,
in increasing order. With array indices starting at zero,
the record for level $r$ occupies position
$r-(H(S)-L+1)$. It can therefore be accessed in constant time.

The \emph{ordinary density list} for $(S,r)$ contains
the incidence nodes $(e,S)$ at level $r$ that are not
currently held in a pending list. Its header identifies
the pair $(S,r)$. The array record for $(S,r)$ stores
a pointer to this header and the total-volume counter
$V_S(r)=\operatorname{vol}(S\cap A_t(r),r)$.

At states between operations, the incidence node for
$(e,S)$ is linked if and only if $e$ is active and
$\ell(e)\in I_S$. When linked, it points to the header
of the ordinary or pending list containing it.
Otherwise, its header pointer is null. Its entry
in $\mathsf{levelSet}(e)$ remains available in either case.

\paragraph{Pending lists.}
A pending list $P_Q$ contains the incidence nodes
$(e,S_Q)$ of the elements awaiting reassignment to $Q$.
Its header identifies the receiving copy $Q$ and
the source pair $(S_Q,h_Q+1)$.
The copy record for $Q$ points to this pending header,
whereas the source set--level record points to its
ordinary-list header. The \emph{opening} procedure
below explains how these two lists are established.

Pending membership does not change the assignment node.
For example, if $e\in P_Q$ is assigned to $Q'$, its
assignment node remains in $U_{Q'}$ or $R_{Q'}$, while
its incidence node for $(e,S_Q)$ belongs to $P_Q$.
Its incidence nodes for other input sets may still
belong to ordinary density lists. Pending membership
is identified through the pending-list header; no
additional node or separate pending flag is required.

For each stored pair $(S,r)$, the incidence nodes
of active elements of $S$ at level $r$ are partitioned
between its ordinary list and pending lists with
source pair $(S,r)$. The counter $V_S(r)$ counts all
these elements. It is stored in the array record,
independently of either kind of list header.
Consequently, the ordinary list may be empty while
$V_S(r)>0$. Every opening test uses $V_S(r)$.

\paragraph{Exact volume counters.}
We represent the volume counters exactly using
scaled integers. Set $D=L2^L$.
Lemma~\ref{lem:fast-structure} gives
\[
    -L\le\ell(e)-b(e)\le0
\]
for every active element. For each possible difference
$d\in\{-L,\ldots,0\}$, precompute
\[
    a_d=D\operatorname{vol}(e,b(e)+d)
       =\max\{L2^{L+d},2^L\}.
\]
These values depend only on $d$, not on $e$.
The scaled actual volume of $e$ is therefore obtained
by looking up $a_{\ell(e)-b(e)}$.

Store the integer counters
\[
    \widehat V_S(r)=DV_S(r),
    \qquad
    \widehat M_Q=DM_Q,
\]
and precompute the thresholds $D2^j$ for
$0\le j\le L$. The opening and deficiency tests become
\[
    \widehat V_S(r)\ge D2^{H(S)-r},
    \qquad
    64\widehat M_Q<D2^{H(S_Q)-h_Q},
\]
respectively. The second test is applied only
to uniform, nonempty copies.

The exponent differences in these tests lie in $[0,L]$.
Each scaled element volume is at most $D$, each volume
counter is at most $ND$, and each threshold is at most
$D2^L$. Since $2^L<4N$, all counters and test operands
have $O(\log N)$ bits. Counter updates and readiness
tests thus take constant time in the stated word-RAM
model. They use stored cost exponents and their
differences, without constructing $2^{H(S)}$.

In the operation descriptions below, we use the
unscaled notation $V_S(r)$ and $M_Q$; the implementation
performs the corresponding updates on their stored
integer representations.

\subsection{Records for the maximum-priority scheduler}
\label{sec:implementation-scheduler-records}

\paragraph{Operation records and queues.}
Keep one reusable \emph{operation record} for each stored
pair $(S,r)$ and each retained copy $Q$. The record for
a pair represents an opening. The record for a copy
represents its currently applicable decrement continuation,
starting increment, increment continuation, commit, or
deletion.

Each operation record stores a pointer to its queue entry,
or a null pointer when it has no entry. A queue entry
identifies its operation record and stores previous and
next pointers and a pointer to its queue header.
The header identifies the queue's priority and category.
These pointers allow an entry to be removed without
searching its queue.

After all affected records have been reevaluated and the
resulting queue edits applied, a record has a queue entry
if and only if its associated pair or copy supplies an
applicable operation. That entry belongs
to the queue for the operation's current priority and
category. Each record has at most one entry.
Queue entries represent operations, whereas assignment
and incidence nodes represent elements.

At each represented priority, maintain three doubly linked
FIFO queues, in the prescribed category order:
\[
    \text{decrement continuation}
    \;\succ\;
    \text{opening}
    \;\succ\;
    \text{copy operation}.
\]
The last category contains starting increments, increment
continuations, commits, and deletions.

\paragraph{Priority blocks.}
Lemma~\ref{lem:implementation-locality} shows that an
internal operation selected at priority $p$ changes
queues only at priorities in $[p-L,p+L]$.
We group consecutive priorities into blocks of $L+1$
values so that these changes affect at most three
neighboring blocks. This locality will allow us to
maintain the occupied blocks without a tree search
after every internal operation.

Set $w=L+1$ and define
\[
    B_j=\{jw,jw+1,\ldots,jw+L\}.
\]
Priority $p$ has block index $j=\lfloor p/w\rfloor$
and offset $p-jw\in\{0,\ldots,L\}$. Division uses
the floor also for negative priorities.

This partition is conceptual: we do not allocate
records for all integer blocks. Between operations,
block records are retained only for occupied blocks,
as defined below. Processing an input update or
internal operation may temporarily require constantly
many additional block records.

A block record stores its index and $L+1$ slots.
Each slot holds the three queue headers for one
priority. The record also stores two bit masks:
\begin{itemize}
    \item an \emph{occupancy mask}, whose bit $d$ is set
    exactly when at least one queue at offset $d$
    is nonempty;
    \item an \emph{initialization mask}, whose bit $d$
    indicates whether the three queue headers at
    offset $d$ have been initialized.
\end{itemize}
An uninitialized slot represents three empty queues.
On first access to a slot, initialize its three headers
and set its initialization bit.

Initializing a new or reused block resets its two masks
and a constant number of identifying fields.
It does not clear all $L+1$ queue slots.
A precomputed table of $2^{L+1}<8N$ entries returns
the largest marked offset of any nonzero occupancy
mask in constant time.

\paragraph{Occupied blocks.}
A block is \emph{occupied} when its occupancy mask is
nonzero. Maintain the occupied blocks in an ordered
doubly linked list, with a pointer to the largest block.
Also store their indices in Fleischer's ordered-set
data structure, with direct pointers between each
tree entry and its block record. We use the following
guarantee.

\begin{lemma}[Fleischer~\cite{Fleischer1993}]
\label{lem:implementation-ordered-set}
An ordered set of $M$ keys can be maintained in linear
space with membership and predecessor queries taking
$O(\log(M+2))$ worst-case time. Insertion takes $O(1)$
worst-case time when a pointer to its predecessor or
successor is supplied; deletion takes $O(1)$ worst-case
time when a pointer to the key is supplied.
\end{lemma}

The three structures serve distinct purposes.
The largest-block pointer and occupancy masks locate
the maximum applicable priority. The ordered list
provides pointers to neighboring occupied blocks.
The search tree locates a block or its neighbors when
their positions are not already known.

The scheduling procedure below uses the locality
of queue changes to supply the neighboring pointers
required by Fleischer's insertion guarantee.
Tree searches are needed after input updates,
but not after internal operations.

\paragraph{Reusable storage.}
Preprocessing allocates pools of copy records,
list headers, and block records. Each pool maintains
its unused records on a free list. Obtaining a record
removes the head of this list; returning a record
inserts it at the head. Both operations take constant
time. The final space bound justifies the pool sizes.

\subsection{Recording and executing unfinished movements}
\label{sec:implementation-movements}
\label{sec:fast-implementation-operations}

The procedures below update the element, copy, and density
records, reevaluate the affected operations, and determine
the required queue edits. The next subsection explains
how these edits are applied to the scheduler and bounds
their cost. All record updates and scheduler maintenance
finish before the next operation is selected.

Each operation record additionally stores an initially
clear Boolean mark. The temporary affected-record list
and queue-edit requests use reusable preallocated arrays
of $O(f+1)$ capacity. At the start of each input update
or internal operation, reset their lengths to zero
without clearing the arrays.
To record an affected pair or copy, append its operation
record only if its mark is clear, and then set the mark.
Thus each record appears at most once. Incidences are
visited in their fixed stored order; a source copy is
recorded before its receiving copy. The marks are cleared
after reevaluation.

\paragraph{Opening.}
Suppose an \emph{opening} at $(S,r)$ is selected.
By Lemma~\ref{lem:fast-structure}, no batch member is
already pending. Hence the ordinary density list for
$(S,r)$ contains exactly $S\cap A_t(r)$.

Let $\mathsf{hdr}$ be its current header. Install a fresh
copy $Q$ with $q_Q=h_Q=r-1$, empty assignment lists
$U_Q,R_Q$, and $M_Q=0$. Set $Q$'s pending-list pointer
to $\mathsf{hdr}$. Change the header's role to a pending
list and store the receiving copy $Q$ and source pair
$(S,r)$ in it. Finally, give the array record for
$(S,r)$ a new empty ordinary-list header.

The existing list now represents $P_Q$, with all its
nodes and links unchanged. Since every node already
points to $\mathsf{hdr}$, its pending membership is
identified through that header without visiting the node.
Later elements reaching level $r$ enter the replacement
ordinary list. The counter $V_S(r)$ remains in the array
record and is unchanged, because opening changes no
actual level.

The previous owners' assignment lists, levels, and
assigned-volume counters are unchanged, so their
operation records require no reevaluation.
The opening record remains applicable because its
volume counter is unchanged. The new decrement
continuation takes precedence over that opening and
over competing operations that would move a pending
element, by Lemma~\ref{lem:fast-structure}.
Record the new copy for reevaluation. No batch scan
is performed.

\paragraph{Starting increment.}
For a selected \emph{starting increment}, $Q$ is
uniform, nonempty, and deficient. Increase $h_Q$ by one.
Change the old $U_Q$ header to identify $R_Q$, and
reuse the old empty $R_Q$ header as the new $U_Q$
header. These changes leave the assignment nodes
in place and do not change any actual level or $M_Q$.

Move the head element of the new $R_Q$ using the
individual-movement procedure below. The header
changes and this first movement together constitute
the starting increment. The accounting level $q_Q$
remains unchanged.

\paragraph{Removing an incidence node.}
Individual movements and input departures use the
following removal procedure. Suppose the incidence
node for $(e,S)$ is linked at level $r$.

Before unlinking it, inspect its header. If the header
represents a pending list, save its receiving copy
and source pair. Then remove the node, clear its
list-linkage and header pointers, subtract
$\operatorname{vol}(e,r)$ from $V_S(r)$, and record
the pair $(S,r)$ for reevaluation.

If the removed node belonged to a pending list,
also record its receiving copy. If that list becomes
empty, clear the receiving copy's pending-list pointer.
Keep the empty pending header until the remaining
updates have finished using its saved information,
and reclaim it only after all references to it have
been cleared or reassigned. An empty ordinary-list
header remains attached to its array record.

\paragraph{Individual movements.}
A \emph{decrement continuation} into $Q$ selects the
head element $e$ of $P_Q$ and uses
\[
    (r,r')=(h_Q+1,h_Q).
\]
An \emph{increment continuation}, or the first movement
of a starting increment, selects the head element
$e$ of $R_Q$ and uses
\[
    (r,r')=(h_Q-1,h_Q).
\]
For a starting increment, these values use the already
advanced destination $h_Q$.

Save the old owner $Q'=\phi_t(e)$ before changing any
list. Record $Q'$ and, if distinct, the receiving copy
$Q$ for reevaluation. Traverse the full incidence list
$\mathsf{levelSet}(e)$, including entries whose nodes
are currently unlinked. For every input set $S$
containing $e$:
\begin{enumerate}
    \item If $r\in I_S$, remove the incidence node using
    the removal procedure above.
    \item If $r'\in I_S$, append that node to the ordinary
    list for $(S,r')$, add $\operatorname{vol}(e,r')$
    to $V_S(r')$, and record $(S,r')$ for reevaluation.
\end{enumerate}
Both steps are performed when both levels belong to
$I_S$; neither is performed when both lie outside it.
Each required array record is accessed directly.

For an upward movement, move the assignment node from
$R_Q$ to $U_Q$ and update
\[
    M_Q\leftarrow
    M_Q-\operatorname{vol}(e,r)+\operatorname{vol}(e,r').
\]
The assigned copy remains $Q$.

For a decrement continuation, move the assignment node
from $U_{Q'}$ or $R_{Q'}$ to $U_Q$, set
$\phi_t(e)\leftarrow Q$, and update
\[
\begin{aligned}
    M_{Q'}&\leftarrow M_{Q'}-\operatorname{vol}(e,r),\\
    M_Q&\leftarrow M_Q+\operatorname{vol}(e,r').
\end{aligned}
\]
Finally, set $\ell(e)\leftarrow r'$.

Removing $e$ from $P_Q$ is precisely the removal of
its incidence node for $(e,S_Q)$ during the traversal.
There is no second removal from the pending list.
No copy is deleted by an individual movement.

\paragraph{Input arrivals and departures.}
On arrival, first install a fresh copy $Q$ of $S_e$
with $q_Q=h_Q=b(e)-1$ and empty lists.
Then activate $e$, assign it to $Q$, and initialize
\[
    \ell(e)=b(e)-1,\qquad
    U_Q=\{e\},\qquad R_Q=P_Q=\emptyset,
\]
with $M_Q=\operatorname{vol}(e,b(e)-1)$.
Record the new copy for reevaluation. Traverse
$\mathsf{levelSet}(e)$, appending each incidence node
to its ordinary density list and updating its volume
counter whenever the initial level belongs to $I_S$.
Record every changed set--level pair.

On departure, save the assigned copy $Q$ and actual
level $r=\ell(e)$, and record $Q$ for reevaluation.
Remove the assignment node, clear its list pointers,
and subtract $\operatorname{vol}(e,r)$ from $M_Q$.
Traverse $\mathsf{levelSet}(e)$ and remove each linked
incidence node using the shared removal procedure.
That procedure also records the pending receiving
copy, if one exists.
Lemma~\ref{lem:fast-structure} guarantees that there
is at most one such copy.

Mark $e$ inactive after its assignment and incidence
nodes have been unlinked. Retain its permanent element
record, reusable nodes, and incidence-list entries.
No copy is deleted during an input departure.

\paragraph{Commit, deletion, and cover membership.}
A selected \emph{commit} sets $q_Q\leftarrow h_Q$
and records $Q$ for reevaluation. Its existing queue
entry retains its old queue location until the required
queue edit is applied.

A selected \emph{deletion} removes a copy with
$U_Q=R_Q=P_Q=\emptyset$ from the retained collection.
Request removal of its existing queue entry.
Keep the copy and operation records available until
that request and all temporary references have been
processed; only then return their storage to its pool.

Installing a copy increments $\mu_t(S_Q)$, and deleting
one decrements it. Report a physical-cover insertion
on a $0\to1$ transition and a deletion on a $1\to0$
transition, including repeated changes to the same
set within one input update. A copy is installed
before receiving an assignment.

All headers and records are returned to their pools
only after their references have been cleared or
reassigned. The implementation does not maintain
the augmented covering optima $g_i$ or the potentials
used in the analysis.

\paragraph{Reevaluating affected operations.}
After completing the local state changes, process
the temporary affected-record list in its recorded
order. For a set--level pair, test the opening
condition using $V_S(r)$. For a retained copy $Q$,
determine its applicable operation by the following
ordered rules:
\begin{enumerate}
    \item If $P_Q\ne\emptyset$, use its decrement
    continuation.
    \item Otherwise, if $U_Q=R_Q=\emptyset$, use
    its deletion.
    \item Otherwise, if $R_Q\ne\emptyset$, use
    its increment continuation.
    \item Otherwise, $Q$ is uniform and nonempty.
    Use a starting increment if it is deficient.
    If it is funded, use a commit when $q_Q<h_Q$,
    and no operation when $q_Q=h_Q$.
\end{enumerate}
No scan of $\operatorname{cov}_t(Q)$ is performed
to check whether an assigned element is pending for
another copy. Lemma~\ref{lem:fast-structure} guarantees
that a selected copy operation has no such element.

Compare the resulting operation's priority and
category with those identified by the record's
existing queue entry, if present.
\begin{itemize}
    \item If the record remains applicable at the
    same priority and in the same category, retain
    its entry in its current FIFO position, even
    if its applicable copy operation changes.
    \item Otherwise, request removal of the old
    entry, if present, and insertion at the tail
    of the appropriate queue if an operation is
    now applicable.
\end{itemize}
Each affected record generates at most two queue
edits. Obtain an old entry's priority and category
from its queue header, rather than from updated
copy levels; in particular, a commit's entry is
removed from its old-priority queue.

Apply the requested edits in affected-record order,
using the scheduling procedure in the next subsection.
Removal clears the record's queue-entry pointer,
and insertion sets it to the new entry.
Selection alone does not remove an entry.
The recorded order determines simultaneous FIFO
appends, without sorting or timestamps.
Clear the affected records' marks after reevaluation.
Unaffected records require no reevaluation.

\begin{lemma}[Local update cost]
\label{lem:implementation-local}
An input arrival or departure, a \emph{decrement
continuation}, a \emph{starting increment}, or an
\emph{increment continuation} takes $O(f)$ local time,
affects $O(f)$ operation records, and generates
$O(f)$ queue edits.
An \emph{opening}, \emph{commit}, or \emph{deletion}
takes $O(1)$ local time, affects $O(1)$ records,
and generates $O(1)$ queue edits.
These bounds include collecting and reevaluating
affected records but exclude applying queue edits
and maintaining the scheduling data structure.
\end{lemma}

\begin{proof}
Each incidence traversal visits at most $f$ sets
and performs constant work per incidence.
Assignment and assigned-volume updates involve
at most two copies. Header changes, copy creation
or removal, and reference-count updates require
constant work.

Each affected operation record is collected and
reevaluated once, using only stored list headers,
levels, and counters, and generates at most two
queue edits. The stated bounds follow.
\end{proof}

\subsection{Maintaining the maximum-priority scheduler}
\label{sec:implementation-scheduler}
\label{sec:fast-implementation-scheduling}

\paragraph{Selecting the next operation.}
For implementation, multiply all normalized charges and
the budget by $L$. A decrement continuation, starting
increment, or increment continuation costs one integer
point. An opening, commit, or deletion costs $L$ points.
The budget is therefore $513L$ points per input update.

If no occupied block exists, no operation is applicable
and processing stops. Otherwise, follow the largest-block
pointer and use its occupancy mask to find the largest
occupied offset. At that priority, choose the first
nonempty queue in category order and select its head.
Selection and the budget comparison take constant time.

Compare the selected operation's charge with the
remaining budget. If it does not fit, stop without
substituting another operation. Otherwise, execute it,
complete its local updates and scheduler maintenance,
and deduct its charge before selecting again.

We now explain the scheduler maintenance required after
an input update or internal operation. A \emph{queue edit}
inserts or removes one operation record's entry.
Changing priority or category requires one removal
and one insertion; both the old and new priorities
count as affected.

\begin{lemma}[Locality of queue edits]
\label{lem:implementation-locality}
Let $p$ be the priority at which an internal operation
is selected. Its queue edits occur only at priorities in
\begin{equation}
    [p-L,p+L].
    \label{eq:fast-scheduling-locality}
\end{equation}
An input update involving an element at level $r$
causes queue edits only in $[r-L,r]$. For an arrival,
take $r=b(e)-1$; for a departure, take its actual
level before departure.
\end{lemma}

\begin{proof}
If an element assigned to $Q$ is at level $r$,
Lemma~\ref{lem:fast-structure} gives
\[
    q_Q\le r\le H(S_Q)\le q_Q+L,
\]
and hence $q_Q\in[r-L,r]$.

A decrement continuation at priority $p$ moves an
element from $p$ to $p-1$. Opening conditions change
only at these two levels. Its source copy has no
pending batch, by Lemma~\ref{lem:fast-structure}.
The source's operation, if any, has priority in
$[p-L,p]$. The receiving copy either keeps its
continuation at $p$ or its pending list becomes
empty; any resulting copy operation then has
priority $p-1$.

A starting increment or increment continuation has
priority $p=q_Q$. Its moved element is not pending,
and its old and new actual levels lie in
\[
    [q_Q,H(S_Q)]\subseteq[p,p+L].
\]
Only opening conditions at these levels and the
selected copy's operation at $p$ can change.

An opening at $p$ introduces a decrement continuation
at $p$ and changes no previous owner's lists or levels.
A commit or deletion removes its copy's entry at $p$.
After a commit, the copy is uniform, nonempty, and
funded with $q_Q=h_Q$, so it has no applicable
operation. All other records are unchanged.

An arrival changes opening conditions only at
$r=b(e)-1$; its fresh copy is funded and has no
applicable operation. A departure changes opening
conditions at $r$ and may change its owner's
operation at $q_Q\in[r-L,r]$. If the owner has a
pending batch, its continuation remains unchanged
instead. The departing element's pending receiving
copy, if any, keeps its continuation at $r$ or its
pending list becomes empty; any resulting copy
operation then has priority $r-1$.
Thus all input-update edits lie in $[r-L,r]$.
\end{proof}

\paragraph{Locating the affected blocks.}
Before applying queue edits, locate the affected block
records and their neighboring occupied blocks. Keep
these pointers until all queue, tree, and block-list
updates have finished.

For an internal operation, let $B_k$ contain its
selected priority. Maximum-priority selection makes
$B_k$ the largest occupied block. By
Lemma~\ref{lem:implementation-locality}, only
$B_{k-1},B_k,B_{k+1}$ can be affected.

Inspect the predecessor of $B_k$ in the block list.
If it exists and its index is $k-1$, it is the record
for $B_{k-1}$. Otherwise, $B_{k-1}$ is absent and
can be inserted immediately before $B_k$, using
$B_k$ as its successor. Block $B_{k+1}$ is absent
because $B_k$ is the largest occupied block; its
insertion position is immediately after $B_k$.
These neighboring record pointers supply the
positions required by
Lemma~\ref{lem:implementation-ordered-set}.
No tree search is needed.

For an input update, the interval $[r-L,r]$ meets
at most two consecutive blocks. A constant number
of membership and predecessor queries locates their
records, when present, and their neighboring
occupied blocks. With $O(N)$ occupied blocks,
these searches take $O(\log N)$ time in total.

Keep one temporary pointer for each affected block
index, initially null if that block is absent.
When a queue insertion first requires an absent
block, obtain a record from the pool, initialize
its index and masks, and store its pointer.
All subsequent edits to that block use this
pointer directly.

\paragraph{Applying queue edits.}
Record which affected blocks were occupied before
the edits. Apply the requested queue edits in the
order determined by the preceding subsection.
Each edit accesses its block and priority slot
directly. Initialize the slot's three queue headers
on first access, if necessary.

After an insertion or removal, inspect the three
queue headers at that priority and update its
occupancy bit. No other slot is scanned.
Throughout this stage, the masks reflect the
updated queues, but the tree and ordered block
list retain their previous entries. In particular,
a previously occupied block is retained even if
its mask becomes zero, because its record may
still supply an insertion position.

\paragraph{Updating the occupied-block index.}
After all queue edits have been applied, insert
newly occupied blocks into the tree and block
list in increasing index order. Only then remove
previously occupied blocks whose masks are now zero.

This order preserves the old neighboring records
until they are no longer needed as insertion
positions. Update neighboring pointers after
every insertion. If two new blocks enter the
same old gap, the first inserted block supplies
the position for the second. If the tree and
block list were empty, initialize the first
inserted block as their sole entry; subsequent
insertions use the resulting neighboring pointers.

Each insertion therefore has a supplied predecessor
or successor pointer, and each deletion has a
pointer to its existing tree entry.
Lemma~\ref{lem:implementation-ordered-set} gives
constant worst-case time for each update.

Maintain the largest-block pointer during these
list updates, setting it to null if the list
becomes empty. Return unoccupied block records
to their pool only after all queue, tree, list,
and temporary references have been removed.
The queues, masks, tree, and block list agree
before the next operation is selected.

\begin{lemma}[Scheduler cost]
\label{lem:implementation-scheduler}
\label{lem:fast-scheduler}
Suppose there are $O(N)$ occupied blocks.
Processing the queue edits caused by one input
update followed by $k$ internal operations takes
$O(z+k+\log N)$ worst-case time, where $z$ is the total number of queue edits. This includes maximum-priority
selection.
\end{lemma}

\begin{proof}
Locating the at most two blocks affected by the
input update costs $O(\log N)$.
Each internal operation locates its at most
three affected blocks from the largest-block
pointer and its predecessor in constant time.
Only constantly many temporary block records
are needed per input update or operation.

Once these records are available, each queue
edit, slot initialization, and occupancy-bit
update takes constant time. Only constantly
many blocks can change occupancy per input
update or operation. Each resulting tree
insertion or deletion has a known position
and takes constant worst-case time by
Lemma~\ref{lem:implementation-ordered-set}.
The block-list and largest-pointer updates
also take constant time per affected block.

Finally, there are at most $k+1$ selections,
including the final selection or emptiness
check, each taking constant time.
Summing these costs gives
$O(z+k+\log N)$.
\end{proof}

\begin{theorem}[Implementation bounds]
\label{thm:implementation}
\label{thm:fast-update-time}
In the stated word-RAM model, each input update takes
$O(f\log N)$ worst-case time. Writing
$I=\sum_{S\in\mathcal F}|S|$, the implementation uses
\[
    O\bigl(I+(|\mathcal F|+N)\log N\bigr)
\]
words, in addition to the original cost encodings.
Preprocessing takes polynomial time in $N$ and
the encoded size of the fixed set system.
\end{theorem}

\begin{proof}

At the preceding update boundary, choose a cutoff
below all potential contributions.
Proposition~\ref{prop:fast-boundary} and
$g_i(A_{t-1})\le n_{t-1}$ give
\[
    \Phi\le486n_{t-1}.
\]
The input update increases $\Phi$ by at most $26$,
by Lemma~\ref{lem:fast-input-change}, and every
subsequent internal operation decreases it, by
Lemma~\ref{lem:fast-progress}.
Since each retained copy contributes $Z_Q\ge3$,
at most
\[
    \frac{486n_{t-1}+26}{3}=O(N)
\]
copies coexist at any completed-operation state.
Creating a copy requires at most one additional
temporary record.

An applicable opening at priority $r$ has an active
element at actual level $r$. The opening queues
therefore occupy at most $n_t$ distinct priorities.
Each retained copy contributes at most one further
queue entry. Consequently, there are $O(N)$ occupied
blocks. Applying the edits of one input update or
internal operation requires only constantly many
additional block records temporarily.

\paragraph{Worst-case update time.}
Let $k$ be the number of scheduled operations
executed after an input update. The integer budget
is $513L$, and every operation costs at least one
point, so $k\le513L$.

By Lemma~\ref{lem:implementation-local}, the input
update and these operations perform
$O(f(k+1))$ local work and generate
$z=O(f(k+1))$ queue edits.
Lemma~\ref{lem:implementation-scheduler} then gives
\[
\begin{aligned}
    T_{\mathrm{update}}
      &=O(f(k+1))+O(z+k+\log N)\\
      &=O(f(k+1)+k+\log N)\\
      &=O(fL)
       =O(f\log N).
\end{aligned}
\]
This includes all record updates, applicability
tests, scheduler maintenance, and reported cover
changes. All these steps finish before the cover
is returned, establishing the worst-case bound.

Among scheduled operations, only openings and
deletions change physical-cover membership.
Each costs $L$ integer points, so at most $513$
such operations execute per input update.
Including the fresh-copy installation on arrival,
the implementation also preserves constant
worst-case recourse.

Every element appears in at least
one incidence. Hence the element records and
assignment nodes, together with the full incidence
lists and incidence nodes, use $O(I)$ words.
The density arrays contain $L$ records per input
set. Their records, ordinary-list headers, and
operation records use $O(|\mathcal F|L)$ words.

Each retained copy requires constantly many private
headers and one operation record. Headers can
exchange ordinary and pending roles, so one ordinary
header per stored pair and $O(N)$ additional headers
suffice. The copy records and their private storage
therefore use $O(N)$ words.

The occupied-block list and search tree use $O(N)$
records. Each block record reserves $O(L)$ words
for its queue slots, giving $O(NL)$ words in total.
The mask lookup table uses $O(N)$ words, and the
precomputed scaled volumes and thresholds use
$O(L)$ words. The temporary affected-record list,
queue-edit requests, and saved block positions
use $O(f+1)$ words.

Together, these bounds give
\[
    O\bigl(I+|\mathcal F|L+NL\bigr)
    =O\bigl(I+(|\mathcal F|+N)\log N\bigr)
\]
words and justify the sizes of the preallocated
record and header pools.
All arrays, tables, and pools can be initialized
in polynomial time in $N$ and the encoded input
size, including the preprocessing of cost exponents
and fixed incidence information.
\end{proof}

\subsection{Removing advance knowledge of \texorpdfstring{$N$}{N}}
\label{sec:implementation-unknown-capacity}

Until now, we have assumed that an upper bound on the number
of active elements is known at initialization. We now remove
this assumption by maintaining at most two instances of the
fast algorithm and gradually transferring elements from one
instance to the other whenever the current capacity becomes
too large or too small.

For this subsection, let $N$ be the number of elements in
the fixed input set system, taking $N=2$ if there are fewer
than two elements. We use $N$ only in the analysis; the
algorithm does not need to know its value.

We use $M$ to denote the capacity of an individual instance
of the algorithm from Section~\ref{sec:fast-algorithm}.
For an instance of capacity $M$, we set
\[
    L_M=\lceil\log_2(2M)\rceil,
    \qquad
    \eta_M=\frac{1}{L_M}.
\]
These parameters remain fixed throughout the execution of
that instance and $n_t=|A_t|$, with $A_0=\emptyset$.

\begin{theorem}
Each arriving element reveals its incident
input sets through stable handles. Then there is a deterministic algorithm that processes update $t$ in $O(f\log(n_t+2))$ worst-case time with $O(1)$ worst-case
recourse, without requiring an upper bound on the number of active elements in advance.

For every nonempty $A_t$, the maintained cover
$\mathcal C_t$ satisfies
\[
    \sum_{S\in\mathcal C_t}c_0(S)
    \le 972(1+\ln\Delta_t)\,\mathrm{OPT}_0(A_t),
    \qquad
    \Delta_t=\max_{S\in\mathcal F}|S\cap A_t|.
\]
If $A_t=\emptyset$, the maintained cover is empty.
\end{theorem}

\begin{proof}
We use the approximation ratio of
Corollary~\ref{cor:fast-approximation} and the implementation
described in the preceding subsections. We first explain
how to change the capacity while preserving approximation
and constant recourse. We then show how to implement these
changes within the desired worst-case update time.

\paragraph{Running two independent instances.}
An instance is one execution of the fast algorithm, with
its own active subset, assignments, set copies, volume
counters, and scheduler. The instances use the same input
sets and costs but maintain separate records for their
changing states.

Whenever we supply an insertion or deletion to an instance,
it processes that update using its usual repair budget
and returns its cover before receiving another update.
As in the original algorithm, some internal operations
may remain unfinished.

We maintain at most two instances at any time. Each active
element stores a pointer to the instance responsible for
covering it. We also maintain a doubly linked list of the
active elements in each instance, allowing us to select
an element from either instance in constant time.

\paragraph{When to increase or decrease the capacity.}
Initially, we maintain one empty instance of capacity
$M=8$. Whenever only one instance is running, all input
arrivals and departures are processed by that instance.

After processing an input update in this instance, we
check the number of active elements:
\begin{itemize}
    \item If $n_t>M/2$, start an empty instance of capacity
          $M'=2M$.
    \item If $M>8$ and $n_t<M/8$, start an empty instance
          of capacity $M'=M/2$.
    \item Otherwise, continue with the current instance.
\end{itemize}
We call the existing instance the \emph{old instance}
and the newly created instance the \emph{new instance}.

We now gradually transfer elements from the old instance
to the new one. We refer to this process as migration.
During migration, every arriving element is inserted into
the new instance, while a departing element is deleted
from the instance currently responsible for covering it.
We do not start another migration until the current one
finishes.

\paragraph{Transferring elements between instances.}
After each input update, including the update that starts
migration, we transfer two elements from the old instance
to the new one, or all its remaining elements if fewer
than two remain.

To transfer an element $e$, we perform the following steps:
\begin{enumerate}
    \item Insert $e$ into the new instance using its
          ordinary arrival rule and let the instance
          return its cover.
    \item Delete $e$ from the old instance using its
          ordinary departure rule and let that instance
          return its cover.
    \item Update $e$'s instance pointer and move its
          active-list node to the new instance's list.
\end{enumerate}

These insertions and deletions change only the subsets
maintained by the two instances; the element $e$ remains
active in the actual input throughout the transfer.
Since insertion precedes deletion, the new instance
covers $e$ before the old instance stops covering it.

At every update boundary, we return the union of the
covers maintained by the two instances, counting each
input set only once.

Once all elements have been transferred out of the old
instance, we stop using it. The new instance becomes the
only instance, and we set $M\leftarrow M'$.

\paragraph{Why two instances suffice.}
We show that each instance always operates within its
capacity, and that a migration finishes before another
change of capacity is needed.

Whenever there is only one instance, we maintain
\[
    n_t\le M/2,
    \qquad
    M>8\implies n_t\ge M/8.
\]
These conditions hold initially. We show that they also
hold for the new capacity when migration finishes.

Suppose a migration starts with $s$ active elements.
The old instance receives no further arrivals, and we
transfer two elements from it after each input update.
Therefore, the old instance becomes empty within $T=\lceil s/2\rceil$ updates, including the update that starts migration.
Departures from the old instance can only shorten this
period.

At most $T-1$ further input updates occur before migration
finishes. Since each input update changes the number of
active elements by one, throughout migration we have
\[
    s-T+1\le n_t\le s+T-1.
\]

\emph{Increasing the capacity.}
Migration starts immediately after an arrival increases
the number of active elements above $M/2$. Since $M$
is a power of two and $M\ge8$,
\[
    s=M/2+1,
    \qquad
    T=M/4+1.
\]
Substituting into the preceding inequality gives
\[
    M/4\le n_t\le M.
\]
The old instance contains at most its initial $s\le M$
elements. The new instance contains at most $n_t\le M$
elements and has capacity $M'=2M$. Thus neither instance
exceeds its capacity.

When migration finishes, the number of active elements
satisfies
\[
    M'/8\le n_t\le M'/2,
    \qquad M'=2M.
\]
Hence the required conditions hold for the new capacity.

\emph{Decreasing the capacity.}
Here $M\ge16$, and migration starts immediately after
a departure reduces the number of active elements below
$M/8$. Thus
\[
    s=M/8-1,
    \qquad
    T=M/16.
\]
Consequently,
\[
    M/16\le n_t\le M/4.
\]
The old instance's active subset only shrinks, while
the new instance contains at most $M/4$ elements and
has capacity $M'=M/2$. Again, neither instance exceeds
its capacity.

At the end of migration,
\[
    M'/8\le n_t\le M'/2,
    \qquad M'=M/2.
\]
In particular, when the capacity decreases from $16$
to $8$, migration starts with one active element and
finishes during the same input update. Capacity $8$
handles all smaller active-set sizes, including zero.

Thus, whenever migration finishes, the required conditions
hold for the new capacity. We never need a third instance.

\paragraph{Coverage and approximation.}
At every update boundary, let $A_1$ and $A_2$ be the active
subsets maintained by the two instances, and let
$\mathcal C_1$ and $\mathcal C_2$ be their respective covers.
When only one instance is running, we take the other
subset and its cover to be empty.

By construction, $A_1\mathbin{\dot\cup}A_2=A_t$. Hence $\mathcal C_1\cup\mathcal C_2$ covers $A_t$.
Coverage is also preserved during each transfer, since
the new instance covers the transferred element before
it is removed from the old instance.

Each instance satisfies its approximation guarantee
whenever it returns its cover. If an instance receives
no update, both its active subset and its cover remain
unchanged, so its approximation guarantee continues
to hold.

Suppose $A_t\ne\emptyset$, and put $\alpha_t=486(1+\ln\Delta_t)$. For each nonempty $A_j$, we have
\[
    \max_{S\in\mathcal F}|S\cap A_j|\le\Delta_t,
\]
because $A_j\subseteq A_t$.
Corollary~\ref{cor:fast-approximation} therefore bounds
the cost of $\mathcal C_j$ by
$\alpha_t\mathrm{OPT}_0(A_j)$.
An instance with an empty active subset has an empty cover.

Moreover, any cover of $A_t$ also covers $A_j$, so
$\mathrm{OPT}_0(A_j)\le\mathrm{OPT}_0(A_t)$. Hence
\begin{align*}
    \sum_{S\in\mathcal C_1\cup\mathcal C_2}c_0(S)
    &\le\sum_{j=1}^{2}\sum_{S\in\mathcal C_j}c_0(S)\\
    &\le\alpha_t\bigl(
        \mathrm{OPT}_0(A_1)+\mathrm{OPT}_0(A_2)
        \bigr)\\
    &\le2\alpha_t\,\mathrm{OPT}_0(A_t).
\end{align*}
Substituting the value of $\alpha_t$ gives the desired
approximation bound. If $A_t=\emptyset$, both instances
have empty active subsets and hence empty covers.

\paragraph{Worst-case recourse.}
Each actual input update causes at most five updates
to the instances: one update corresponding to the actual
arrival or departure, and at most two insertion--deletion
pairs for transferring elements. Each such update uses
the usual repair budget of the corresponding instance
and therefore has constant worst-case recourse.

For each input set $S$, we maintain the number of instance
covers containing it, which is either zero, one, or two.
Whenever an instance adds or removes $S$ from its cover,
we update this count. We report an insertion into the
union when the count changes from zero to one, and a
deletion when it changes from one to zero.

The number of changes to the union is therefore at most
the total number of changes made by the two instances.
Since each input update causes at most five instance
updates, the worst-case recourse remains constant.

Stopping the old instance causes no additional recourse:
after its final element is deleted,
Corollary~\ref{cor:fast-approximation} guarantees that its
cover is already empty.

\paragraph{Bounding the capacities in terms of $n_t$.}
We next show that every instance used while processing
input update $t$ has capacity $O(n_t+2)$.

If only one instance is running before update $t$,
then either $M=8$ or $M\le8n_{t-1}$. Since
$n_{t-1}\le n_t+1$, we obtain $M=O(n_t+2)$.
Any new instance created during this update has capacity
at most $2M$, so the same bound holds for it.

During a migration that increases capacity, the preceding
analysis gives $n_t\ge M/4$. Thus both capacities are at
most $2M\le8n_t$. During a migration that decreases
capacity, we have $n_t\ge M/16$, so both capacities
are at most $M\le16n_t$.

Consequently, each instance used during update $t$
has capacity $O(n_t+2)$.

Theorem~\ref{thm:implementation} gives
$O(f\log M)$ worst-case update time for an instance of
capacity $M$ when its records are allocated in advance.
To apply this bound here, we must explain how to start
an empty instance of a different capacity without
allocating all its records at once.

\paragraph{Creating records when they are needed.}
We use the same records and lists as in the preceding
subsections, but create them only when they are needed.

Each arriving element reveals the handles of all input
sets containing it. A set handle gives constant-time
access to its rounded-cost exponent $H(S)$ and contains
two initially null pointers, one for each of the two
possible instances. These pointers allow us to access
the records of $S$ in either instance directly.

On arrival of an element $e$, traverse its incident
set handles to determine its cheapest set $S_e$ and
base level $b(e)$. Store these handles in the element's
record. When $e$ is transferred to another instance,
we use the same incidence information; we do not need
to obtain it again from the input.

Each instance maintains its own assignment and incidence
nodes for its active elements. These nodes are created
when an element enters the instance and released when
it leaves. Creating or releasing all nodes of one element
takes $O(f)$ time.

For every input set $S$ represented in an instance,
we maintain a record containing:
\begin{itemize}
    \item the number of active elements of the instance
          belonging to $S$;
    \item the number of retained copies of $S$;
    \item a pointer to the density records of $S$,
          when such records exist.
\end{itemize}
The corresponding pointer in the set handle identifies
this record.

For an instance of capacity $M$, recall that density
records are needed only for levels in the interval
\[
    I_S=\{H(S)-L_M+1,\ldots,H(S)\}.
\]
When the first element belonging to $S$ enters the
instance, allocate and initialize these $L_M$ density
records. They remain available as long as the instance
contains at least one active element of $S$, regardless
of whether that element's actual level belongs to $I_S$.

This last property is important: an internal element
movement never needs to allocate a new density array.
All density records that it may access are already
available, so the local work during an individual
movement remains $O(f)$, as in the original implementation.

When the last active element of $S$ leaves the instance,
all its density lists become empty and its volume counters
become zero. After processing the corresponding queue
edits, we release its density records. If copies of $S$
are still retained, we keep the small set record so that
their reference count can still be maintained. Once the
instance has neither active elements of $S$ nor retained
copies of $S$, we release this record as well and clear
its pointer in the set handle.

An arrival or departure affects at most $f$ input sets.
Initializing or releasing the density records of each
such set takes $O(L_M)$ time. Thus the additional cost
of creating and releasing these records is
\[
    O(fL_M)=O(f\log M)
\]
per instance update.

\paragraph{Allocating and reusing memory.}
The fixed-capacity implementation allocates pools of
records in advance. We now maintain lists of unused
records and obtain new storage only when these lists
are empty.

For records of constant size, such as copy records,
assignment nodes, incidence nodes, list headers, and
tree nodes, we maintain a linked list of unused records
of each type. Obtaining a record removes one entry from
the corresponding list, and releasing it inserts the
record back into that list. Both operations take constant
time.

Some records have sizes depending on $L_M$. For example,
a density array contains $L_M$ records, and a scheduler
block contains $L_M+1$ priority slots. We maintain
separate lists of unused arrays and blocks for each
possible value of $L_M$. Thus an array or block that is
released by one instance can later be reused by an
instance with the same value of $L_M$.

If no unused record of the required type and size exists,
we reserve new words in the auxiliary memory by advancing
an allocation pointer. Reserving these words does not
require initializing all of them. We initialize only
the fields that are needed before the record is used.

In particular, recall from Section~7.2 that a scheduler
block has an occupancy mask and an initialization mask.
When obtaining a new or previously used block, we reset
these masks and its identifying fields. We initialize
its priority slots only when they are first accessed.
Hence obtaining or releasing a scheduler block still
takes constant time, independently of $L_M$.

The lists of unused arrays and blocks are accessed
through an array of pointers indexed by $L_M$.
If a larger value of $L_M$ is used for the first time,
we enlarge this array during instance initialization.
This requires $O(L_M)$ time.

The temporary arrays used for collecting affected
records and recording queue edits are also reused.
Their required size depends on the number of incident
sets of the element involved in the current operation.
We enlarge them when necessary and reset their lengths
after each operation, without clearing their entries
or copying their previous contents.

Thus the data structures of the preceding subsections
can be maintained without allocating storage for the
entire input set system at initialization.

\paragraph{Starting an empty instance.}
When the old instance processes the deletion of its
final active element, its returned cover is empty.
The approximation analysis guarantees that it has no
retained copies. Furthermore, every density record has
been released, every assignment and incidence node has
been removed, and no applicable operation remains.

The rules above ensure that all these records are
released during the updates that remove their elements
and copies. In particular, all set handles have had their
pointers to this instance cleared.

Therefore, stopping an empty instance does not require
a traversal of the input elements or sets. Its unused
records are already available for reuse.

When starting a new instance of capacity $M$, we
initialize its empty active list, scheduler, and record
pointers. We also compute the scaled volumes and
thresholds described in Section~7.1, using the new
value $L_M$. There are $O(L_M)$ such values, so this
takes $O(L_M)$ time.

The other records are created as elements enter the
instance. Hence starting an empty instance takes
$O(\log M)$ time, independently of the total number
of input elements or sets.

It remains to explain how we maintain the table used
for finding the largest occupied priority within a
scheduler block. This table is shared by both instances.

\paragraph{Maintaining the lookup table online.}
Recall that a scheduler block has $L_M+1$ priority
slots. Its occupancy mask is therefore an integer
smaller than $2^{L_M+1}$. The scheduler uses a lookup
table to find the largest set bit of any nonzero mask
in constant time.

In the fixed-capacity implementation, the entire table
was initialized in advance. We now extend the same
table as the number of active elements grows.

For the analysis, define $P_t=\max\{2,n_0,\ldots,n_t\}$. Every capacity used up to update $t$ is at most $4P_t$.
Indeed, the initial capacity satisfies $8\le4P_t$.
When we create a larger instance, its capacity is
\[
    M'=2M<4n_t\le4P_t,
\]
and decreasing the capacity does not increase this bound.

Since every capacity $M$ is a power of two, we have
\[
    2^{L_M+1}=4M\le16P_t.
\]
Thus a table with entries indexed from $0$ to $16P_t-1$
suffices for both instances, even when their capacities
differ.

Let $T[x]$ denote the position of the largest set bit
of a positive integer $x$, with bit positions numbered
from zero. We set $T[0]=-1$. The remaining entries can
be computed in increasing order using
\[
    T[x]=1+T[\lfloor x/2\rfloor],
    \qquad x\ge1.
\]

Initially, $P_0=2$, so we compute the first $32$ entries.
Before processing each actual input update, we update
$P_t$ using the new number of active elements. Since
one input update increases this number by at most one,
$P_t$ can increase by at most one. Whenever it increases,
we append exactly $16$ new entries using the recurrence
above. Each new entry takes constant time to compute,
so extending the table costs only $O(1)$ worst-case
time per actual input update.

We can extend this table without moving its existing
entries. Number the words of the auxiliary memory
starting at zero, and store the entry $T[x]$ at address
$2x$. Use addresses of the form $2y+1$ for all other
records, where $y$ is their address in a separate
logical memory space. This allows both the table and
the remaining records to grow independently, while
accessing either requires only constant-time address
arithmetic.

The table occupies $O(P_t)$ words, and hence at most
$O(N)$ words. Its size need not decrease when the number
of active elements decreases. Although the algorithm
does not know $N$, it always maintains enough table
entries for the capacities currently in use.

\paragraph{Worst-case update time.}
Consider an instance of capacity $M$. Creating or releasing
the records associated with an arriving or departing
element takes $O(fL_M)$ time, as shown above.

The implementation of internal operations remains
unchanged: an opening, commit, or deletion takes constant
local time, while an individual element movement takes
$O(f)$ local time. The scheduler continues to use the
same priority blocks and queue maintenance procedures.
The shared lookup table supports maximum-priority
selection in constant time.

Moreover, the ordered-set data structure contains only
occupied blocks, just as in Section~7.2. Its search time
depends on the number of such blocks, which is $O(M)$,
and is therefore unaffected by the storage reserved
for unused records.

Consequently, the argument of
Theorem~\ref{thm:implementation} applies to an instance
of capacity $M$ and gives
\[
    O(fL_M)=O(f\log M)
\]
worst-case time per instance update, including the cost
of creating and releasing records.

As established above, every capacity used while processing
actual input update $t$ is $O(n_t+2)$. Since an actual
input update causes at most five instance updates, their
total running time is $O(f\log(n_t+2))$.

Starting a new instance, when required, takes
$O(\log(n_t+2))$ time, and extending the shared lookup
table takes constant time. Maintaining the active lists,
routing updates to the appropriate instances, and
reporting changes to the union of their covers require
only constant additional time per transferred element
or reported set change.

Thus the total worst-case time for input update $t$ is $O(f\log(n_t+2))$.
\end{proof}

This completes the proof of Theorem \ref{thm:intro-fast}.

\section*{Acknowledgments}
The authors thank Amitai Uzrad and Tianyi Zhang for numerous interesting discussions.

\subsection*{AI methodology and division of contributions}

We worked on this problem over several months, using successive
versions of OpenAI's GPT models for research assistance and
manuscript preparation. We began with GPT-5.5 Pro and continued
with subsequent versions as they became available, through
GPT-6 Astra. We describe below the respective contributions
of the authors and these models.

\paragraph{The slower algorithm.}
The authors proposed deamortizing GKKP's \emph{amortized-recourse
algorithm}, which achieves constant amortized recourse with
polynomial update time, through a lazy simulation that spreads
repairs across input updates. The resulting algorithm replaces
GKKP's multi-level jumps by single-level increment and decrement
operations and selects the next operation by maximum priority
after each level change. At this stage, each movement still
processes an entire batch of elements. Executing only constantly
many operations after each input update directly gives constant
worst-case recourse; the main challenge is preserving the
approximation ratio while further repairs remain unfinished.
The approximation analysis was developed jointly through repeated
interaction between the authors and the models. The models made
substantial contributions, including proposing the potential function $\Phi$, while the authors contributed to developing and refining the argument.

\paragraph{The faster algorithm.}
Building on these single-level batch operations, the authors
proposed two further algorithmic modifications: splitting each
batch into separately scheduled movements of individual elements,
and imposing a positive floor on element volumes to prevent them
from becoming arbitrarily small. In response to these proposals,
the models suggested the specific choice $\eta=1/L$, where
$L=\lceil\log_2(2N)\rceil$ and $N$ bounds the active population.
This choice matches the work charged for an individual movement.
The models contributed significantly to the approximation analysis
of this modified algorithm, particularly by proposing a potential
function that accounts for pending reassignments, unfinished
increments, and the volume floor. The authors and the models
subsequently developed and refined this analysis through further
interaction.

\paragraph{Figures.}
The authors conceived the figures and specified what each figure should illustrate and how it should do so. GPT-6 Astra generated the corresponding TikZ code used to produce them.

\paragraph{Further assistance and responsibility.}
The models were also used to develop and examine proof arguments, discuss implementation details, and draft and revise the exposition and LaTeX. The authors substantially revised all the AI-generated text and take full responsibility for the accuracy, originality, and integrity of the manuscript, including all technical claims, proofs, figures, and references.

\medskip

\bibliographystyle{alpha}
\bibliography{refer}

\end{document}